\documentclass[fleqn,usenatbib]{mnras}

\usepackage{newtxtext,newtxmath}
\DeclareRobustCommand{\VAN}[3]{#2}
\let\VANthebibliography\thebibliography
\def\thebibliography{\DeclareRobustCommand{\VAN}[3]{##3}\VANthebibliography}

\usepackage{graphicx}	
\usepackage{amsmath}	

\usepackage{etoolbox}
\defcitealias{Pinilla2021}{P21}
\usepackage{graphicx}	
\usepackage{amsmath}	
\usepackage{multicol}        
\usepackage{bm}		
\usepackage{pdflscape}	
\usepackage{csvsimple}
\usepackage{comment}
\usepackage[T1]{fontenc}
 
\newcommand{\vfrag}{v_\mathrm{f}} 
\newcommand{\TurbPara}{\delta_\mathrm{t}} 

\title[Vertical and Radial Diffusion]{Inferring vertical and radial dust diffusion from numerical experiments of dust evolution}

\author[Antilen \& Pinilla]
{
Juanita Antilen $^{1}$  \thanks{Contact e-mail: \href{mailto:juanita.antilen.22@ucl.ac.uk}{juanita.antilen.22@ucl.ac.uk}} and
Paola Pinilla$^{1}$  \thanks{Contact e-mail:\href{mailto: p.pinilla@ucl.ac.uk}{p.pinilla@ucl.ac.uk}} \\
$^{1}$ Mullard Space Science Laboratory, University College London, Holmbury St Mary, Dorking, Surrey RH5 6NT, UK\\
}
\date{Accepted 2026 November 27. Received 2026 November 4; in original form 2026 September 28}

\begin{document}
\label{firstpage}
\pagerange{\pageref{firstpage}--\pageref{lastpage}}
\maketitle

\begin{abstract}
Dust evolution models allow investigating particle growth and dust trapping efficiency in protoplanetary discs under different conditions, including anisotropic turbulence. We analyse synthetic images created from previously developed dust evolution models that assume smooth discs or a single structure that can trap dust particles, which are computed for a fixed value of the fragmentation velocity and different conditions of turbulence. We analyse 15 models to test whether it is possible to recover the radial and vertical turbulence used in the models by employing two methods that have been broadly used to extract these parameters from observations: gap-contrast and width of the rings. Our numerical experiments demonstrate that for most cases the gap-contrast method cannot recover the vertical turbulence that is imposed in the models, and we discuss potential reasons for the discrepancy. In contrast, the width of the rings method recovers the imposed radial diffusion of the models within an order of magnitude. Our work suggests that connecting the width of rings with radial diffusion is a more reliable method of understanding what drives the turbulence in the outer regions of protoplanetary discs. 
\end{abstract}

\begin{keywords}
protoplanetary discs -- circumstellar matter -- submillimetre: planetary systems.
\end{keywords}



\section{Introduction}
Planets form in protoplanetary discs, and the final properties of exoplanets are thought to be shaped by the initial conditions and physical processes governing disc evolution. Although identifying the dominant mechanisms underlying the evolution of protoplanetary discs remains a fundamental question, the current literature highlights the role of  viscous evolution, magnetically induced disc winds, and photoevaporation \citep{Manara2023}. Turbulence is predicted to be a primary driver of the transport of angular momentum and accretion within discs; however, the origin of disc turbulence remains uncertain, with several instabilities proposed as possible sources \citep[e.g.][]{Lesur2023}.
Over the past 15 years, significant advances in observational techniques and instrumentation —particularly with the advent of the Atacama Large Millimeter/submillimeter Array (ALMA)— have enabled multiple attempts to measure disc turbulence, either directly from gas observations or indirectly from dust observations. Line broadening of various molecular transitions has been used to infer turbulence levels; although the implementation of this method remains challenging because it requires precise constraints on the gas temperature to disentangle turbulent from thermal broadening and very high spectral resolution \citep[e.g.][]{Hughes2011, Flaherty2015, Flaherty2017, Flaherty2018, Teague2016, Teague2018, Paneque-carreno2024, Sai2026}.\\
Dust observations provide an alternative, indirect way to constrain turbulence. This can be done by measuring the dust scale height and linking it to the vertical turbulence strength \citep[e.g.][]{Pinte2016, Doi2021, Pizzati2023, Villenave2025, Antilen2026}, or by measuring the dust concentration in rings and relating it to radial diffusion \citep[e.g.][]{Dullemond2018, Rosotti2020}. These measurements are also crucial for understanding the conditions under which planetesimals and planets form, for example, from enhanced dust concentrations in the midplane \citep[e.g.][]{Loren-Aguilar2015} or by the streaming instability, which can operate efficiently within dusty rings \citep[e.g.][]{Stammler2019}.\\
In most cases, the turbulence levels inferred from the line broadening are significantly higher than those derived from dust observations. In some cases, both measurements are available for the same discs, but they differ; a clear example is the case of the HL Tau disc, where ALMA continuum observations suggest a highly settled dust distribution and very low turbulence levels at the midplane \citep{Pinte2016}, contrary to the high non-thermal velocity dispersion inferred from line emission of H$_{2}$CO; where line emission also arises from near the midplane of the disc, but is more radially extended than the continuum \citep{Sai2026}. Recently, \cite{Antilen2026} showed that turbulence levels derived from ALMA dust observations near or at the midplane cannot reproduce scattered-light observations from SPHERE/VLT tracing higher layers of a sample of protoplanetary discs, highlighting the complexity of measuring turbulence observationally.\\
Methods based on dust emission are based on several assumptions that are poorly constrained by observations. For example, \cite{Antilen2026} demonstrated that inferred turbulence levels depend sensitively on dust opacities and disc geometry when derived from the vertical dust structure. Similarly, radial diffusion methods based on ring widths constrain the ratio of $\alpha$/$St$, where $\alpha$ the dimensionless viscosity parameter \citep{Shakura1973} and $St$ is the Stokes number that characterizes the dust–gas coupling. The Stokes number depends inversely on the gas surface density ($\Sigma_g$), which is itself poorly constrained observationally. In this regard, the ALMA Large Program AGE-PRO \citep{Zhang2025} recently measured gas masses and sizes for a sample of 30 protoplanetary discs at different evolutionary stages, providing constraints on their gas surface densities \citep{Trapman2025}. Using this sample, \cite{Luo2026} performed dust evolution models to constrain key parameters such as turbulence. Their results show no clear preference for a specific level of turbulence and no evidence for systematic changes in turbulence with disc evolution.\\
\begin{figure*}	\includegraphics[width=2\columnwidth]{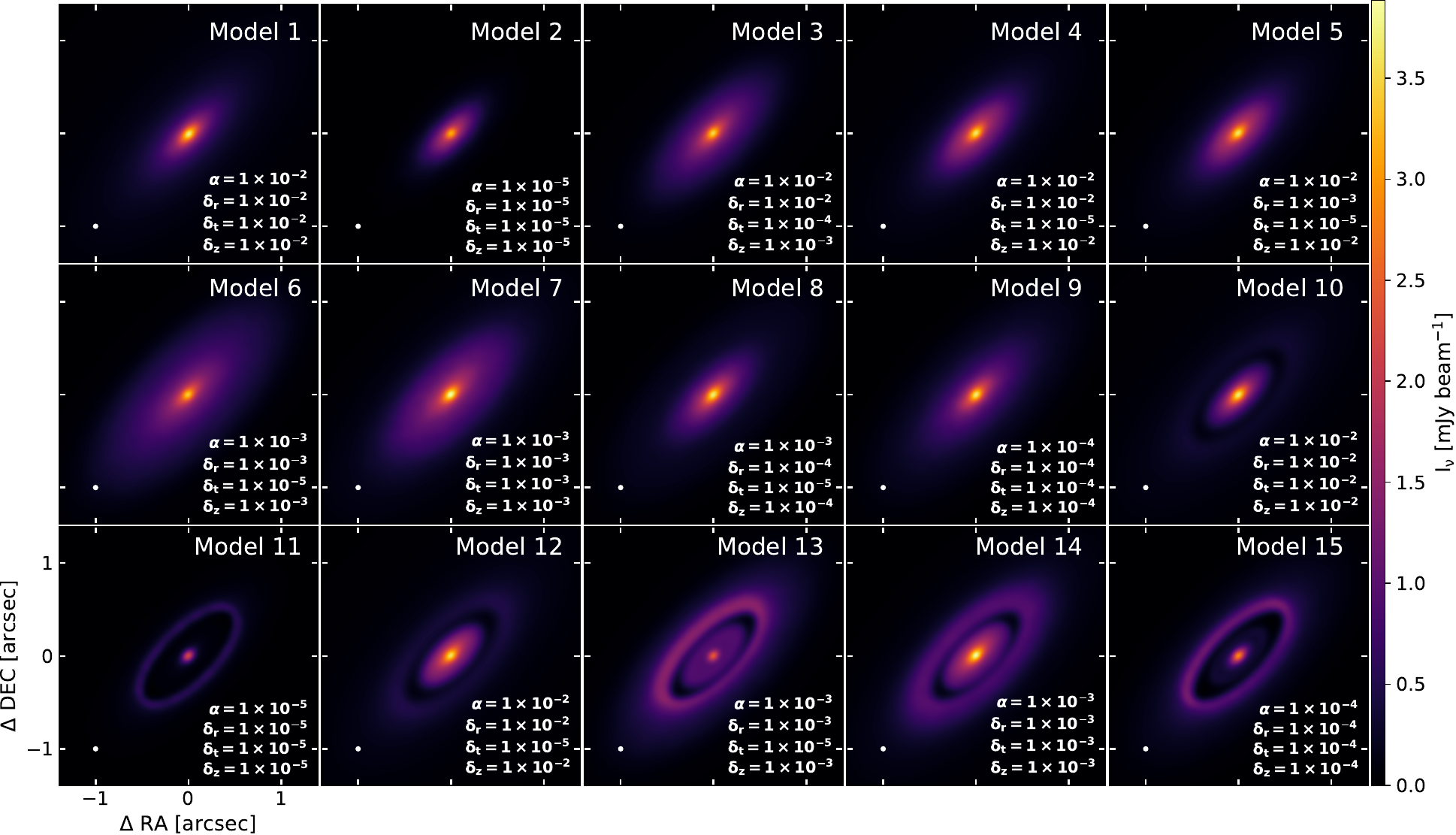}
    \caption{Synthetic images for all the models at 1.3 mm. The bottom right corner of each panel shows the corresponding gas viscosity $\alpha$, turbulent velocities ($\delta_{t}$), radial diffusion ($\delta_{r}$), and vertical stirring ($\delta_{z}$). All images were convolved with a 2D Gaussian of 0.04", which is shown at the bottom left corner in each panel.}
    \label{fig:gallery_13mm}
\end{figure*}
Given these challenges, in this paper we investigate the reliability of inferring vertical and radial disc turbulence from synthetic observations. We analyse controlled synthetic images generated from dust evolution models under a range of turbulence assumptions, specifically those presented in \citet[][hereafter \citetalias{Pinilla2021}]{Pinilla2021}. In  \citetalias{Pinilla2021}, dust evolution models were calculated by assuming isotropic or anisotropic turbulence. In anisotropic models, parameters controlling turbulent velocities ($\TurbPara$), vertical stirring ($\delta_z$), radial diffusion ($\delta_r$), and gas viscous evolution ($\alpha$) are allowed to differ, while ensuring that particle diffusion does not exceed gas viscosity (i.e., $\delta_{r,z,\mathrm{t}} \leq \alpha$). In the isotropic models, all these parameters are equal to $\alpha$. These models assume either no pressure bumps or a single pressure bump in the disc. We generate synthetic images from these models and treat them as real observations, applying current analysis methods to assess whether the input conditions for vertical turbulence and radial diffusion can be accurately recovered. This approach allows us to identify current limitations in interpreting observations of disc turbulence and to shed light on what method is best to constrain disc turbulence in the outer parts of protoplanetary discs. This paper is organised as follows. In Section~\ref{sect:dust_models}, we present a short summary of the dust evolution models from \citetalias{Pinilla2021} and the synthetic images used in this work. In Section~\ref{sect:methods}, we describe the methods we use to estimate vertical and radial diffusion. We present the results in Section~\ref{sect:results}; discuss the results and contextualize them in Section~\ref{sect:discussion}; and finally, in Section~\ref{sect:discussion}, we summarize the main results of this work.

\section{Dust Evolution Models} \label{sect:dust_models}
\citetalias{Pinilla2021} performed dust evolution models using the legacy version of \texttt{DustPy} \citep{Stammler2022}. These models include the growth and dynamics of dust particles in protoplanetary discs. Based on laboratory experiments of dust collisions suggesting that water-ice coated particles are fragile \citep{Gundlach2018, Musiolik2019, Steinpilz2019}, \citetalias{Pinilla2021} assumed that the threshold velocity for particle fragmentation ($\vfrag$) is 1\,m\,s$^{-1}$ throughout the disc. Such velocities are favored to explain the radial distribution of pebble sizes inferred from ALMA/VLA multi-wavelength continuum analysis \citep{Jiang2024}. This velocity can also be beneficial for planetary growth by pebble accretion \citep{drazkowska2021} and to maintain large and bright discs in the absence of pressure bumps \citep{Pinilla2025}, including the presence of dust halos that have recently been detected with ALMA \citep{Das2026}.\\
In the models of \citetalias{Pinilla2021}, both anisotropic and isotropic turbulence were considered, for a total of 15 simulations (see Tables 1 and 2 in \citetalias{Pinilla2021}, and also the labels in Fig.\,\ref{fig:gallery_13mm}). Specifically, the parameters governing turbulent velocities ($\TurbPara$), vertical stirring ($\delta_z$), radial diffusion ($\delta_r$) and viscous gas evolution ($\alpha$) were treated as independent of each other, always assuming that particles should not diffuse faster than the gas (i.e. $\delta_{r,z,\mathrm{t}}\leq\alpha$). These simulations followed the dust evolution from 1000 years up to 1\,Myr, assuming a Solar-mass star with an initial disc mass of 0.05\,$M_\odot$. The radial grid extended from 1 to 300\,au.\\
In 6 of the 15 models, a pressure bump was added to investigate under which turbulence conditions dust trapping is efficient. In these cases, a gap was assumed at $r_{\mathrm{p}}=40$\,au with a width of $w_{\mathrm{gap}}=5$\,au, approximately twice the local pressure scale height at that radius. The pressure bump outside the gap is located around $\sim52$\,au.
The results of these dust evolution models at 1\,Myr were used as inputs for radiative transfer simulations to produce synthetic images using RADMC-3D \citep{Dullemond2012}, assuming Ricci opacities \citep{Ricci2010} and anisotropic scattering. More details on the dust evolution models analysed in this paper and the radiative transfer assumptions can be found in \citetalias{Pinilla2021}. One of the main results of \citetalias{Pinilla2021} is that different combinations of particle and gas diffusion parameters can lead to a wide diversity of structures, millimetre fluxes, and dust-disc radii. This diversity arises because, depending on the assumptions for the various turbulent parameters, the maximum grain size can be limited by fragmentation due to turbulent velocities, radial drift, or relative velocities induced by settling, which can also influence the efficiency of trapping.\\
Synthetic images at 1.3\,mm (ALMA Band 6), assuming a distance of 140\,pc, with an inclination of 65$^{\circ}$, and convolved by a 2D Gaussian of size 0.04" (to mimic high resolution in ALMA continuum observations), are shown in Fig.~\ref{fig:gallery_13mm} for the 15 simulations. The gallery also shows the values of $\TurbPara$, $\delta_z$, $\delta_r$, and $\alpha$ that are assumed for each model. Models 1–9 correspond to discs without pressure bumps, while models 10–15 correspond to simulations with one pressure bump, as described above. According to \citetalias{Pinilla2021}, efficient trapping occurs only in models 11 (where $\TurbPara$, $\delta_z$, $\delta_r$, and $\alpha$, all equal to $10^{-5}$), 13 (where $\TurbPara=10^{-5}$, while $\delta_z$, $\delta_r$, and $\alpha$ are equal to $10^{-3}$), and 15 (where $\TurbPara$, $\delta_z$, $\delta_r$, and $\alpha$,  all equal to $10^{-4}$).

\section{Methods} 
\label{sect:methods}
In this section, two methods used to infer turbulence from dust continuum observations are briefly explained. These two methods are applied to the synthetic images from dust evolution models to evaluate their reliability to obtain the turbulence conditions of protoplanetary discs.

\subsection{Vertical dust diffusion}
\label{sect:methods1}
To estimate vertical dust turbulence, we model in detail continuum substructures, the geometrical thickness observed, and the vertical stratification of a range of grain sizes following the methodology outlined by \cite{Antilen2026}, which is based on the method first presented by \cite{Pinte2016}. The method described in \cite{Antilen2026}, was applied to ALMA continuum images, and in the present study we applied it to synthetic ALMA continuum  images computed from the dust evolution models described earlier. These synthetic data, computed for different conditions of isotropic or anisotropic turbulence, have the great advantage that they provide full information on the initial conditions of vertical diffusion and grain size distribution.\\
With this methodology, we measure the dust scale height of dust grains from millimetre continuum observations, and infer vertical dust turbulence ($\delta_{z}$) by implementing its dependency with the dust scale height $h_{\text{dust}}$, Stokes number $St$, and gas scale height $H_{\text{gas}}$. In particular, we implement the settling prescription derived by \cite{Youdin2007}: 
\begin{equation}
    h_{\mathrm{dust}}(r,a)=H_{\mathrm{gas}}\left(1+\frac{\mathrm{St}}{\delta_{z}} \frac{1+2 \mathrm{St}}{1+\mathrm{St}}\right)^{-1 / 2}.
\label{eq:Hdust}
\end{equation} 

\noindent where $St$ in the Epstein regime is given by:
\begin{equation}
    St=\frac{\pi\rho_{\text{grain}}a}{2\Sigma_{\text{gas}}}.
\label{eq:stokes-epstein}
\end{equation}
To simplify the discussion, this approach will be called the "gap-contrast" method. We assume the same dust grain composition and vertical dust density distribution as in \cite{Antilen2026}. The dust grain composition is consistent with the Ricci opacity model \citep{Ricci2010} (as considered in the dust evolution models) and consists of a mass fraction of 24 percent graphite, 42 percent amorphous carbon, and 33 percent water ice. The dust and ice (absorption and scattering) opacities were calculated using \texttt{OpTool} \citep{Dominik2021}, which assumes the Mie theory and compact/spherical particles. The distribution of grain sizes follows the power law $dn(a)\propto a^{-3.5}da$ with a minimum size ($a_{min}$) of 0.01 $\mu$m, and a maximum size ($a_{max}$) of 3000 $\mu$m, where $a$ is the grain radius, and $n(a)$ is the number of dust particles whose size is within the interval [$a, a+da$]. We consider 30 grain-size bins with a logarithmic distribution. We note that this dust size distribution is the typical assumption when performing radiative transfer simulations, while the results from dust evolution models can lead to a very different power-law distribution that varies with radius \citep[e.g.][]{Birnstiel2011,Birnstiel2016}; we discuss this assumption in Sec.\,\ref{sect:discussion}.

\subsection{Radial dust diffusion}
\label{sect:methods2}
To measure the strength of radial diffusion, we employ the method proposed by \citep{Dullemond2018}, which enables inferring radial turbulence directly from the width of axisymmetric continuum substructures that display a high contrast between peak and valley. Assuming equilibrium between radial drift and radial mixing in a disc with a Gaussian pressure bump, they derived a steady-state solution for the radial distribution of the dust when dust trapping is efficient, which for a single grain size is given by
\begin{equation}
    \Sigma_{d}=\Sigma_{d0}\,\text{exp}\left(\frac{-(r-r_{0})^{2}}{2w_{d}^{2}}\right)
\label{eq:sigma}
\end{equation} 

\noindent where the ring width $w_{d}$ is given by
\begin{equation}
w_{d}=w\,(1+\psi^{-2})^{-1/2},
\label{eq:ring_width}
\end{equation} 

\noindent and $w$ is the width of the Gaussian profile of the gas pressure bump. $\psi$ is

\begin{equation}
\psi = \sqrt{\frac{\delta_{r}}{Sc\,St}},
\label{eq:alpha}
\end{equation} 

\noindent where $\delta_{r}$ is the radial turbulence, $Sc$ is the Schmidt number, and $St$ is the Stokes number. As discussed by \cite{Dullemond2018}, the three free parameters in Eq.\,\ref{eq:sigma}, $\Sigma_{d0}, r_{0}$, and $w_{d}$ can be extracted from observations by fitting a 1D Gaussian to the intensity profile of continuum observations, assuming that emission is optically thin; and the width of the dust ring is set by $w,\delta_{r}, Sc$, and $St$. We refer to this approach as the "width of the rings" method hereafter.\\
When analysing observations following this methodology, there is the difficulty that $w,\delta_{r}, Sc$, and $St$ are uncertain, hard to estimate, and we have to assume suitable values; however, in the case of the dust evolution models that we analyse in this work, there is the advantage that we know the value of $St$ at the location of the rings and $w$, since we have complete information on the grain size distribution and the gas distribution.\\  
In Sec.\,\ref{sect:results-radial}, we also test what values of radial diffusion would be recovered if such parameters (specifically $w$ and $St$) were completely unknown from observations and considering typical assumptions. From the formulas \ref{eq:ring_width} and \ref{eq:alpha}, and assuming Sc$=$1, we can compute the ratio $\delta_{r}/St$ using the following equation:
\begin{equation}
\psi^{2}=\frac{\delta_{r}}{St} = \left[\left(\frac{w}{w_{d}}\right)^{2}-1\right]^{-1}.
\label{eq:alpha_radial}
\end{equation} 
We apply this method to four dust evolution models that include a gas pressure bump, since all of them display a ring in the continuum images at high contrast: Model 11, 13, 14 and 15. Models 10 and 12 are excluded because they do not display a ring in the continuum at high contrast, and look rather smooth (as discussed in \citetalias{Pinilla2021}, these are models where trapping is inefficient). For this analysis, we measure the width of continuum rings observed at 1.3 and 3.0 mm in unconvoluted face-on images. To measure $w_{d}$ directly from the synthetic continuum images, we fit a 1D Gaussian to the radial intensity profiles of the rings; we use the python package \texttt{curve\_fit} for this procedure, add the same weight to each data point in the fitting, and consider three free parameters: amplitude, mean, and standard deviation ($w_{d}$). The same radial domain is considered for the fit of the data at 1.3 and 3.0 mm for a single model. For the calculation of $\delta_{r}/St$, we consider two different values for the width of the gas pressure bump profile $w$, we consider $w$ as the distance between the position of the ring and the nearest minimum, following the same criteria described by \cite{Dullemond2018}, and we also consider the value of $w$ = 5\,au which is set in the dust evolution models, since we know the characteristics of the actual gas pressure bump. We later report $\delta_{r}/St$, for the two different values of $w$ that we assume. Finally, to calculate $\delta_{r}$, we computed the Stokes number at the ring location from the dust evolution models "median ($\bar{\rm{St}}_{\rm{ring}}$)", and also considered two different Stokes numbers estimated from the continuum images, $St_{\text{stable}}$, and $St_{\text{optically thin}}$ using different assumptions, assuming that this parameter is unknown as is typically the case from observations. We describe how we calculate these three Stokes numbers in Section\,\ref{sect:results-radial}.

\section{Results} 
\label{sect:results}

\begin{figure*}
	\includegraphics[width=0.92\columnwidth]{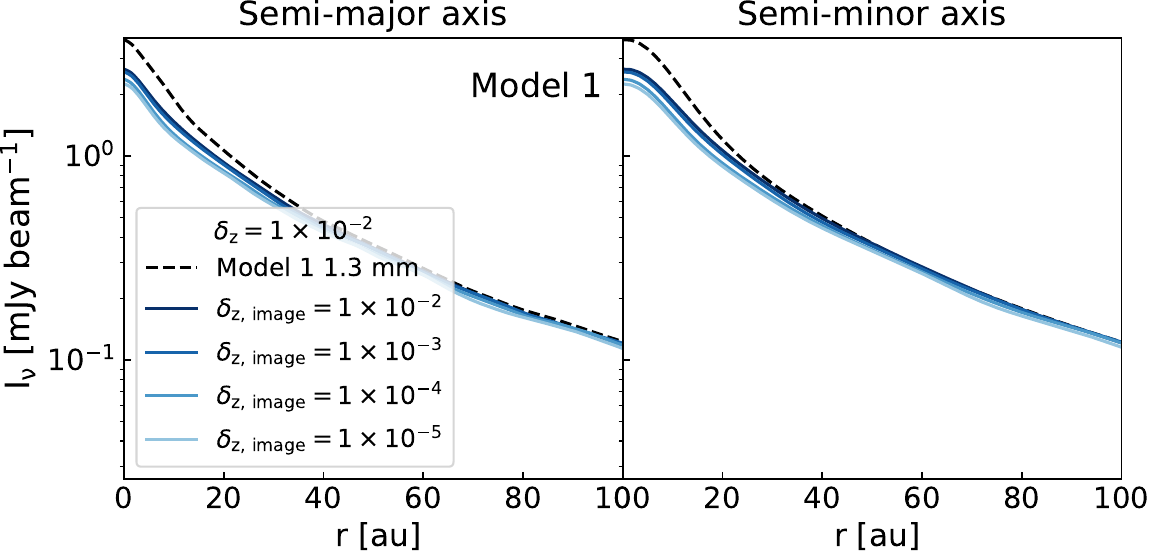}
    \includegraphics[width=0.92\columnwidth]{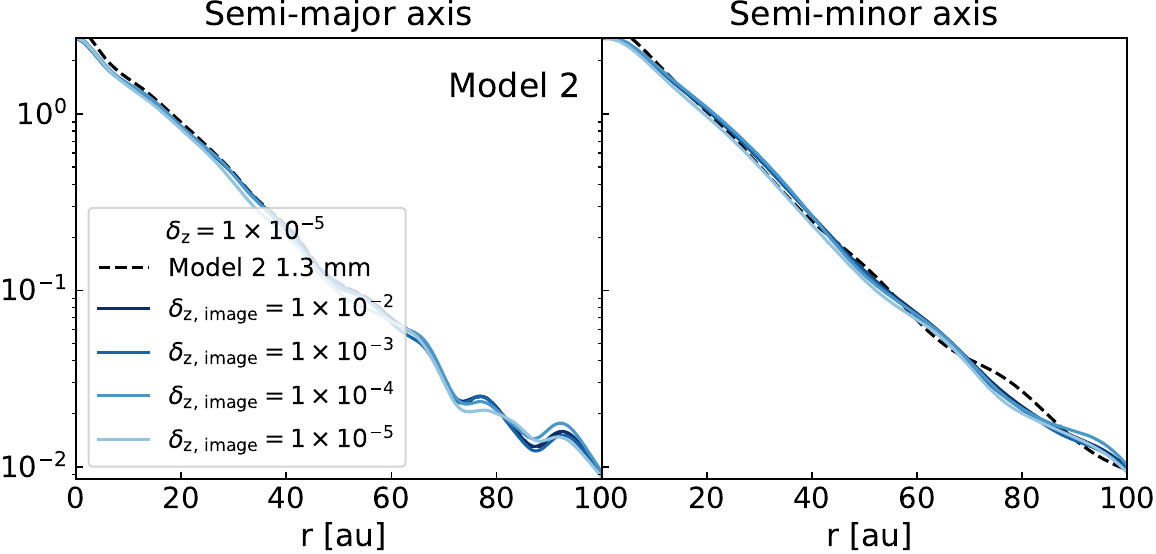}
    \includegraphics[width=0.92\columnwidth]{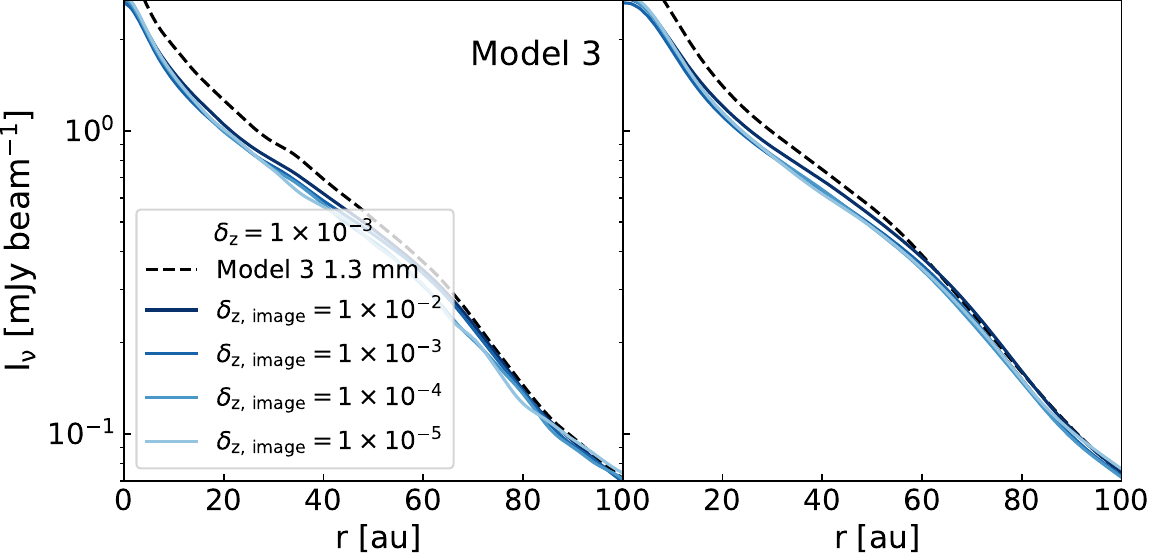}
    \includegraphics[width=0.92\columnwidth]{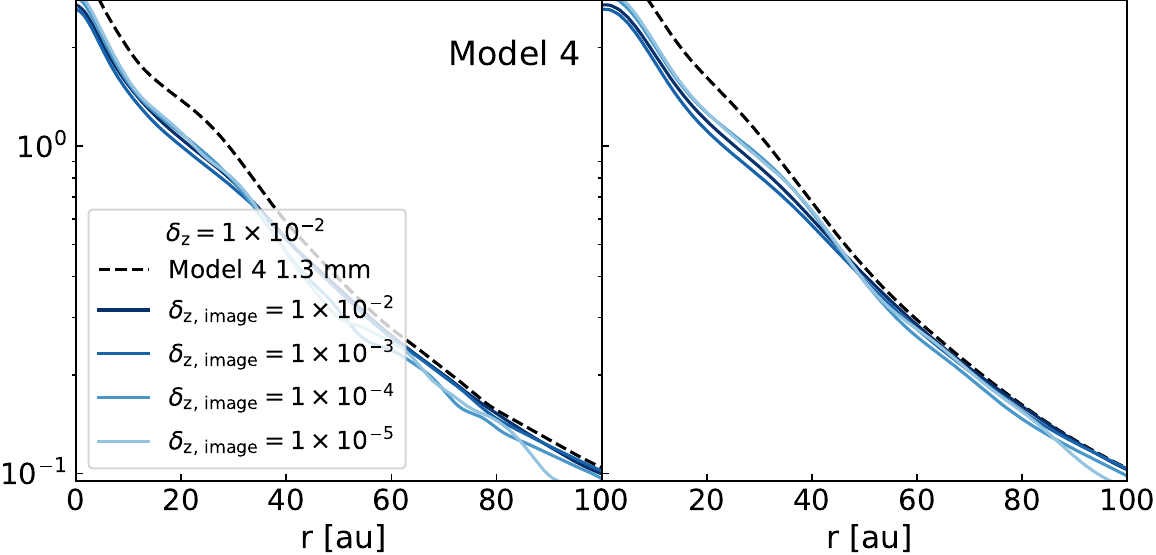}
    \includegraphics[width=0.92\columnwidth]{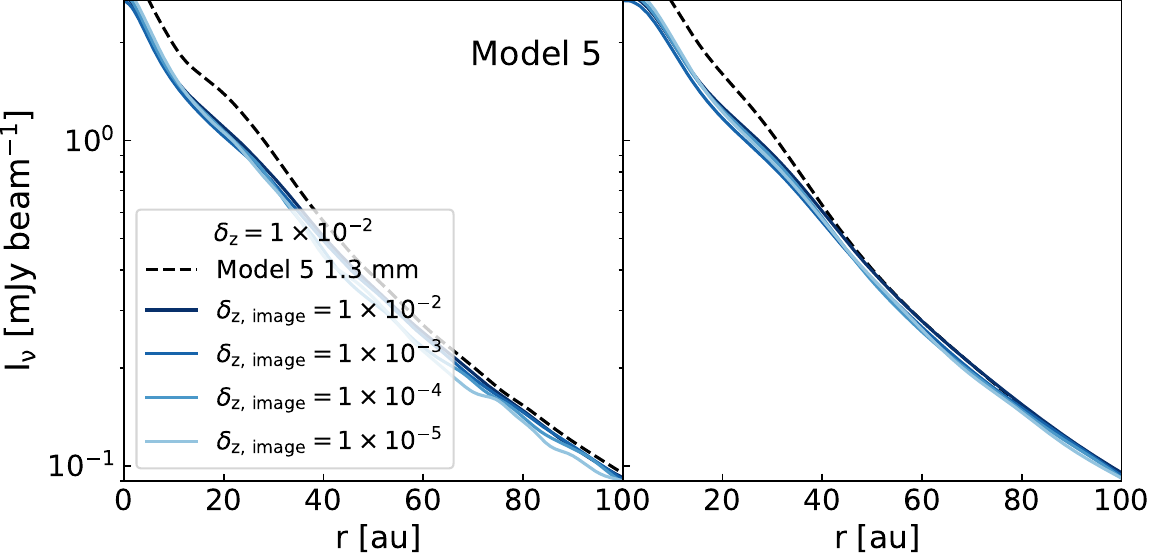}
    \includegraphics[width=0.92\columnwidth]{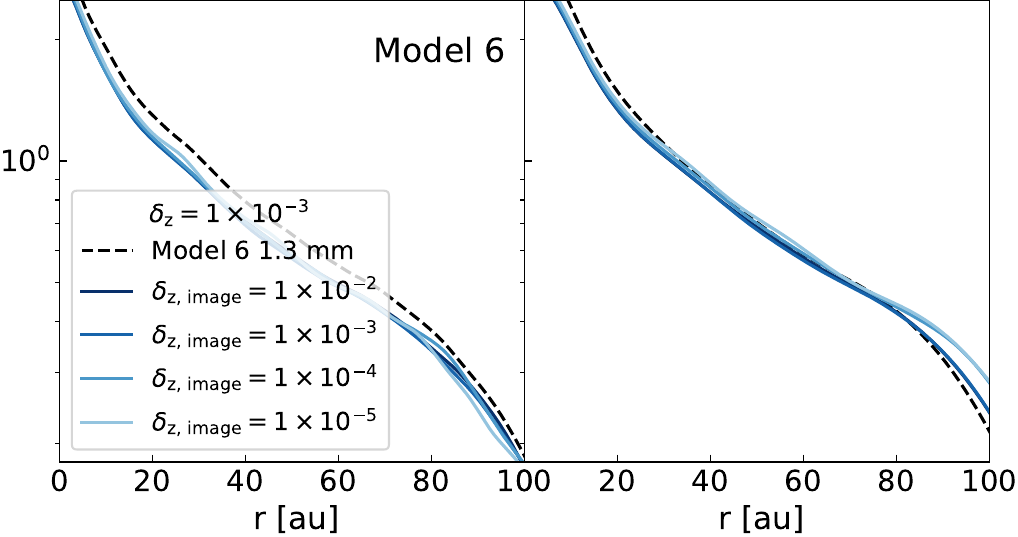}
    \includegraphics[width=0.92\columnwidth]{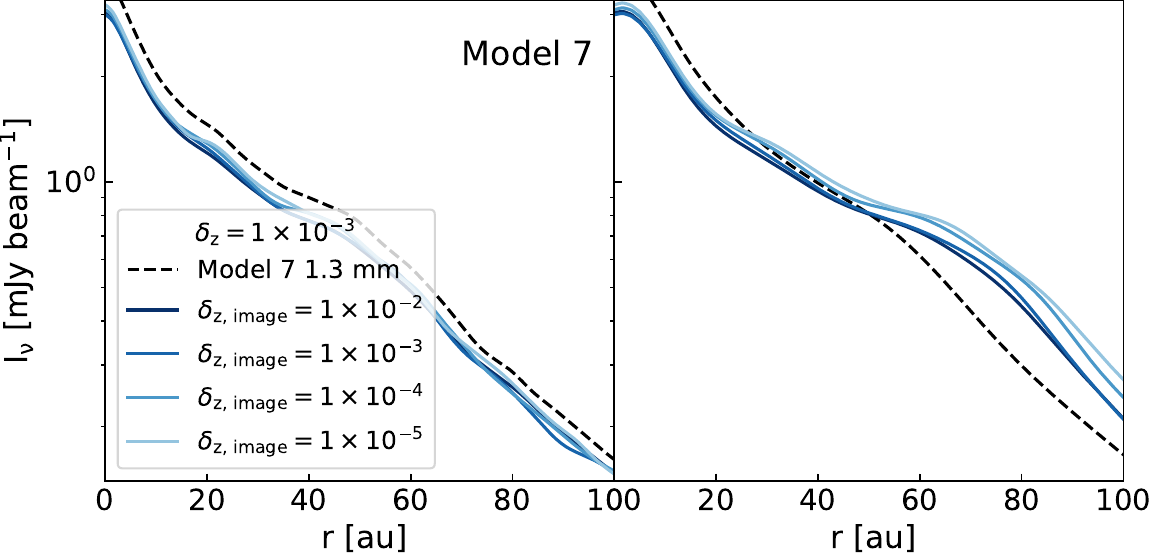}
    \includegraphics[width=0.92\columnwidth]{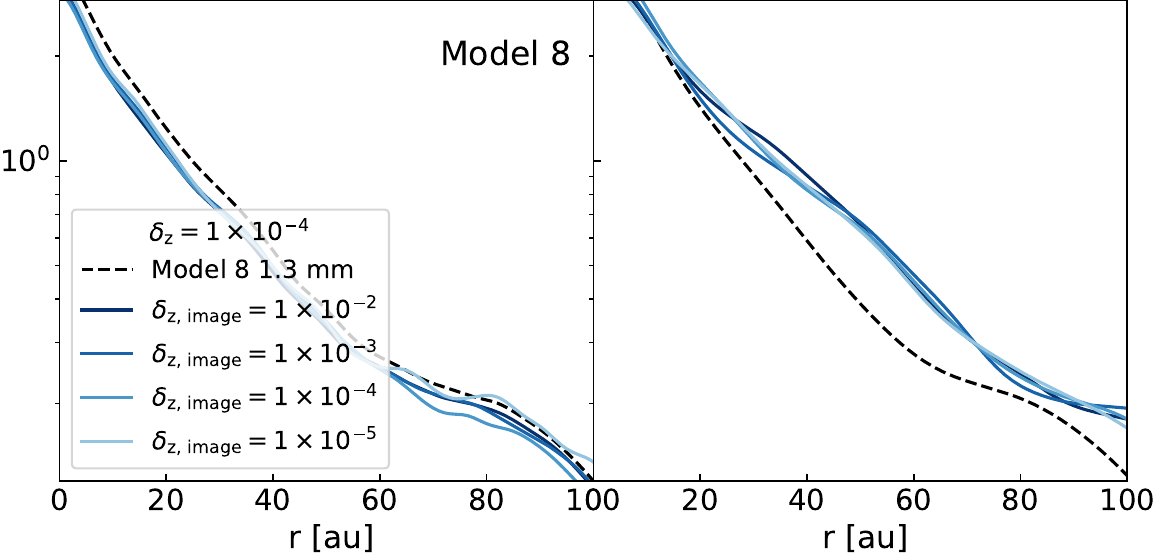}
    \includegraphics[width=0.92\columnwidth]{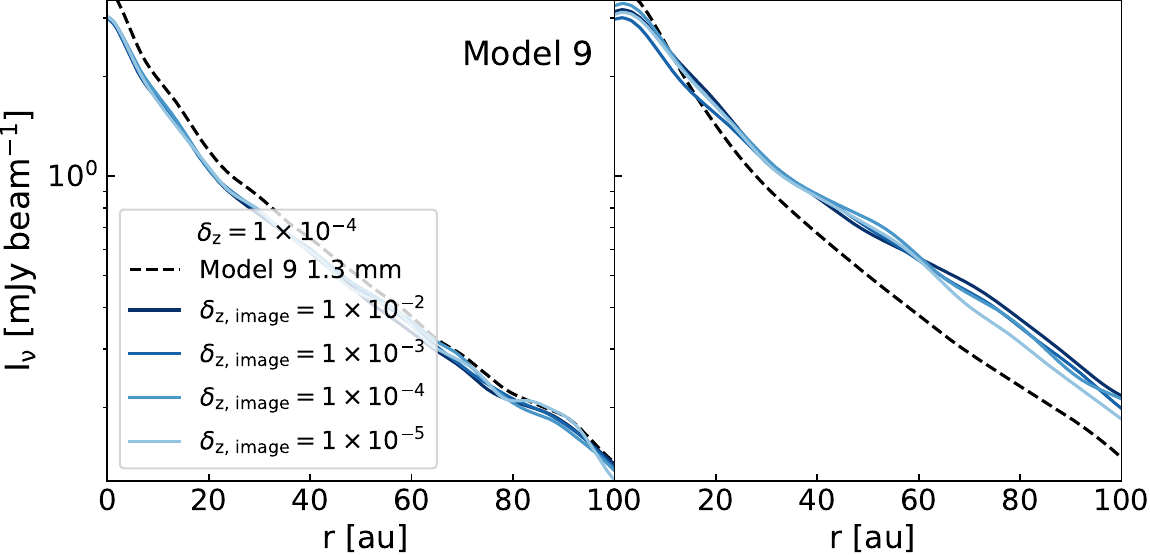}

    \caption{Radial intensity profiles of the synthetic data and our models at 1.3 mm, for all the smooth discs. Synthetic data is shown in black dashed lines, and models calculated for different fixed vertical diffusion are shown in blue colours. The left side of each panel shows the profiles along the semi-major axis, and the right side along the semi-minor axis.}
    \label{fig:profiles_13mm-1}
\end{figure*}

\begin{figure*}    
    \includegraphics[width=0.92\columnwidth]{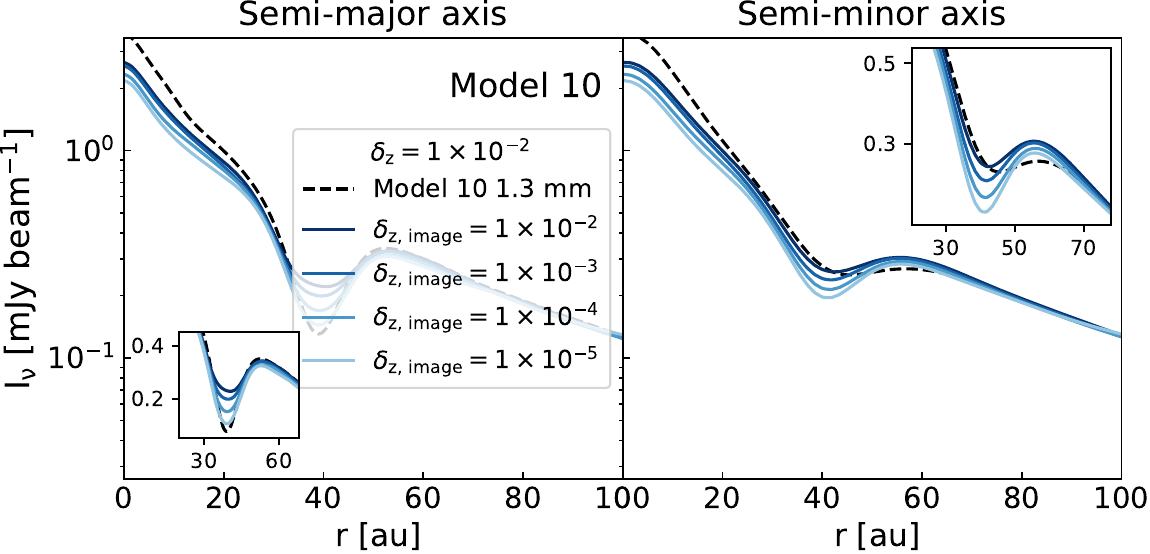}
    \includegraphics[width=0.92\columnwidth]{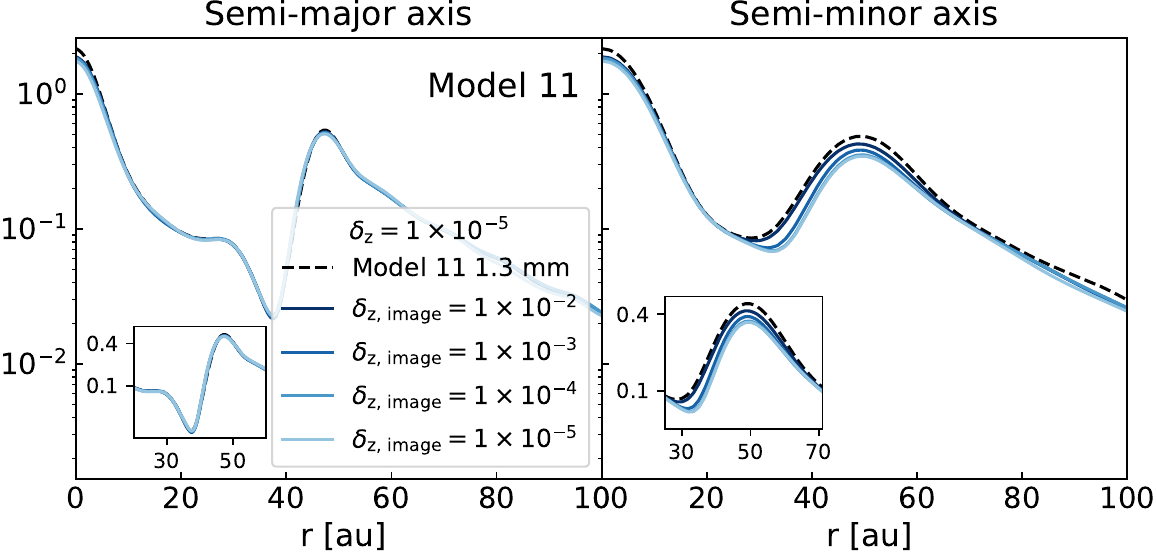}
    \includegraphics[width=0.92\columnwidth]{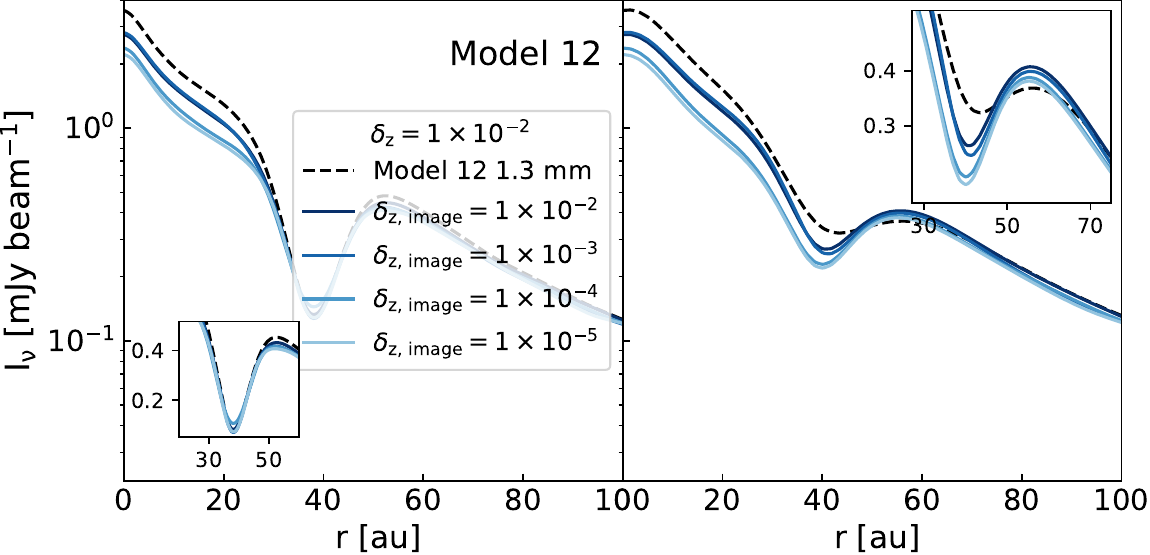}
    \includegraphics[width=0.92\columnwidth]{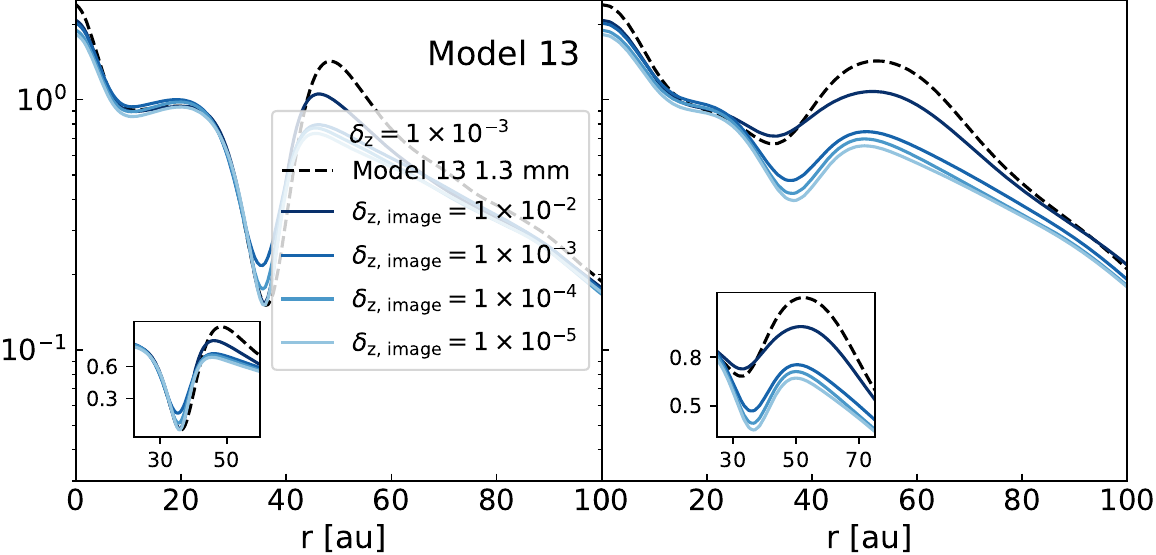}
    \includegraphics[width=0.92\columnwidth]{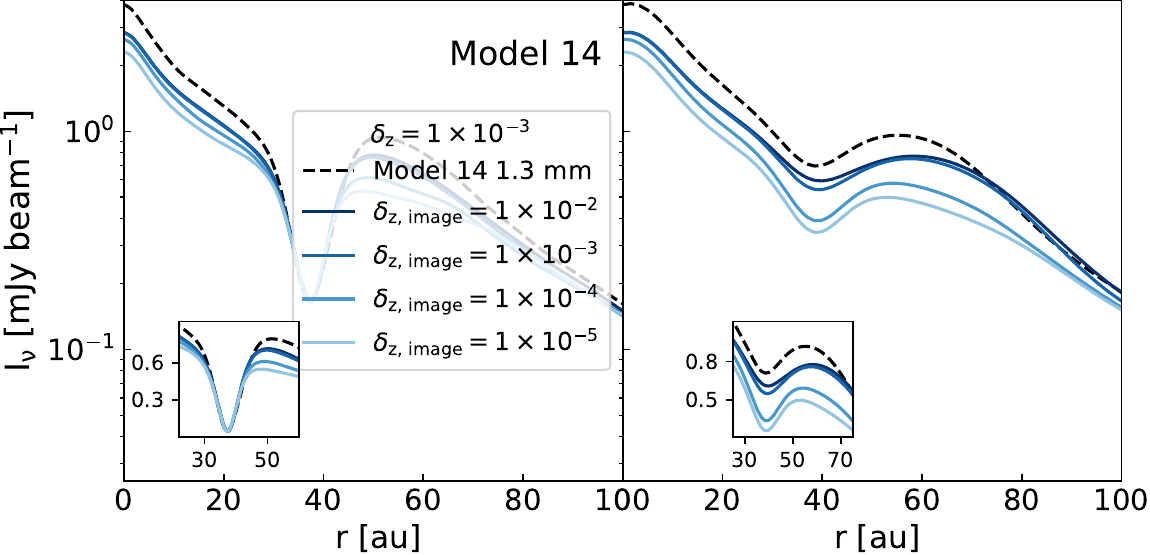}
    \includegraphics[width=0.92\columnwidth]{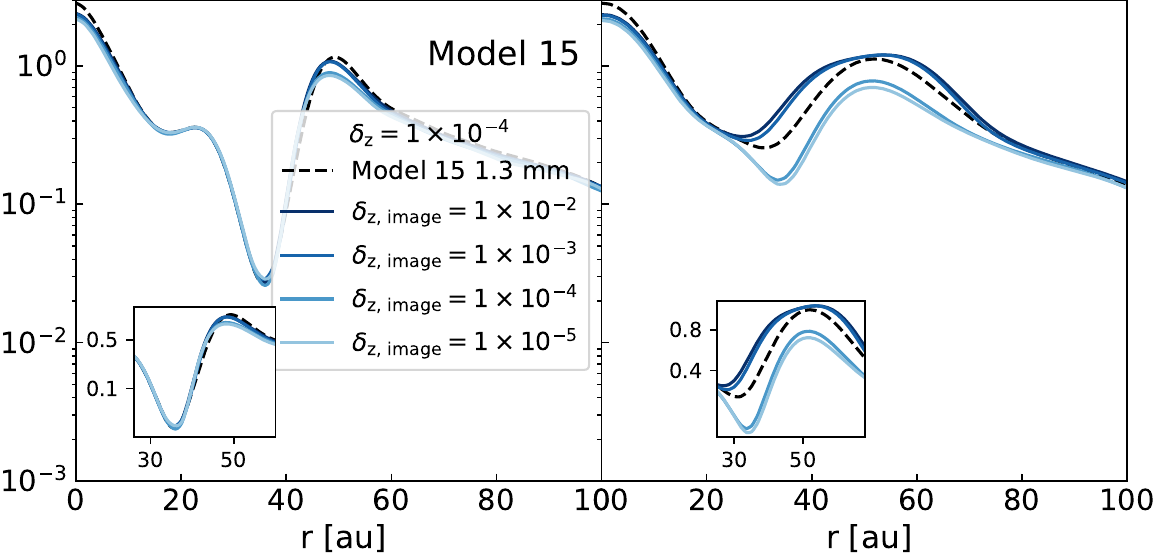}
    \caption{Radial intensity profiles of the synthetic data and our models at 1.3 mm, for all the discs with a gas pressure bump in the outer disc. Annotations follow from Fig.\,\ref{fig:profiles_13mm-1}.}
    \label{fig:profiles_13mm-2}
\end{figure*}

\begin{table*}
	\centering
    Vertical diffusion results\\
	\begin{tabular}{lcccr} 
		\hline
		Model &  $\delta_{z}$ &
        $\delta_{z,\text{image, 1.3 mm}}$ &
        $\delta_{z,\text{image, 3.0 mm}}$ \\
        (1) &  (2) &
        (3) &
        (4) \\
		\hline
		Model 1 &  $1\times10^{-2}$ & $1\times10^{-2}$ & - \\
		Model 2 &  $1\times10^{-5}$ &
        $1\times10^{-2}$ & - \\
		Model 3 &  $1\times10^{-3}$ &
        (*) $1\times10^{-2}$  & - \\
        Model 4 &   $1\times10^{-2}$ & (*) $1\times10^{-5}$ & - \\
        Model 5 &   $1\times10^{-2}$ & (*) $1\times10^{-2}$ & - \\
        Model 6 &   $1\times10^{-3}$ & (*) $1\times10^{-5}$ & - \\
        Model 7 &   $1\times10^{-3}$ & (*) $1\times10^{-2}$ & - \\
        Model 8 &   $1\times10^{-4}$ & $1\times10^{-3}$ & - \\
        Model 9 &   $1\times10^{-4}$ & $1\times10^{-5}$ & - \\
        Model 10 &  $1\times10^{-2}$ & (*) $1\times10^{-2}$ & $1\times10^{-2}$\\
        Model 11 &  $1\times10^{-5}$ & $1\times10^{-2}$ & $1\times10^{-2}$\\
        Model 12 &  $1\times10^{-2}$ & (*) $1\times10^{-3}$ & $1\times10^{-2}$ \\
        Model 13 &  $1\times10^{-3}$ & (*) $1\times10^{-2}$ & $1\times10^{-4}$ \\
        Model 14 &  $1\times10^{-3}$ & (*) $1\times10^{-2}$ & $1\times10^{-3}$ \\
        Model 15 &  $1\times10^{-4}$ & (*) $1\times10^{-3}$ & $1\times10^{-5}$ \\
		\hline
	\end{tabular}
    \caption{Results of vertical diffusion $\delta_{z,\text{image, 1.3 mm}}$ obtained for all models at 1.3 mm. The modeling of continuum substructures was also done for the models 10-15 at 3.0 mm, for those models we report $\delta_{z,\text{image, 3.0 mm}}$. Symbols (*) indicate that our models of the continuum images cannot reproduce all the substructures along the semi-major axis, meaning that the reported results are less robust. Column 1: Model. Column 2: initial conditions of vertical diffusion. Column 3: derived vertical diffusion for data at 1.3 mm. Column 4: derived vertical diffusion for data at 3.0 mm.}
    \label{table:models_verticaldifussion}
\end{table*}

\begin{table*}
	\centering
    Radial diffusion results for data at 1.3 mm\\
	\begin{tabular}{lcccccccr} 
    	\hline
		Model & $\delta_{r}$ & median ($\bar{\rm{St}}_{\rm{ring}}$) & $\delta_{r,\text{image, 1.3mm, d.\,ev}}$ & 
        $S_{t,\,\text{stable}}$  & $\delta_{r,\text{image, 1.3 mm, stable}}$ &
        $S_{t,\,\text{optically\,thin}}$ & $\delta_{r,\text{image, 1.3 mm, optically\,thin}}$ & $w$\\
        (1) &  (2) &
        (3) &
        (4) & (5) & (6) & (7) & (8) & (9)\\
		\hline
		Model 11 & $1\times10^{-5}$ & 2.8$\times10^{-3}$ & 1.4$\times10^{-4}$ & $>$ 8.6$\times10^{-4}$ & 4.3$\times10^{-5}$  & 1.65$\times10^{-2}$ & 8.25$\times10^{-4}$ & fixed \\
        Model 11 & $1\times10^{-5}$ & 2.8$\times10^{-3}$ & 5.9$\times10^{-5}$ & $>$ 8.6$\times10^{-4}$ & 1.8$\times10^{-5}$ & 1.65$\times10^{-2}$ & 3.47$\times10^{-4}$ & continuum \\
        \hline
		Model 13 & $1\times10^{-3}$ & 5.9$\times10^{-3}$ & (*) 3.1$\times10^{-3}$ & $>$ 8.6$\times10^{-4}$ & (*) 4.5$\times10^{-4}$ & 2.21$\times10^{-3}$ & (*) 1.14$\times10^{-3}$ & fixed \\
        Model 13 & $1\times10^{-3}$ & 5.9$\times10^{-3}$ & (*) 4.7$\times10^{-4}$ & $>$ 8.6$\times10^{-4}$ & (*) 6.9$\times10^{-5}$ & 2.21$\times10^{-3}$ & (*) 1.77$\times10^{-4}$ & continuum \\
        \hline
		Model 14 & $1\times10^{-3}$ & 1.4$\times10^{-3}$ & (*) 3.4$\times10^{-2}$  & $>$ 8.6$\times10^{-4}$ & (*) 2.1$\times10^{-2}$ & 2.28$\times10^{-3}$ & (*) 5.56$\times10^{-2}$ & fixed \\
        Model 14 & $1\times10^{-3}$ & 1.4$\times10^{-3}$ & (*) 1.8$\times10^{-4}$ & $>$ 8.6$\times10^{-4}$ & (*) 1.1$\times10^{-4}$ & 2.28$\times10^{-3}$ & (*) 2.96$\times10^{-4}$ & continuum \\
        \hline
        Model 15 & $1\times10^{-4}$ & 3.3$\times10^{-3}$ & (*) 1.6$\times10^{-3}$ & $>$ 8.6$\times10^{-4}$ & (*) 4.0$\times10^{-4}$ & 4.40$\times10^{-3}$ & (*) 2.07$\times10^{-3}$ & fixed \\
        Model 15 & $1\times10^{-4}$ & 3.3$\times10^{-3}$ & (*) 2.2$\times10^{-4}$ & $>$ 8.6$\times10^{-4}$ & (*) 5.8$\times10^{-5}$ & 4.40$\times10^{-3}$ & (*) 2.95$\times10^{-4}$ & continuum \\
		\hline
	\end{tabular}
    \caption[]{Results of radial diffusion $\delta_{r,\text{image, 1.3mm}}$ obtained for synthetic images at 1.3 mm, for models that display a continuum ring at high contrast. Radial diffusion is obtained using Eq.\,\ref{eq:alpha_radial}, using $w_{d}$ values obtained from the fit of the 1D Gaussian, and two different values for $w$; we fix $w$ to 5\,au, which is the radial width of the gas pressure bump in the dust evolution models, and we also consider $w$ inferred from continuum observations, which is obtained from the distance between the ring position and the nearest minimum as in \cite{Dullemond2018}. Symbols (*) indicate that the ring morphology deviates from a Gaussian in the radial intensity profile, meaning that the reported results are less robust. Column 1: Model. Column 2: initial conditions of radial diffusion. Column 3: Stokes parameter computed from dust evolution models. Column 4: derived radial diffusion for synthetic data at 1.3 mm using Stokes number from column 3. Column 5: Stokes parameter calculated assuming that all discs are gravitationally stable. Column 6: derived radial diffusion for synthetic data at 1.3 mm using Stokes number from column 5.  Column 7: Stokes parameter calculated assuming that continuum emission is optically thin. Column 8: derived radial diffusion for synthetic data at 1.3 mm using Stokes number from column 7. Column 9: criteria to set the width of the gas pressure bump.}
    \label{table:models_radialdifussion_w_13mm}
\end{table*}

\begin{figure*}
    \includegraphics[width=2\columnwidth]{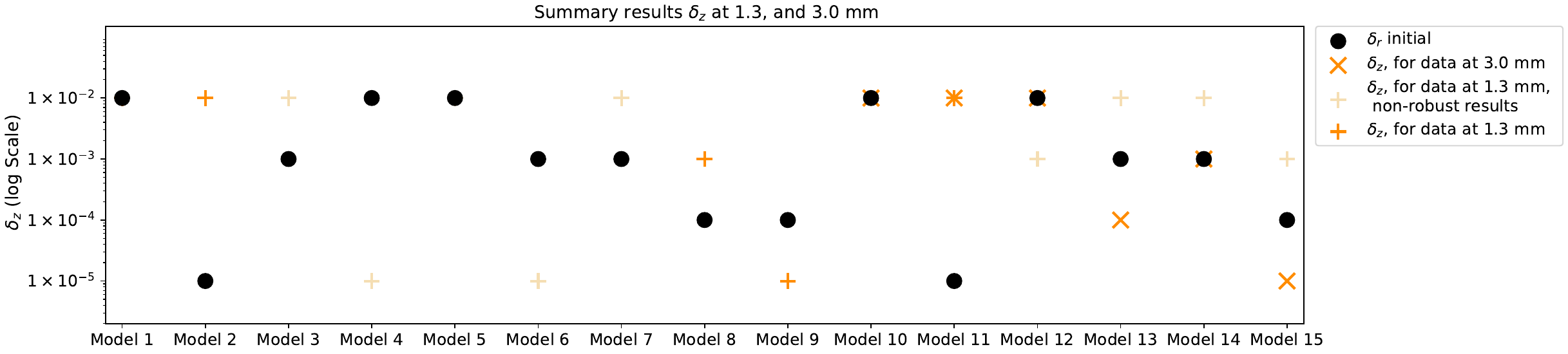}
    \caption{Summary results of vertical diffusion for data at 1.3 and 3.0 mm.}
    \label{fig:summary_vertical_13_and_3mm}
\end{figure*}

\subsection{Vertical dust turbulence}
\label{sect:results-vertical}
Figures \ref{fig:profiles_13mm-1} and \ref{fig:profiles_13mm-2} show radial intensity profiles of synthetic data for all dust evolution models from 1 to 15 and all the best models we computed to recover the level of vertical diffusion. The fit of the radial intensity profiles is done along the semi major axis, following the methodology described in Sec.\,\ref{sect:methods1}; for each synthetic image, we generate different models computed for four different settling configurations $\delta_{z} = [1\times10^{-5},1\times10^{-4}, 1\times10^{-3}, 1\times10^{-2}]$, and we evaluate the performance of each model comparing the radial intensity profiles of the models and the image along the semi-minor axis. As discussed by \cite{Antilen2026}, comparing models along this axis is key to distinguish between models due to the gap filling effect. We present our vertical diffusion estimates for synthetic data at 1.3 and 3.0 mm ($\delta_{z, \text{image\,1.3\,mm}}$ and $\delta_{z,\text{image\,3.0\,mm}}$, respectively) for all models in Table\,\ref{table:models_verticaldifussion}; we also present a summary of the vertical diffusion results for the data at 1.3 and 3.0 mm in Fig.\,\ref{fig:summary_vertical_13_and_3mm}. Figures \ref{fig:residuals_13mm} and \ref{fig:residuals_13mm-2} display residual maps for the best models computed for all cases (models 1-15). Residuals are defined as $(\text{I}_{v, \text{im}}-\text{I}_{v, \text{model}})/(\text{I}_{v, \text{im}})$, where $\text{I}_{v, \text{im}}$ and $\text{I}_{v, \text{model}}$ are the radial intensity profiles along the semi-minor axis in the synthetic data and the model, respectively. We analysed synthetic observations at 1.3 mm (Fig.\,\ref{fig:gallery_13mm}), and additional analysis was performed for the data at 3.0 mm only for the models that include gas pressure bumps (10-15), in order to test whether optically thinner observations could potentially give a better estimate of vertical diffusion.\\
Our results show that several models approach the data along the semi-major axis but show no complete agreement with the data; for this reason we establish a goodness-of-fit threshold of 0.1 for each model; a model's fit is deemed robust if its average residual within 80 au is less than or equal to 0.1, in at least two of the four configurations of vertical diffusion considered; the fit is categorized as robust for models 1, 2, 8, 9, and 11 in the case of data at 1.3 mm; and for models 10, 11, 12, 13, 14 and 15 for the data at 3.0 mm; the cases that are considered non robust are labeled with a symbol (*) in Table \ref{table:models_verticaldifussion}. All models computed at 3.0 mm show excellent agreement with synthetic data along the semi-major axis, in contrast to models at 1.3 mm; this is because the procedure employed in this work requires the continuum emission to be optically thin, as discussed by \cite{Antilen2026}. In several cases, our models do not reproduce the substructures in the inner disc, for example, Models 1 and 2 at 1.3 mm; this is most likely because the inner disc is generally more optically thick than the outer disc, being more difficult to reproduce using this method.\\
In Columns 3 and 4 of Table \ref{table:models_verticaldifussion}, the inferred values for $\delta_{z, \text{image\,1.3\,mm}}$ and $\delta_{z,\text{image\,3.0\,mm}}$ that we report correspond to the best models; these are the models that show the smallest average residual within a radius of 80 au for all cases. We set this criterion for all models because this radial range contains most of the mass of all discs and this radius also encloses the gas pressure bump and the continuum ring in the case of Models 10-15. In fact, the critical radius in the initial density profile in the models \citetalias{Pinilla2021} is taken to be 80\,au.\\
From the results in Table \ref{table:models_verticaldifussion} and Fig.\,\ref{fig:summary_vertical_13_and_3mm}, we notice that the models systematically do not recover the  vertical diffusion value $\delta_{z}$ used in the dust evolution models, where the same trend is observed for the data at 1.3 and 3.0 mm. Only models 1, 5, and 10 retrieve the initial conditions of vertical diffusion from dust evolution models for the data at 1.3 mm, and models 5 and 10 only partially approach the data along the semi-major axis. In the case of the data at 3.0 mm, models 10, 12 and 14 recover the initial conditions from dust evolution models, and our fit of the data is considered robust in those cases. \\
Overall, this method does not recover the values of the vertical diffusion assumed in the dust evolution models, and there are no clear trends: in some cases, this approach retrieves a larger vertical diffusion than the initial condition, and in other cases, it displays a smaller vertical diffusion; although interestingly, vertical diffusion tends to be recovered for the most turbulent cases.
These differences can be explained by the difficulty of reproducing the complexity of the actual dust density and grain size distribution within the dust evolution models, as our models rely on several limiting assumptions; they assume a power law dust density distribution to describe the dust size distribution, which is fixed with radius, a maximum grain size $a_{\text{max}}$ constant with radius, and a constant gas-to-dust ratio. To test whether a change in the power law exponent that describes the grain size distribution could impact our results or not, we performed additional simulations; and also conducted an experiment in which we changed the maximum grain size $a$ for one of the models. We describe the motivation to perform these tests and discuss their results in \textbf{Sec.\,\ref{sect:discussion-vertical}}.

\subsection{Radial dust diffusion}
\label{sect:results-radial}
\begin{figure*}
	\includegraphics[width=0.8\columnwidth]{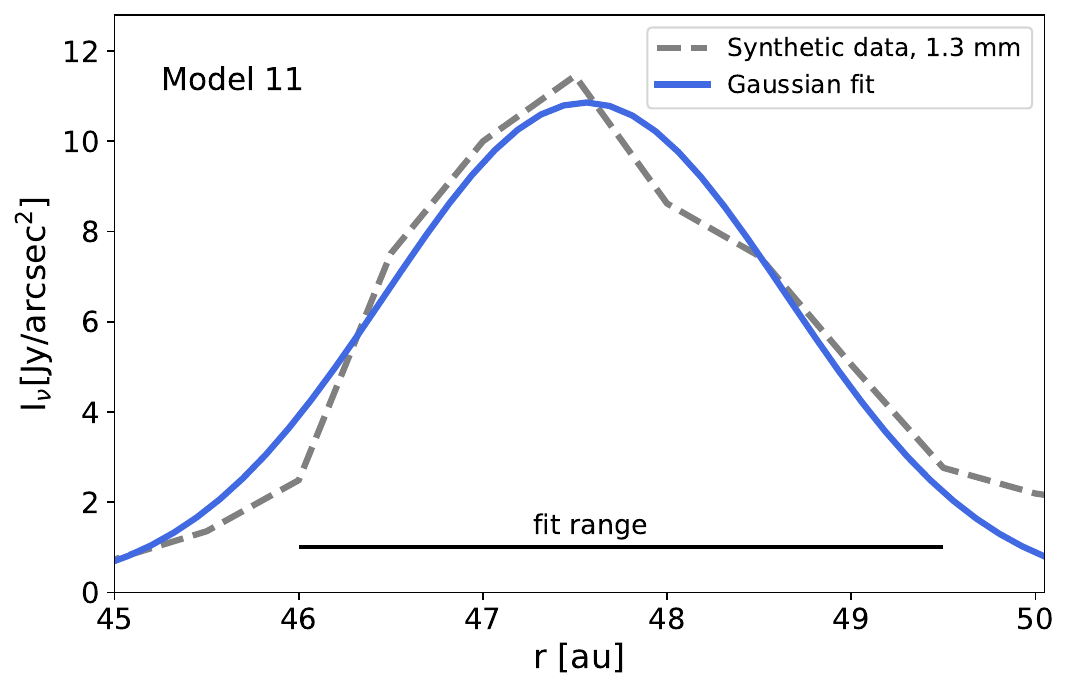}
    \includegraphics[width=0.808\columnwidth]{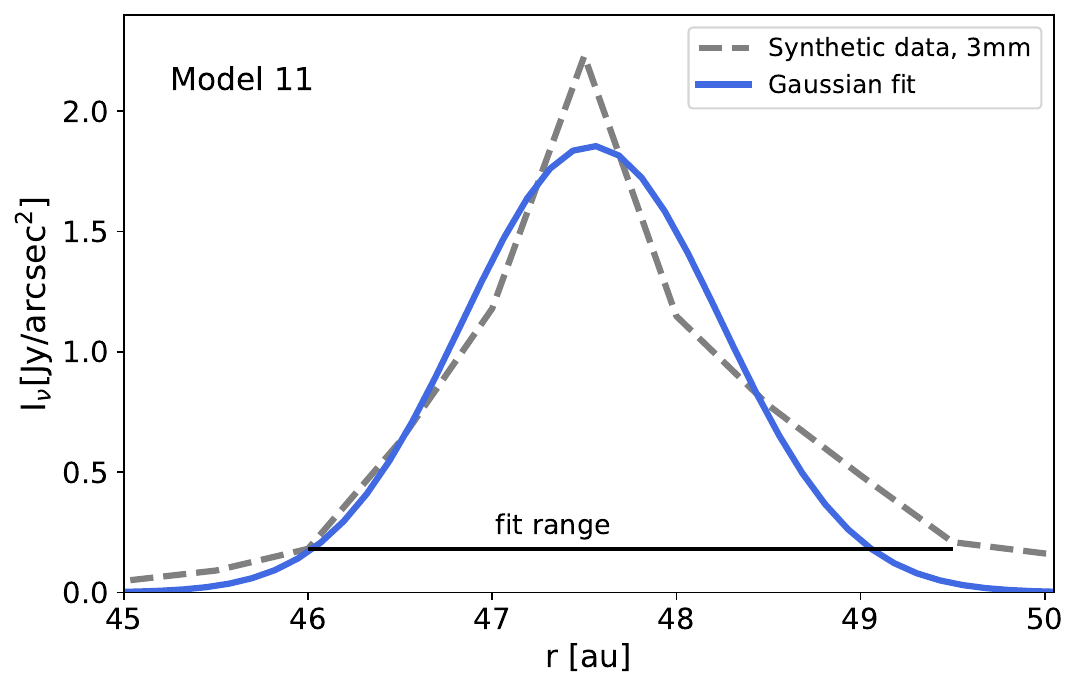}
    \includegraphics[width=0.8\columnwidth]{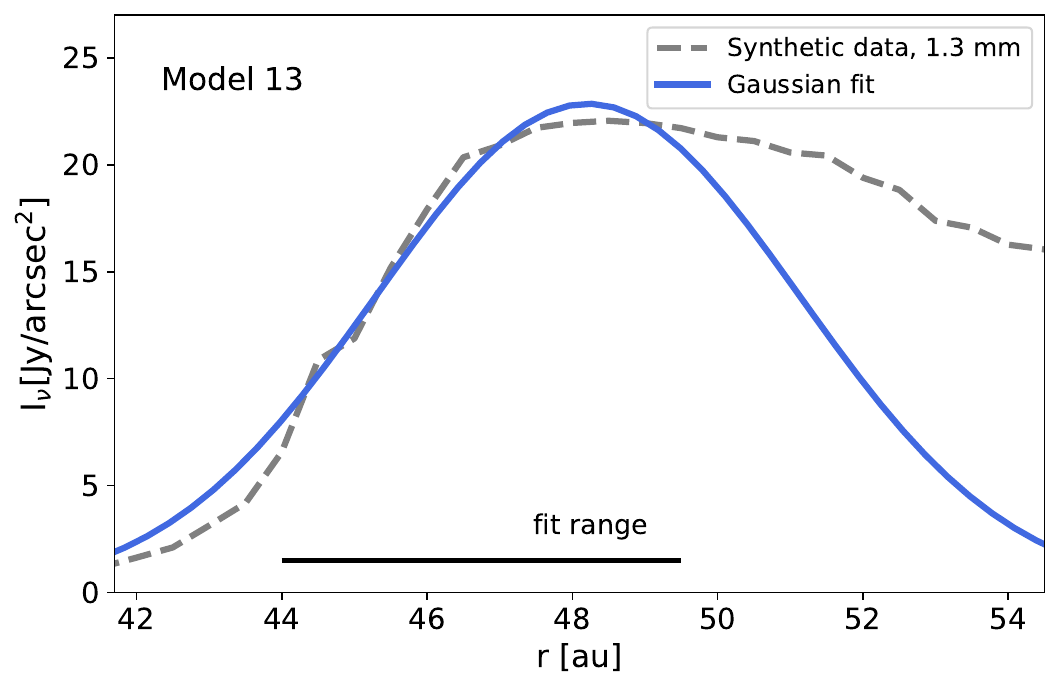}
    \includegraphics[width=0.79\columnwidth]{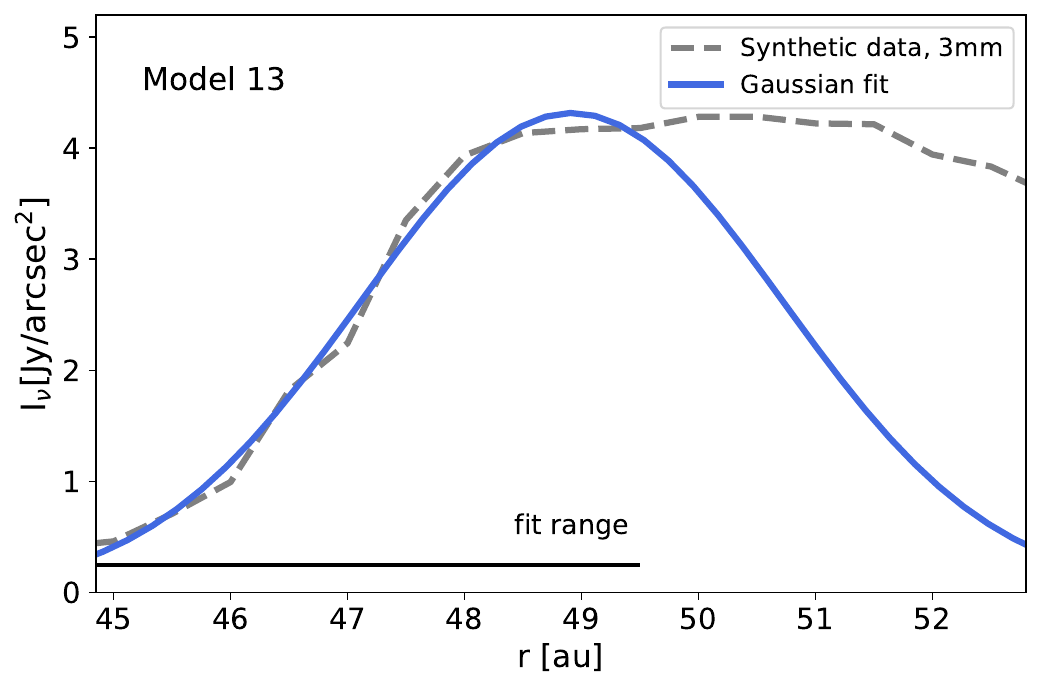}
    \includegraphics[width=0.8\columnwidth]{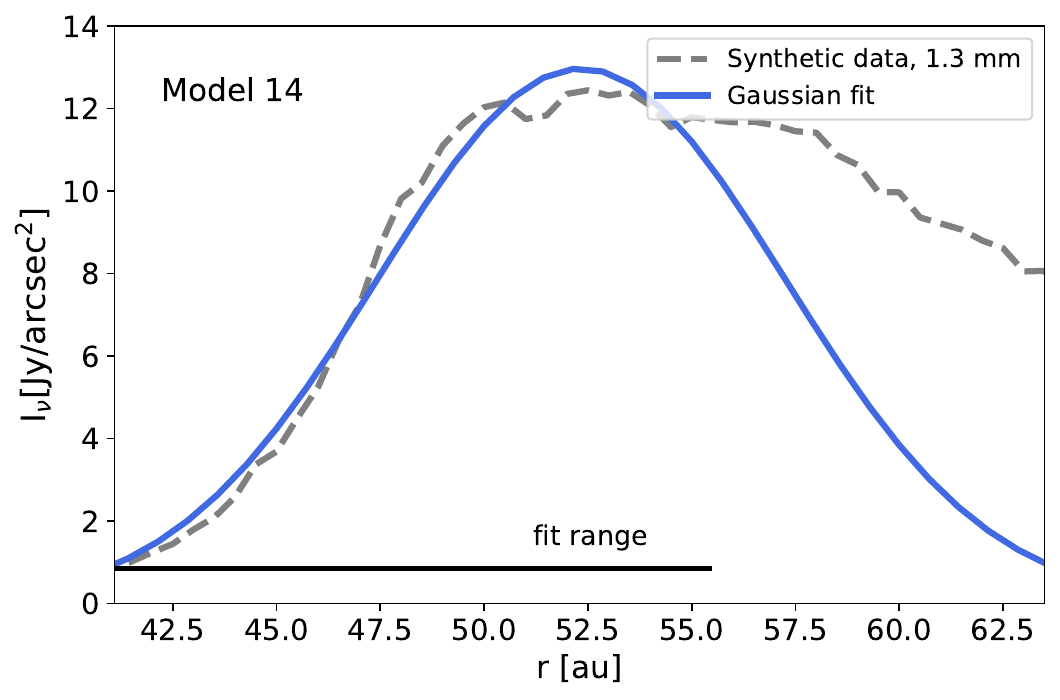}
    \includegraphics[width=0.82\columnwidth]{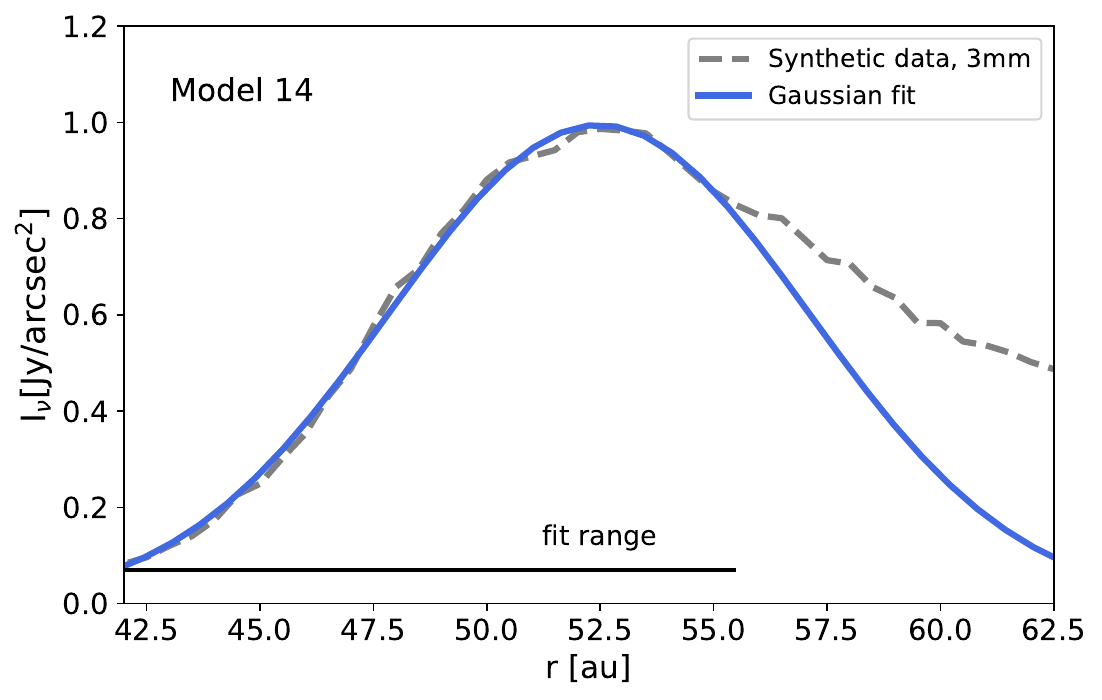}
    \includegraphics[width=0.8\columnwidth]{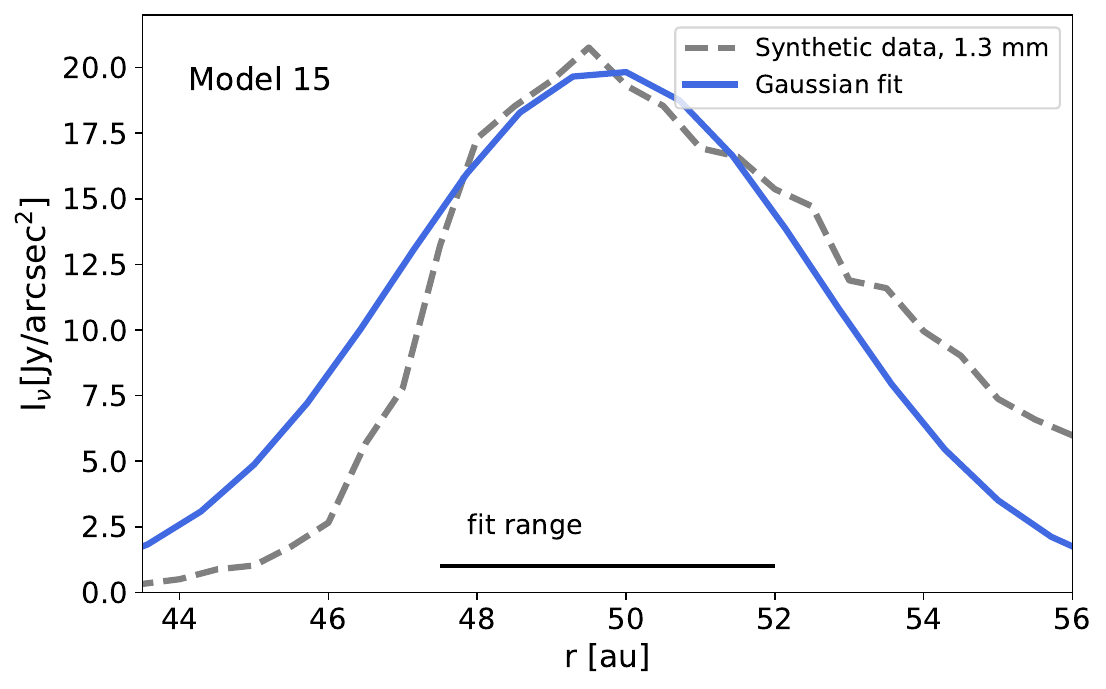}
    \includegraphics[width=0.78\columnwidth]{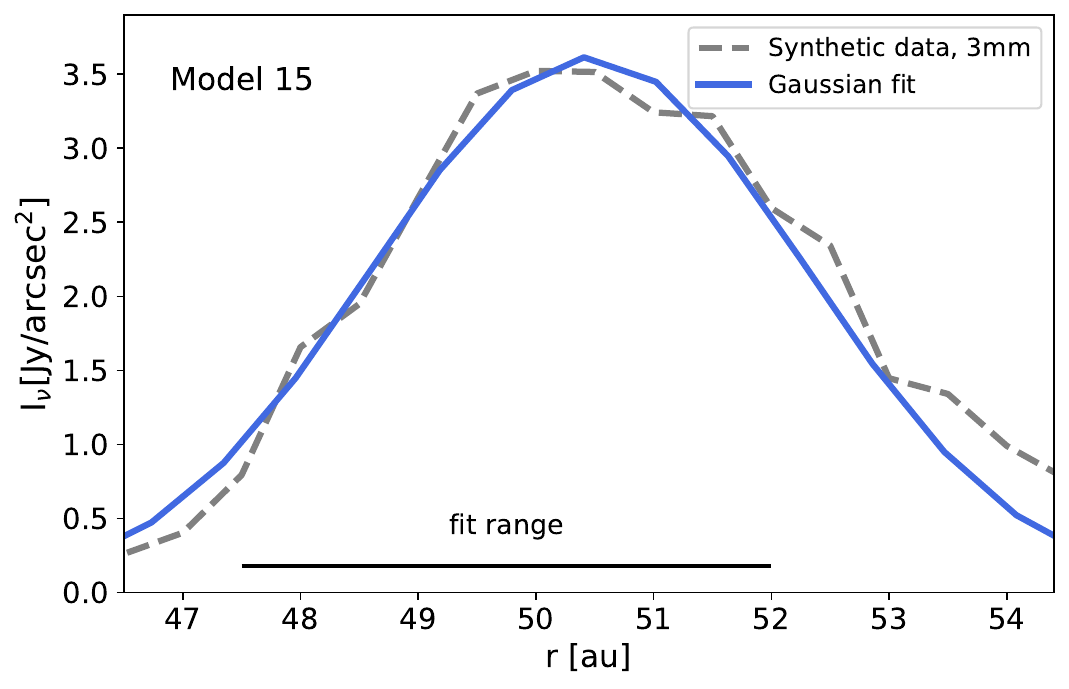}
    \caption{Gaussian fit of the rings, for the discs that display a continuum ring at high contrast, for models at 1.3 and 3.0 mm. The grey dashed line shows the synthetic data and the blue line shows the best fit. The bar with the label of "fit range" indicates the radial range within which the fit was done to the data, and it is selected as the region that most closely aligns with a Gaussian shape.}
    \label{fig:gaussian-fit}
\end{figure*}

\begin{figure}
    \includegraphics[width=1\columnwidth]{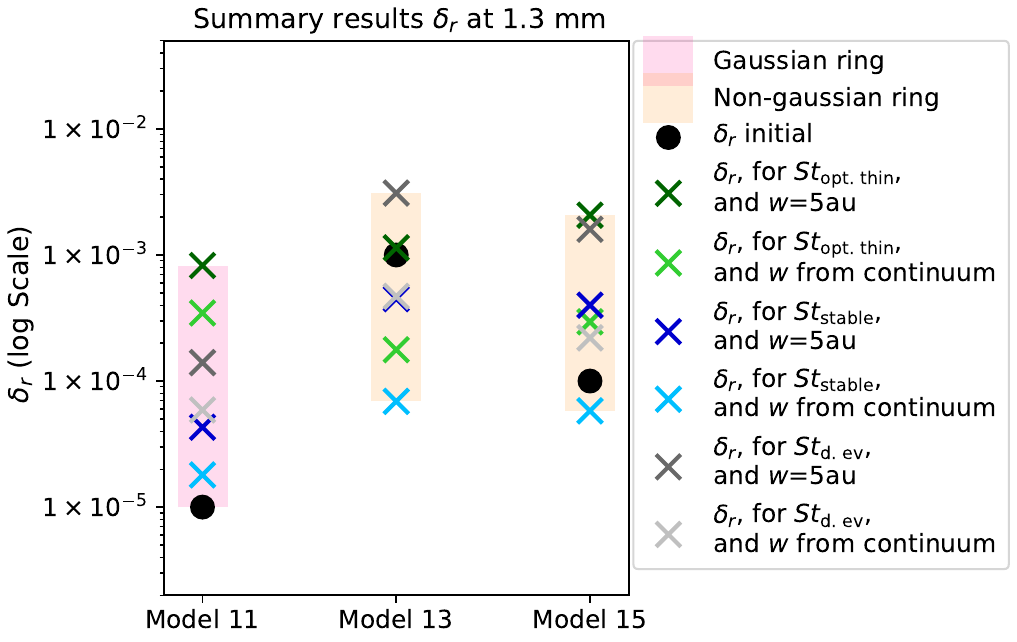}
    \caption{Summary results of radial diffusion for data at 1.3 mm.}
    \label{fig:summary_radial_13mm}
\end{figure}

\begin{figure}
    \includegraphics[width=1\columnwidth]{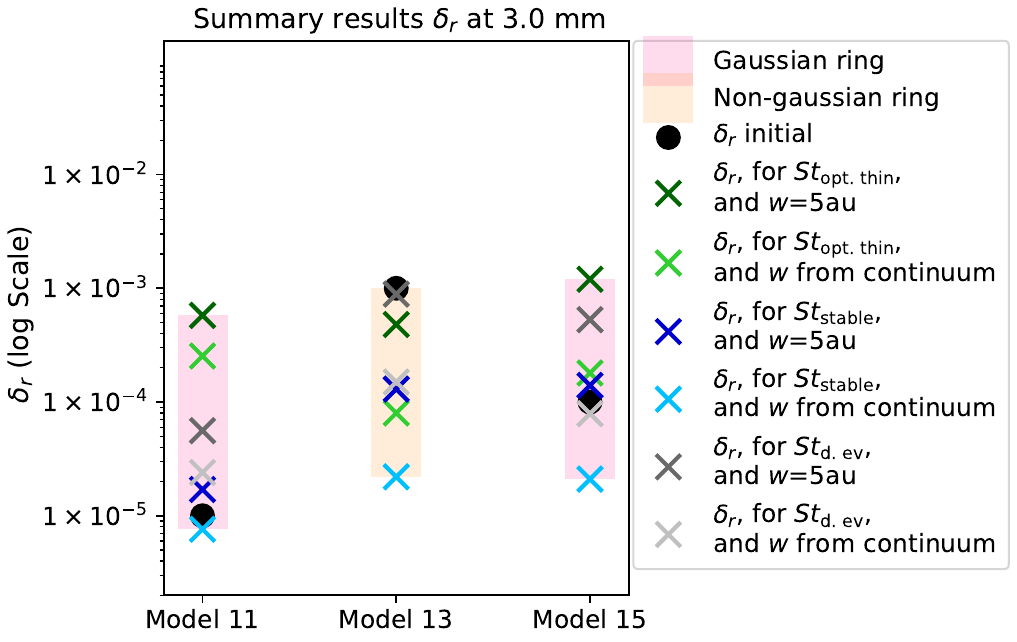}
    \caption{Summary results of radial diffusion for data at 3.0 mm.}
    \label{fig:summary_radial_3mm}
\end{figure}

To compute radial diffusion, we select models from \citetalias{Pinilla2021} that meet the following conditions: include gas pressure bumps on the outer disc, display rings in high contrast, and also show efficient dust trapping. The models that meet these conditions are Model 11, 13, and 15. As discussed in \citetalias{Pinilla2021}, these models show a significant accumulation of particles at maximum pressure and a significant increase in the maximum grain size at the location of maximum pressure, which reaches a size of at least 0.1 cm in all cases. We also applied the analysis to Model 14 since it shows a continuum ring at high contrast, although it does not display efficient trapping; we discuss the results for this individual case at the end of this Section. For all these cases, we measured the radial diffusion directly from the width of the rings in the face on images at 1.3 and 3.0 mm, following the method of \cite{Dullemond2018} described in Sec.\,\ref{sect:methods2}; these face on images are not-convoluted by the circular beam. As described earlier, the method we use enables us to measure $\alpha/St$ using Eq.~\ref{eq:alpha_radial}. To compute radial diffusion, we consider the Stokes parameter "median ($\bar{\rm{St}}_{\rm{ring}}$)" from dust evolution models, and also consider two different Stokes parameters estimated directly from the continuum images using two different approximations; we name these Stokes parameters as $St_{\text{stable}}$ and $St_{\text{optically thin}}$, the motivation to calculate these two other Stokes parameters is the fact that when analysing observations we always need an estimate on $St$, as gas surface densities, grain sizes and dust volume densities are usually unknown from observations.\\ 
To calculate $\bar{\rm{St}}_{\rm{ring}}$, we obtain a Stokes number from dust evolution models that is representative of the grains that dominate the dust mass within the ring ($40\,\rm{au}<$\,r\,$<60\,\rm{au}$). For this purpose,  we calculate an integrated grain size Stokes number and weight it to the dust surface density within the ring, as follows:
\begin{equation}
\bar{\rm{St}}_{\rm{ring}}=\frac{\int_{a_{\rm{min}}}^{a_{\rm{max}}} St{(r,a)} \Sigma_d (r,a)}{\int_{a_{\rm{min}}}^{a_{\rm{max}}} \Sigma_d (r,a)}.
\label{eq:den-weighted-St}
\end{equation}
We take the median values within the ring of this density-weighted Stokes number ($\bar{\rm{St}}_{\rm{ring}}$) to calculate the radial diffusion, and the values of "median ($\bar{\rm{St}}_{\rm{ring}}$))", with their corresponding radial diffusion, are given in Tables \ref{table:models_radialdifussion_w_13mm}.\\
We compute $St_{\text{stable}}$ the same way as in \cite{Dullemond2018}; we assume that the Toomre parameter must be greater than 2, which implies that all discs must be gravitationally stable. The Toomre parameter is given by:
\begin{equation}
Q_{\text{Toomre}} = \frac{c_{s}\Omega_{K}}{\pi G\Sigma_{g}},
\label{eq:toomre-parameter}
\end{equation}
\noindent where $c_{s}$ is the isothermal sound speed $c_{s}= \sqrt{k_{B}T_{g}/\mu m_{p}}$, $\Omega_{k}=\sqrt{GM_{*}/r^{3}}$ is the Keplerian frequency, $G$ is the gravitational constant, and $\Sigma_{g}$ is the gas surface density. To compute $c_{s}$, we calculate the gas temperature $T_{g}$ using the power law $T=160\,\text{K}\,(r/au)^{-0.5}$, which is assumed in \citetalias{Pinilla2021} as for a disc where the temperature is set by stellar irradiation. From Eq.\,\ref{eq:toomre-parameter}, we find $\Sigma_{g}<35.63$ g/cm$^{2}$ at a radius of 52 au, which is the position of the ring, and replace this value in the formula of the Stokes parameter in Eq.\,\ref{eq:stokes-epstein}. Finally, to calculate $St_{\text{stable}}$ from Eq.\,\ref{eq:stokes-epstein}, we consider the grain size that emits the most at 1.3 mm, which corresponds to $a=228.80\,\mu m$ (i.e., the peak of Ricci opacities \citep{Ricci2010} in ALMA Band 6 (1.3 mm)), and the density of the dust grains in the Ricci opacities prescription, which is $\rho_{\text{grain}}=0.85$ g/cm$^{3}$. We assume these values because all synthetic images that we analyse in this work were calculated assuming the properties of the Ricci prescription. From these approximations and using the  upper limit of the gas surface density, we find $St_{\text{stable}} = 8.56\times 10^{-4}$, and report this value with their corresponding radial diffusion in Table \ref{table:models_radialdifussion_w_13mm}.\\
We calculate $St_{\text{optically thin}}$ assuming that the continuum emission is optically thin. Using the approximation of \cite{Hildebrand1983}, we assume that the dust mass is given by
\begin{equation}
M_{\text{dust}}=\frac{d^{2}F_{v}}{k_{v}B_{v}(T)}
\label{eq:dust-mass}
\end{equation}
where we assume $k_{v}=2.3$ cm$^{2}$g$^{-1}(\nu/230\text{GHz})^{0.4}$ and a temperature of 20 K to calculate the blackbody surface brightness $B_{v}$. We first calculate the gas mass using Eq.\,\ref{eq:dust-mass} assuming a dust to gas ratio of 0.01, and compute the flux values $F_{\nu}$ of each model, in face-on synthetic images at 1.3 and 3.0 mm, convoluted by a circular beam of 0.04"; the disc flux was calculated by spatially integrating the radial intensity profile across the disc's entire surface. We consider the gas surface density profile from \cite{Lynden_Bell1974}:
\begin{equation}
\Sigma_{\text{gas}}=\Sigma_{0}\left(\frac{r}{R_{c}}\right)^{-\gamma}\text{exp}\left[-\left(\frac{r}{R_{c}}\right)^{2-\gamma}\right],
\label{eq:gas-surface-density}
\end{equation}
and set $\gamma=1$, and $R_{c}=80$ au as in \citetalias{Pinilla2021}; we derive $\Sigma_{0}$ by integrating the surface density profile over the total surface area of the disc, and set this integral equal to the total mass. In this approximation, we then compute $\Sigma_{\text{gas}}$ at the location of the gas pressure bump at $r=52$ au. Finally, $St_{\text{optically thin}}$ is calculated using Eq.\,\ref{eq:stokes-epstein}, using the derived gas surface density and the same grain properties as for $St_{\text{stable}}$; we report the  values found for $St_{\text{optically thin}}$ in this approximation, with their corresponding radial diffusions in Table \ref{table:models_radialdifussion_w_13mm}.\\
Overall, we found good agreement between median ($\bar{\rm{St}}_{\rm{ring}}$) and $St_{\text{optically thin}}$ for the data at 1.3 and 3.0 mm, since $St_{\text{optically thin}}$ has the same order of magnitude as Stokes number from dust evolution models in three of the four models that display rings \textbf{in} high contrast, showing that this assumption could be a good approximation to the actual Stokes number of the dust grains in the observations, provided that good approximations of $\rho_{\text{grain}}$ and a representative grain size $a$ are also considered. On the other hand, the values of $St_{\text{stable}}$ are smaller than "median ($\bar{\rm{St}}_{\rm{ring}}$)" and $St_{\text{optically thin}}$ in all cases, as expected, since this Stokes parameter is computed for the most massive gas disc possible, as discussed by \cite{Dullemond2018}.\\
Figure\,\ref{fig:gaussian-fit} shows the Gaussian fits of the rings for all the models selected for the analysis, where three of them have efficient trapping. From Fig.\,\ref{fig:gaussian-fit}, we observe that rings from the models that show larger dust radial concentration at the gas pressure maxima (in \citetalias{Pinilla2021}) look more Gaussian in the radial intensity profiles for observations at both 1.3 and 3.0 mm; this is the case for Models 11 and 15; in contrast, model 13, which shows the dust least radially concentrated around the gas pressure maxima among the cases with efficient trapping (as discussed in \citetalias{Pinilla2021}), looks less Gaussian at both 1.3 and 3.0 mm. Model 11, which displays the largest radial concentration of dust grains at the gas pressure bump and the largest maximum grain size at this location, shows the rings most similar to a Gaussian shape from all models, and also shows a narrower ring at 3.0 mm than in 1.3 mm. This is because larger dust grains that are traced at longer wavelengths drift more efficiently towards pressure maxima, resulting in higher concentrations. In particular, within the sample with efficient trapping, Model 13 at 1.3 and 3.0 mm and Model 15 at 1.3 mm clearly show a tail feature on the right side of the ring position, towards the outer disc, which is a typical characteristic observed around a single gas pressure bump in dust evolution models \citep[e.g.][]{Pinilla2018}. This characteristic occurs because the growth and drift timescales are longer in the outer disc, implying that the drifting particles towards the pressure maximum will leave a tail in their concentration. Since the ring morphology in Models 13 and 15 significantly deviates from a Gaussian at 1.3 and 3.0 mm, and 1.3 mm respectively, our measurements of radial diffusion for the rings in those models are not as robust as in the other cases; to differentiate these cases, we label the radial diffusion results with a symbol (*) in Tables\,\ref{table:models_radialdifussion_w_13mm}, and \ref{table:models_radialdifussion_w_3mm}.\\
In Eq.\,\ref{eq:alpha_radial}, we consider $w$ as the real width of the gas pressure bump included in the dust evolution models, and report radial diffusion results for this case, for the data at 1.3 and 3.0 mm in Tables\,\ref{table:models_radialdifussion_w_13mm} and \ref{table:models_radialdifussion_w_3mm}, respectively. As the actual width of the bump can be challenging to obtain from real observations, we also consider $w$ as the distance between the centre of the ring and the nearest minimum, in a manner similar to \cite{Dullemond2018}, and report radial diffusion results for this case, for the data at 1.3 and 3.0 mm in Tables\,\,\ref{table:models_radialdifussion_w_13mm} and \ref{table:models_radialdifussion_w_3mm}, respectively. We present a summary of the radial diffusion results, computed for the three different Stokes numbers and two different $w$ in figures \,\ref{fig:summary_radial_13mm} and \ref{fig:summary_radial_3mm}, for the synthetic data at 1.3 and 3.0 mm, respectively; these figures include exclusively models that display efficient trapping and growing of dust particles.

\subsubsection{Radial diffusion results for synthetic data at 1.3 mm}

In the case of $w$ fixed to 5 au in Table\,\ref{table:models_radialdifussion_w_13mm} for Model 11, we observe that assuming a smaller Stokes number than in dust evolution models ($St_{\text{stable}}$) gives the best approximation of the initial conditions of radial diffusion. In the case of $w$ inferred from continuum images in Table\,\ref{table:models_radialdifussion_w_13mm} for Model 11, we observe that radial diffusion results computed for median ($\bar{\rm{St}}_{\rm{ring}}$) and $St_{\text{stable}}$ show good agreement with the initial conditions of the dust evolution models, since we recover the same order of magnitude as in the initial conditions; and assuming a larger width for the gas pressure bump than the width of dust evolution models gives the best approximation to the initial conditions of the radial diffusion; and the best approximation to the initial conditions is the radial diffusion computed for $St_{\text{stable}}$, the same as for the case of $w$ fixed to 5 au. We only comment on the results for Model 11 in this subsection because this is the only model with a nearly Gaussian radial intensity profile at 1.3 mm.

\subsubsection{Radial diffusion results for synthetic data at 3.0 mm}
In the case of $w$ fixed to 5 au in Table\,\ref{table:models_radialdifussion_w_3mm}, the radial diffusion results for Model 11 and Model 15 for median ($\bar{\rm{St}}_{\rm{ring}}$) and $St_{\text{stable}}$ show good agreement with the initial conditions of the dust evolution models; for Model 11 and Model 15, $St_{\text{stable}}$ gives the best approximation of the initial conditions of radial diffusion. In the case of $w$ inferred from continuum images in Table\,\ref{table:models_radialdifussion_w_3mm}, the radial diffusion results for Model 11 show a good agreement with initial conditions of dust evolution models for median ($\bar{\rm{St}}_{\rm{ring}}$) and $St_{\text{stable}}$, where the closest value to the initial conditions is the radial diffusion computed from $St_{\text{stable}}$; and Model 15 shows a good agreement for radial diffusion in the case of Stokes number  from dust evolution and the optically thin approximation, where the closest value to the initial conditions is the radial diffusion computed for median ($\bar{\rm{St}}_{\rm{ring}}$). We only comment on the results for Models 11 and 15 in this subsection because these are the only models with radial intensity profiles looking nearly Gaussian at 3.0 mm.
\subsubsection{Case of Model 14 at 1.3 and 3.0 mm}
Model 14 is an interesting case because it displays a ring at high contrast in synthetic images at 1.3 and 3.0 mm, but no efficient trapping and growing of dust particles as in the cases of Model 11, 13 and 15 (as discussed by \citetalias{Pinilla2021}). We fitted a Gaussian to the ring to estimate radial diffusion for the three different Stokes parameters calculated previously, even though the shape of the ring deviates from a Normal distribution at 1.3 and 3.0 mm and displays a tail on the right side, looking similar to the shape of the ring for Model 13; from this experiment we found disagreement between the radial diffusion results and the actual initial conditions in most cases, suggesting that the method employed in this work would not be effective for the case of a ring with no efficient trapping or a ring that exhibits a non-Gaussian profile; this idea is reinforced by the results obtained for Model 13 and 15 at 1.3 mm and Model 13 at 3.0 mm, because there is disagreement between our estimates of radial diffusion and the initial conditions in most cases; it is also less likely that a ring has efficient trapping if the intensity profile deviates from a Gaussian profile (as observed in Fig.\,\ref{fig:gaussian-fit}).

\section{Discussion} 
\label{sect:discussion}
\subsection{Vertical turbulence}
\label{sect:discussion-vertical}
As pointed out in Sec.\,\ref{sect:results-vertical}, our models systematically fail to recover the initial conditions of vertical diffusion at 1.3 mm, which can be recovered for only three of the 15 models, where the fit of two of the models (models 5 and 10) does not provide robust results. We performed additional simulations to model the continuum data at 3.0 mm, for models with substructures, to test whether this optically thinner regime could provide better estimates of vertical diffusion, but it was not the case since we successfully recovered the initial conditions of $\delta_{z}$ for only three of the six models with substructures; among these, two differ from the models where $\delta_{z}$ was recovered at 1.3 mm.\\
An interesting finding is that the vertical diffusion conditions imposed in the dust evolution are recovered for the most turbulent models (high $\delta_{z}$) at 1.3 and 3.0 mm, but not for all of them in the case of the data at 1.3 mm, and not for Model 12 in particular, at 1.3 mm. We suggest that the larger discrepancy when $\delta_{z}$ is low is because the actual disc could be geometrically thinner than the one observed in the synthetic image after convolution by the circular beam; and as a result of the convolution, we could estimate larger turbulence than in the models for those cases because the disc would appear geometrically thicker; this could happen when modeling real observations, and this potential issue accents the critical need for high angular resolution observations to fully resolve the radial and vertical structures. These results also suggest that geometrically thick discs, which are more likely to be affected by large vertical diffusion, are the best targets to estimate the settling strength using the gap-contrast method, since in those cases the vertical dust distribution will less likely be smeared out by the beam resolution, even at very high resolution.\\
The fact that it is challenging to extract $\delta_{z}$ from the radiative transfer modeling was previously known \citep[e.g.][]{Pinte2016,Villenave2025, Antilen2026}, and this was indeed one of the reasons that motivated us to perform the experiment presented in this paper. As discussed by \cite{Antilen2026}, there are two main degenerate quantities when trying to measure $\delta_{z}$ from the modeling; these are $St$ and the dust opacities. In \cite{Antilen2026} it is also shown that incorrect assumptions on the geometry of the gas disc could also influence the results in some cases, when substructures in the disc remain unresolved.\\
In the experiments presented in this paper, the modeling is not influenced by assumptions on dust opacities, since both synthetic images and models of those images are computed for the same optical properties of dust. However, the degeneracy between $\delta_{z}$ and $St$ remains; although we have information on the Stokes parameter $St$ from the dust evolution models, we do not input any information on $St$ into our models; this is because the key part of the procedure employed in this paper is to build a profile of dust surface density iteratively for a given grain size distribution, and $St$ is therefore computed for this updated dust surface density profile and grain size distribution accordingly.\\
The discrepancy between the inferred vertical diffusion parameter obtained from the gap-contrast method and the initial value $\delta_{z}$ in
the dust evolution models likely arises from three main assumptions that are used in this method: a constant gas-to-dust ratio across the disc, a maximum grain size $a_{\text{max}}$ that is constant with radius, and our assumptions on the grain size distribution as a simple power-law in the entire disc. First, we assume a constant gas-to-dust ratio in our models and use this constant to compute the gas surface density $\Sigma_{\text{gas}}$; assumptions on this factor directly change the parameter $St$ of the dust particles in our models and will directly affect the $\delta_{z}$ that is measured from the radiative transfer modeling as there is a trade-off between the last two quantities to reproduce the observed vertical height of millimetre dust grains. If the dust to gas mass ratio is higher than 0.01, the gas surface density will be lower for the same disc mass, implying that the Stokes of dust particles will be larger and the models will require greater turbulence to lift the dust grains (most sensitive to the corresponding wavelengths) and reproduce the same dust vertical height observed in the synthetic images. Second, the grain size distribution of the dust evolution models is more complex than what we assume in the radiative transfer models, and the maximum grain size $a_{\text{max}}$ varies with radius. The maximum grain size ($a_{\text{max}}$) changes in dust evolution models depending on the values of $\delta_{t}$, $\delta_{r}$ and $\delta_{z}$ that are assumed, as shown in \citetalias{Pinilla2021}. This is because these parameters can set the velocities that dominate the dust dynamics and, hence, different barriers can set the maximum grain size, including settling, drift and fragmentation. To explore how a change in $a_{\text{max}}$ could affect the results, we performed a test in which we modified the assumed maximum grain size for one of the models by approximately one order of magnitude; we further discuss this test and their results in Sec.\,\ref{sect:testmaximumgrainsize}.\\
Finally, dust evolution models may follow a similar power-law distribution to the one assumed in our radiative transfer models $dn(a)$\,$\propto$\,$a^{p = -3.5}da$ when the maximum grain size is set by fragmentation, but the dust size distribution can vary across the radius and in particular with the presence of substructures \citep[e.g.][]{Birnstiel2010, Pinilla2012, Carrasco_gonzalez2019}. When the maximum grain size is set by other processes such as drift and settling, the grain size distribution of the dust deviates from a single power law assumption \citep[e.g.][]{Birnstiel2012, Eriksson2026}. If a power law is assumed, when the maximum grain size is limited by radial drift, the power law index $-p$ that best fits the particle size distribution is smaller than in the fragmentation-dominated regime  \citep{Birnstiel2012}. We performed several tests in which we varied the exponent $p$ of the power law that describes the grain size distribution $dn(a)$\,$\propto$\,$a^{p}da$, and discussed such results in the next sub-section.

\subsubsection{Different power law grain size distribution}
\label{subsubsect:power-law}
Motivated by the results of vertical diffusion that we found (Sec.\,\ref{sect:results-vertical}), we tested whether a change in the grain size distribution could affect our final estimates of vertical diffusion $\delta_{z}$. For this experiment, we selected models 10 and 11, which correspond to the most and least turbulent respectively, and tested different exponents for the power law that we consider in the grain size distribution $dn(a)$\,$\propto$\,$a^{\text{p}}da$. In particular, we test the cases of $p=-2.5, -4.5, -5.5$, and compare them with our previous results computed for $p=-3.5$. We present our results in Fig.\,\ref{fig:model11_powerlaw}, and Table\,\ref{table:power-law}. In Table\,\ref{table:power-law}, we observe that our estimates of radial diffusion remain largely unchanged. For the most turbulent case, which corresponds to Model 10, we can recover the initial conditions of vertical diffusion as before, but for the least turbulent case, which is Model 11, we could not recover the initial conditions of vertical diffusion once more. In columns 5 and 6 we list two values of vertical diffusion because the residuals for these two cases (1$\times10^{-2}$ and 1$\times10^{-3}$) look almost identical, as seen in Fig.\,\ref{fig:model11_powerlaw}, and indeed the ratio between the average residuals is $\sim$0.9. Taken together, these results point to the need for implementing more complex dust size distributions in steady-state dust disc models when trying to retrieve the dust density distribution from continuum observations.

\begin{table*}
	\centering
    Vertical diffusion results for a different power law\\
	\begin{tabular}{lccccccr} 
		\hline
		Model &  $\delta_{z}$ &
        $\delta_{z,\text{image, 1.3 mm}}$ &
        $\delta_{z,\text{image, 1.3 mm}}$ &
        $\delta_{z,\text{image, 1.3 mm}}$ &
        $\delta_{z,\text{image, 1.3 mm}}$\\
         &   &
        p =-2.5 &
        p =-3.5 &
        p =-4.5 &
        p =-5.5 \\
        (1) &  (2) &
        (3) &
        (4) &
        (5) &
        (6) \\
		\hline
        Model 10 &  $1\times10^{-2}$ & $1\times10^{-2}$ & $1\times10^{-2}$ &
        $1\times10^{-2}$, $1\times10^{-3}$ &
        $1\times10^{-2}$, $1\times10^{-3}$ \\
        Model 11 &  $1\times10^{-5}$ & $1\times10^{-2}$ & $1\times10^{-2}$ &
        $1\times10^{-2}$, $1\times10^{-3}$ &
        $1\times10^{-2}$, $1\times10^{-3}$ \\
		\hline
	\end{tabular}
    \caption{Results of vertical diffusion $\delta_{z,\text{image, 1.3 mm}}$ obtained for models 10 and 11 at 1.3 mm. Models consider a different exponent $p$ in the power law of the grain size distribution $dn(a)\propto a^{\text{p}}da$. Column 1: Model. Column 2: initial conditions of vertical diffusion. Column 3: derived vertical diffusion for p=-2.5. Column 4: derived vertical diffusion for p=-3.5. Column 5: derived vertical diffusion for p=-4.5. Column 6: derived vertical diffusion for p=-5.5.}
    \label{table:power-law}
\end{table*}

\subsubsection{Different maximum grain size}
\label{sect:testmaximumgrainsize}
For Model 10 in our sample, which is the most turbulent case with a gas pressure bump, we noticed that there is a significant difference between the maximum grain size that we assume and the actual maximum grain size in the dust evolution models, which motivated us to explore the case of different maximum grain size. We initially assumed $a_{\text{max}}=3000\,\mu m$, but the maximum grain size formed is much smaller and is roughly $a_{\text{max}}=100\,\mu m$ in the inner disc (and smaller than this value at the position of the ring, as shown in \citetalias{Pinilla2021}), so we set a new maximum grain size of $100\,\mu m$ in a new model. Fig.\,\ref{fig:model10-amax_13mm} shows the residual map for the new model, and Table\,\ref{table:model10-amax} shows a comparison between the new vertical diffusion results and the previous estimate. From these results, we observe that the derived vertical diffusion remains unchanged, and we report two values because they show equivalent results, with the ratio between the average residuals being $\sim$0.9 as in the case of the previous test. We argue that the results for a different $a_{\text{max}}$ in radiative transfer modeling will change according to the assumed dust opacities, since the vertical height constrained in the models will always trace the grain size in which the dust has the peak of opacity; in the case of this test, the results remain unchanged because for both values of $a_{\text{max}}$ considered, given the assumed dust opacities, the total dust size distribution will display a similar value for the peak in the opacities, so the vertical height reproduced with radiative transfer modeling corresponds to a comparable grain size. If we had changed $a_{\text{max}}$ by two or three orders of magnitude instead and kept the same dust optical properties, we would have expected a change in the vertical diffusion results, as discussed by \cite{Antilen2026}.

\begin{table*}
	\centering
    Vertical diffusion results for a different maximum grain size\\
	\begin{tabular}{lccccr} 
		\hline
		Model &  $\delta_{z}$ &
        $\delta_{z,\text{image, 1.3 mm}}$ &
        $\delta_{z,\text{image, 1.3 mm}}$ \\
         &   &
        $a_{\text{max}}=100\,\mu m$ &
        $a_{\text{max}}=3000\,\mu m$  \\
        (1) &  (2) &
        (3) &
        (4)  \\
		\hline
        Model 10 &  $1\times10^{-2}$ & $1\times10^{-2}$, $1\times10^{-3}$ & $1\times10^{-2}$  \\
		\hline
	\end{tabular}
    \caption{Results of vertical diffusion $\delta_{z,\text{image, 1.3 mm}}$ obtained for Model 10. Models consider a different maximum grain size $a_{\text{max}}$ in the power law of the grain size distribution $dn(a)\propto a^{\text{-3.5}}da$. Column 1: Model. Column 2: initial conditions of vertical diffusion. Column 3: derived vertical diffusion for $a_{\text{max}}=100\,\mu m$. Column 4: derived vertical diffusion for $a_{\text{max}}=3000\,\mu m$.}
    \label{table:model10-amax}
\end{table*}

\subsection{Radial turbulence}
In general, using the method of \cite{Dullemond2018} we found good agreement between the radial diffusion results computed for Stokes numbers of the dust evolution models "median ($\bar{\rm{St}}_{\rm{ring}}$)" and the turbulence conditions of the dust evolution models, as we recover the same order of magnitude in most cases (synthetic data at 1.3 and 3.0 mm). These results are encouraging and demonstrate that for an efficient dust trap it is possible to recover the underlying radial diffusion.  Interestingly, the radial diffusion computed for "median ($\bar{\rm{St}}_{\rm{ring}}$)" best matches the initial conditions for the synthetic data at 3.0 mm.\\
For the data at 3.0 mm we observe good agreement between the radial diffusion results and initial conditions for "median ($\bar{\rm{St}}_{\rm{ring}}$)" and $St_{\text{stable}}$, in the cases of $w$ fixed to 5 au and $w$ inferred from continuum data simultaneously (Tables\,\ref{table:models_radialdifussion_w_3mm}). In these cases, we recover nearly the value of the dust evolution  conditions in at least two configurations, which does not occur for the synthetic data at 1.3 mm. Interestingly, for model 11 we recover the values closest to the initial conditions at 3.0 mm for both $w$ considered; where the radial diffusion results for median ($\bar{\rm{St}}_{\rm{ring}}$) and $St_{\text{stable}}$ span a range similar to that for model 15; which suggests that we could get better constraints of the radial diffusion conditions for the cases that show most efficient trapping. These findings suggest that data at 3.0 mm have great potential to retrieve the actual radial diffusion conditions from observations. These results also suggest that it would be advantageous to use the approximation of $St_{\text{stable}}$ and to employ data at 3.0 mm because it is more likely that the rings will display a Gaussian profile at this wavelength; we expect this behavior because at longer wavelengths, observations will trace larger grain sizes that are more efficiently trapped in
the center of the ring, and also the emission is optically thinner. \\
As a note of caution in the interpretation of the radial diffusion computed for both approximations, $St_{\text{stable}}$ and $St_{\text{optically thin}}$, it is important to keep in mind that these results could also manifest themselves in observations and would be valid in the cases where we consider a good approximation of the actual density $\rho_{\text{grain}}$ and size $a$ of dust particles, which are currently challenging to estimate with accuracy from observations; therefore, this is an important issue for future research. The prescription of \cite{Dullemond2018} can be complemented with the novel method of \cite{Rosotti2020}, which enables measuring the width of a gas pressure bump from the gas pressure gradient using CO gas observations at high spatial and spectral resolution. This method also offers a complementary way to infer $\delta_{r}/St$ also from the gas pressure gradient, whose results can be compared with the results of the method of \cite{Dullemond2018}. Interestingly, \cite{Rosotti2020} computed $\delta_{r}/St$ for two sources previously analysed by \cite{Dullemond2018}, for the discs around HD 163296 and AS 209, where they found good agreement and tighter constraints on $\delta_{r}/St$. So far, the method proposed by \cite{Rosotti2020} has been applied to a handful of discs because it requires very high-quality data.\\
In summary,  we recover well the values of radial diffusion that are used in the dust evolution models, in contrast to the vertical diffusion. This result can be attributed to the fact that the vertical diffusion calculation includes more assumptions that differ from the dust evolution models, for example, the maximum grain size and the power law of the dust size distribution.

\section{Conclusions} \label{sect:conclusions}
The main goal of the current study was to determine whether we could retrieve the values of vertical and radial diffusion from dust evolution models using the two main established methods in the literature for inferring those quantities from continuum observations; these are the gap-contrast and width of the rings methods. For this purpose, we generated synthetic continuum images at 1.3 and 3.0 mm for the dust evolution models developed by \citetalias{Pinilla2021} and analysed them as real observations. Our main results can be summarized as follows.

\begin{enumerate}

    \item We applied the procedure presented in \cite{Antilen2026} for the fifteen models presented in \citetalias{Pinilla2021} at 1.3 mm, and for the six sub-structured discs at 3.0 mm. In most cases, we cannot recover the values of vertical diffusion imposed in the dust evolution models, which strengthens the idea that this method has different degeneracies that can influence the inferred vertical diffusion, including the Stokes number, disc geometry, the power law distribution assumed for the dust distribution, and the maximum grain size. 
    \item We tested the change in the slope of the power-law dust density distribution for the two models that have the highest (Model 10) and lowest (Model 11) vertical turbulence. Our results show that such assumptions do not change our previous estimates of vertical diffusion. Similarly, a change in the maximum  grain size for Model 10 did not produce better agreement.
    \item We applied the method of \cite{Dullemond2018} that uses the width of the rings to measure the radial diffusion of the dust. We perform these calculations for all models that display efficient trapping and a ring at high contrast in continuum images at 1.3 and 3.0 mm. For these models, we can recover the same order of magnitude as the radial diffusion $\delta_{r}$ from the dust evolution models, using Stokes number from the dust evolution models or different assumptions to compute it. These results suggest that inferring radial diffusion from the width of the rings could provide robust results in the case of efficient trapping, giving valuable insight into the levels of turbulence in protoplanetary discs.
    \item Our estimates of radial diffusion best match the initial conditions of the models in the case of data at 3.0 mm because the underlying assumptions of the method work out  better at optically thinner wavelengths. At longer wavelengths, it is also more likely that the rings will display an intensity profile nearly Gaussian, favoring the calculations.
\end{enumerate}
 Our findings indicate that good estimates of radial diffusion can be obtained using the width of the rings as long as they are the result of efficient dust trapping. These results are encouraging and motivate further research on measuring the width of rings in optically thin wavelengths to obtain constraints on the conditions and origin of turbulence in protoplanetary discs.  

\section*{Acknowledgments}
We thank the referee, whose helpful comments have improved this manuscript, and J.A. thanks Kiyoaki Doi and Dafa Li for helpful comments. J.A. acknowledges the support from the Science and Technology Facilities Council (STFC), part of UK Research and Innovation (UKRI), through a PhD studentship. P.P. acknowledges funding from the UK Research and  (UKRI) under the UK government’s Horizon Europe funding guarantee from ERC (under grant agreement No 101076489)


\section*{Data availability}
The data underlying this article will be shared on request to the corresponding author.



\bibliographystyle{mnras}
\bibliography{references} 




\appendix

\section{Complementary Figures}
\begin{figure*}
    \includegraphics[width=1.7\columnwidth]{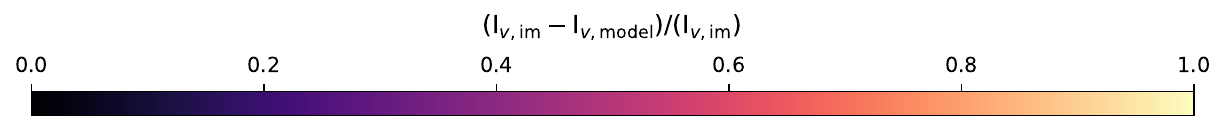}
	\includegraphics[width=0.7\columnwidth]{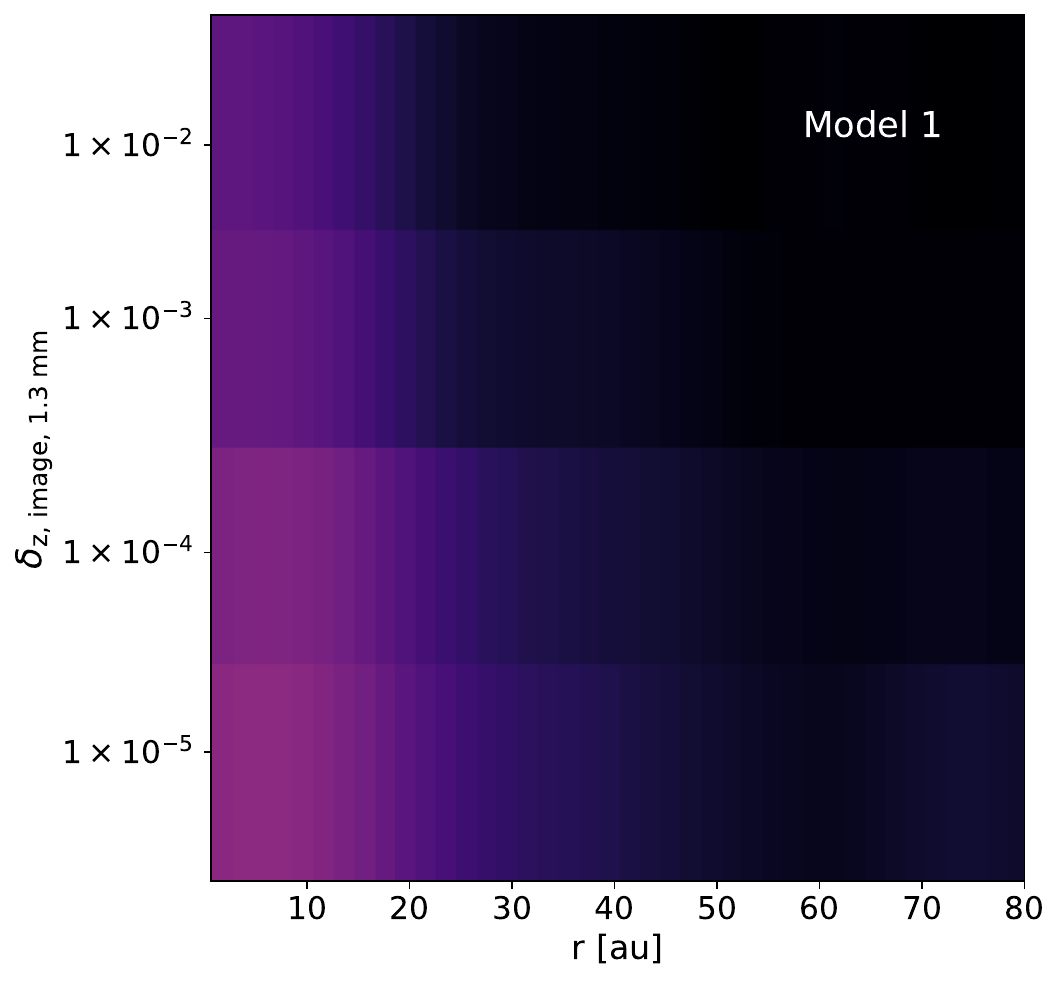}
    \includegraphics[width=0.67\columnwidth]{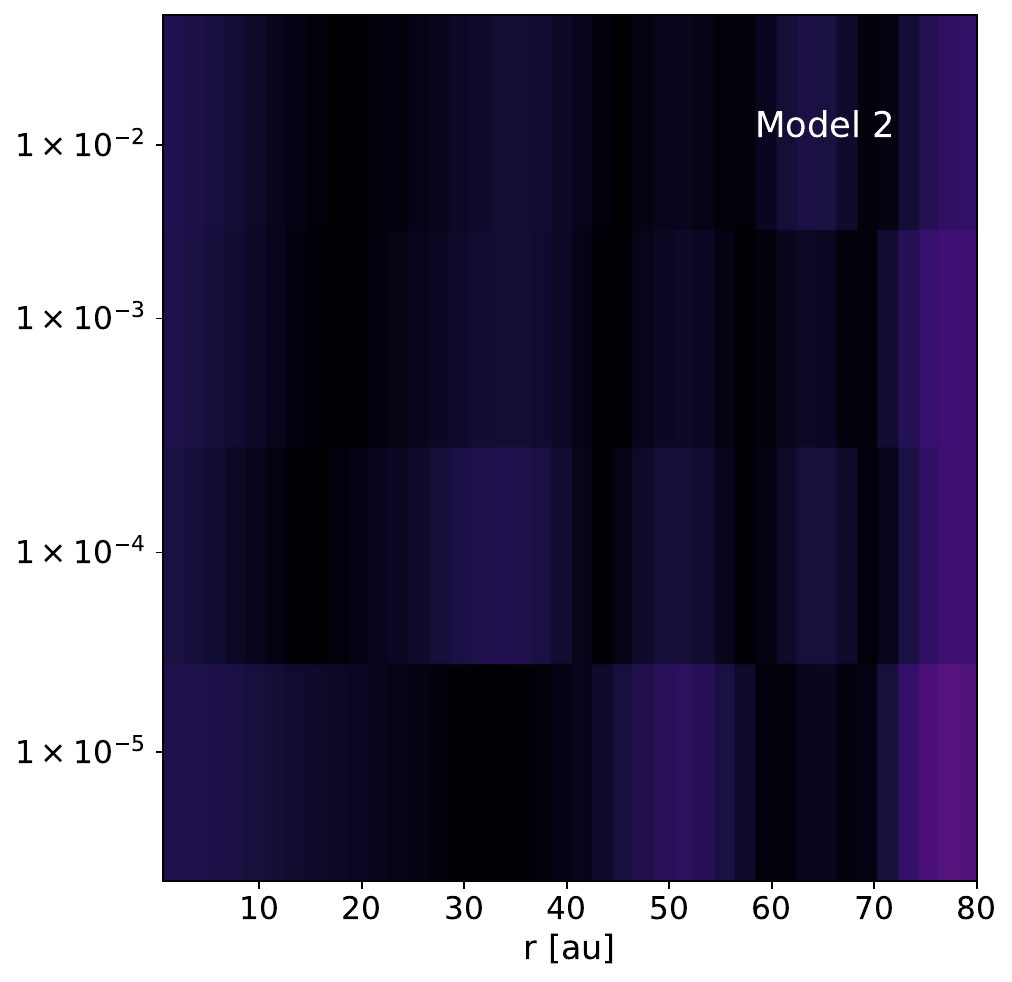}
    \includegraphics[width=0.67\columnwidth]{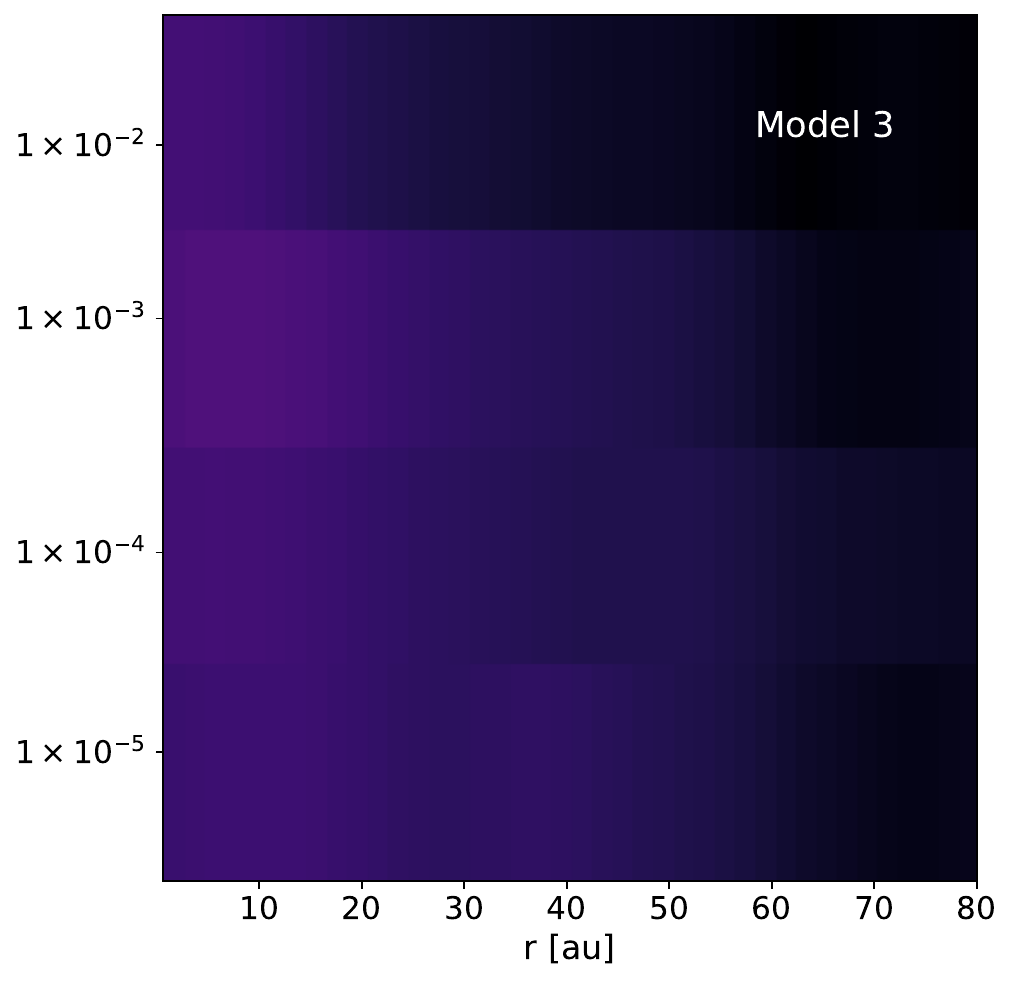}
    \includegraphics[width=0.7\columnwidth]{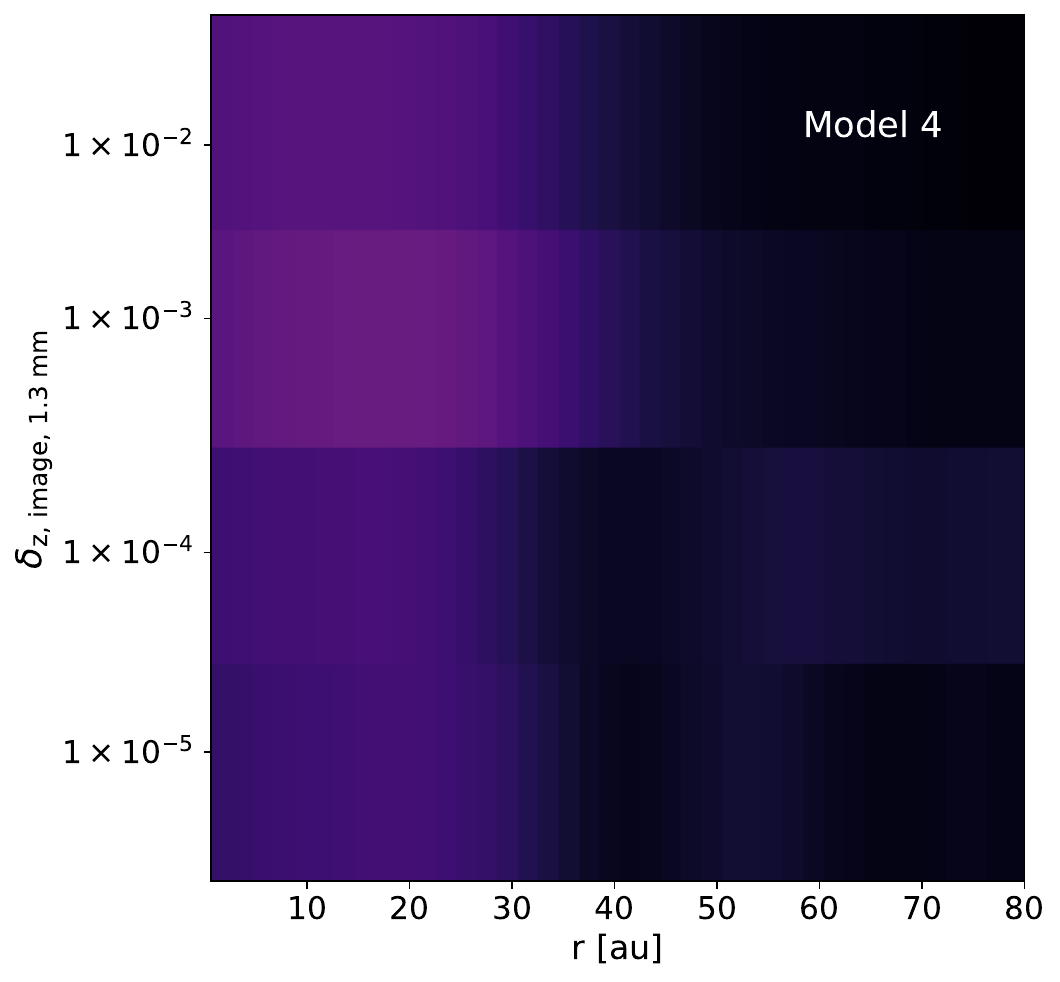}
    \includegraphics[width=0.67\columnwidth]{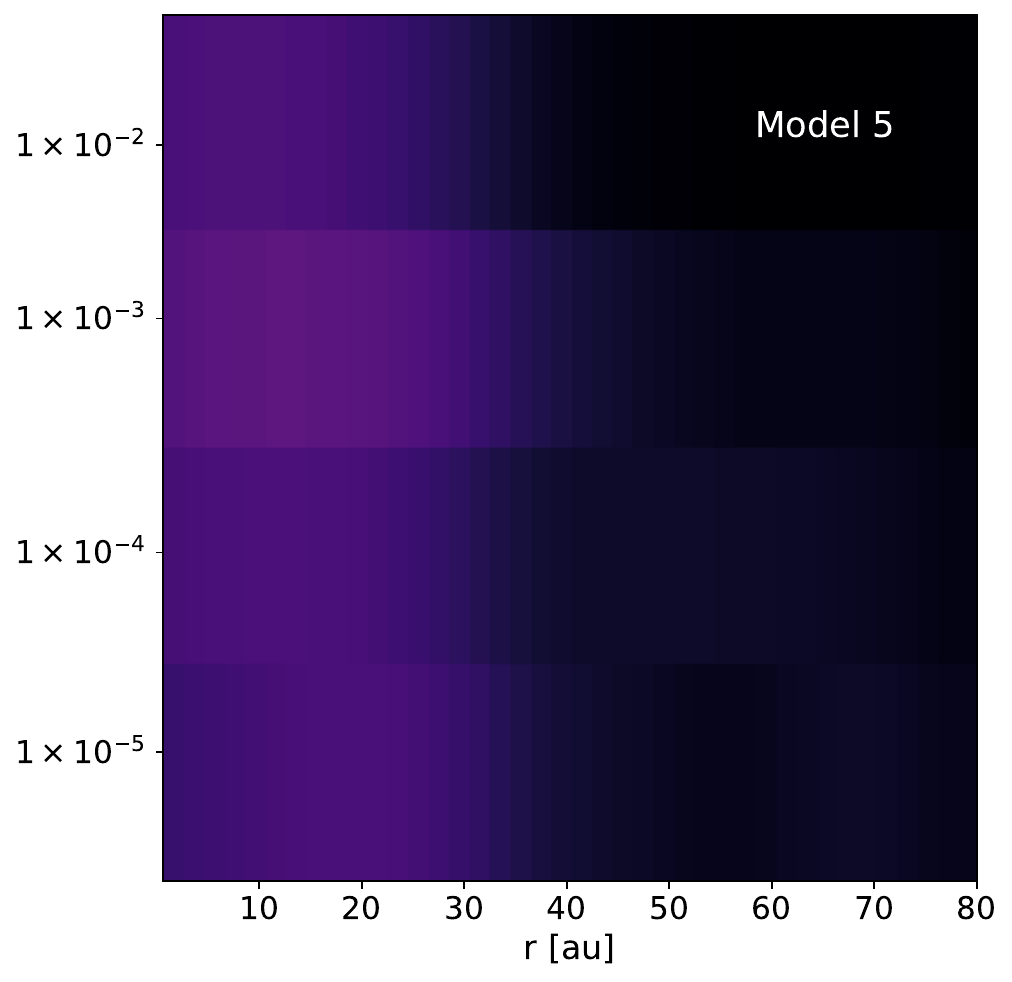}
    \includegraphics[width=0.67\columnwidth]{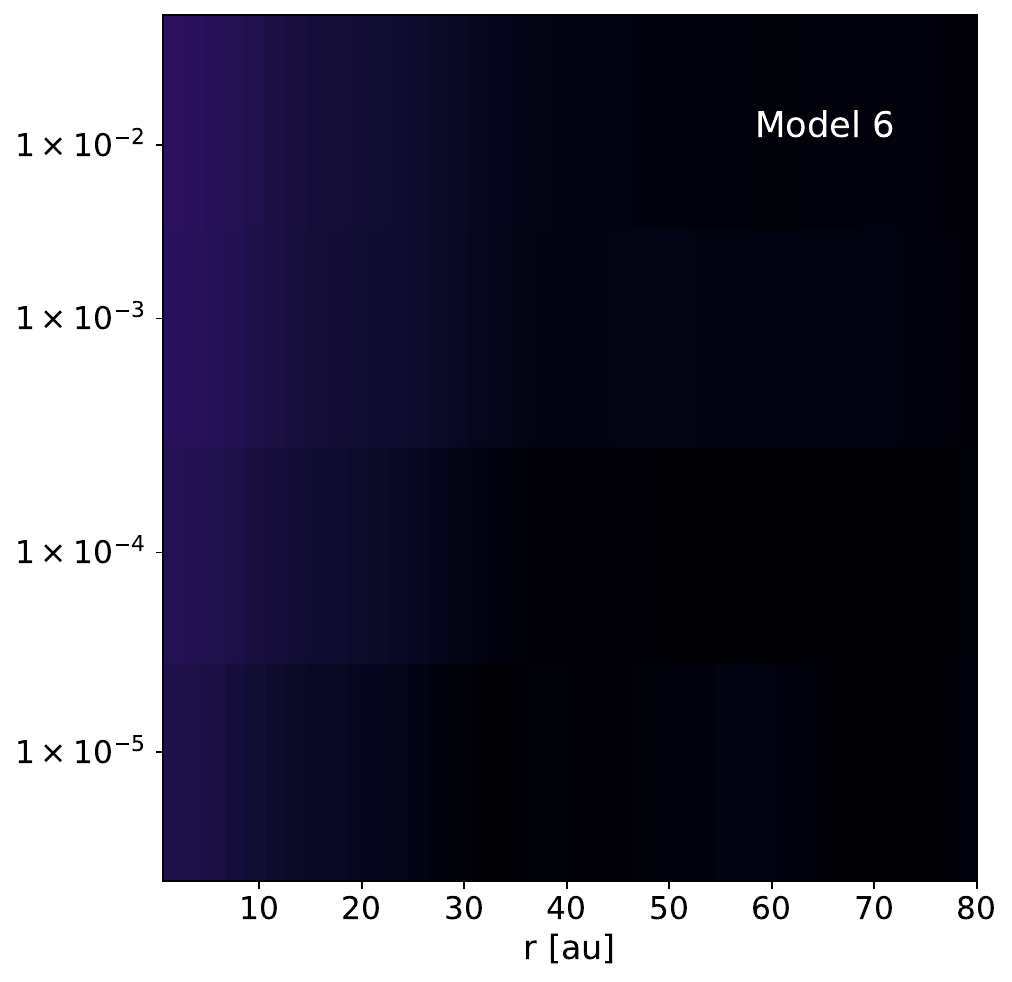}
    \includegraphics[width=0.7\columnwidth]{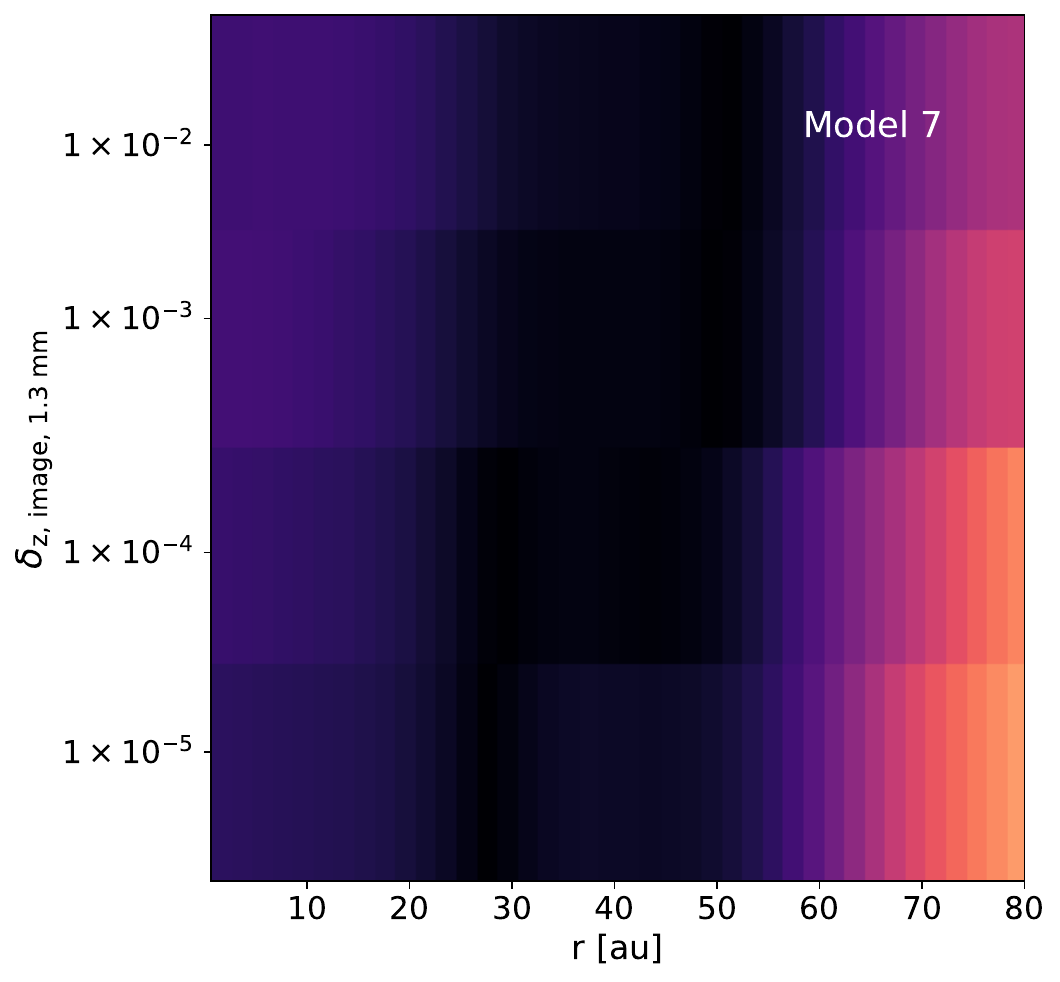}
    \includegraphics[width=0.67\columnwidth]{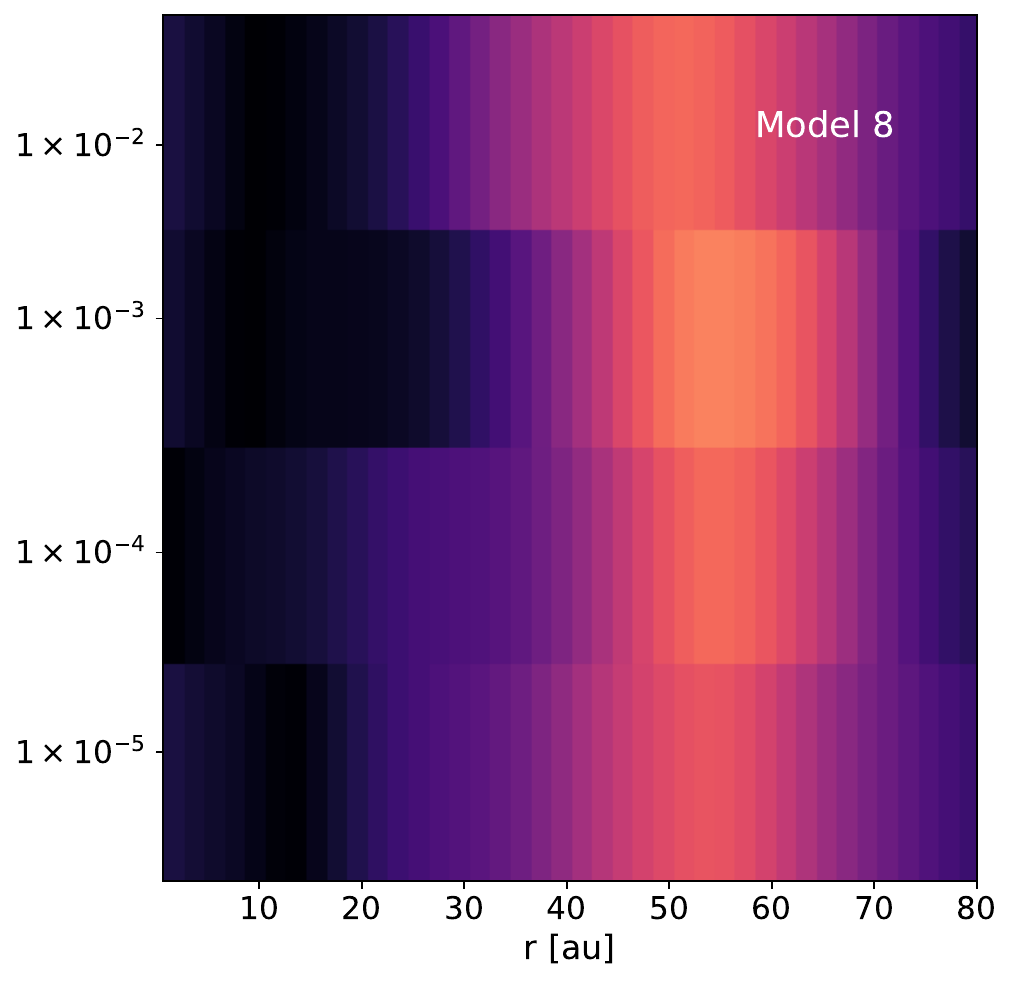}
    \includegraphics[width=0.67\columnwidth]{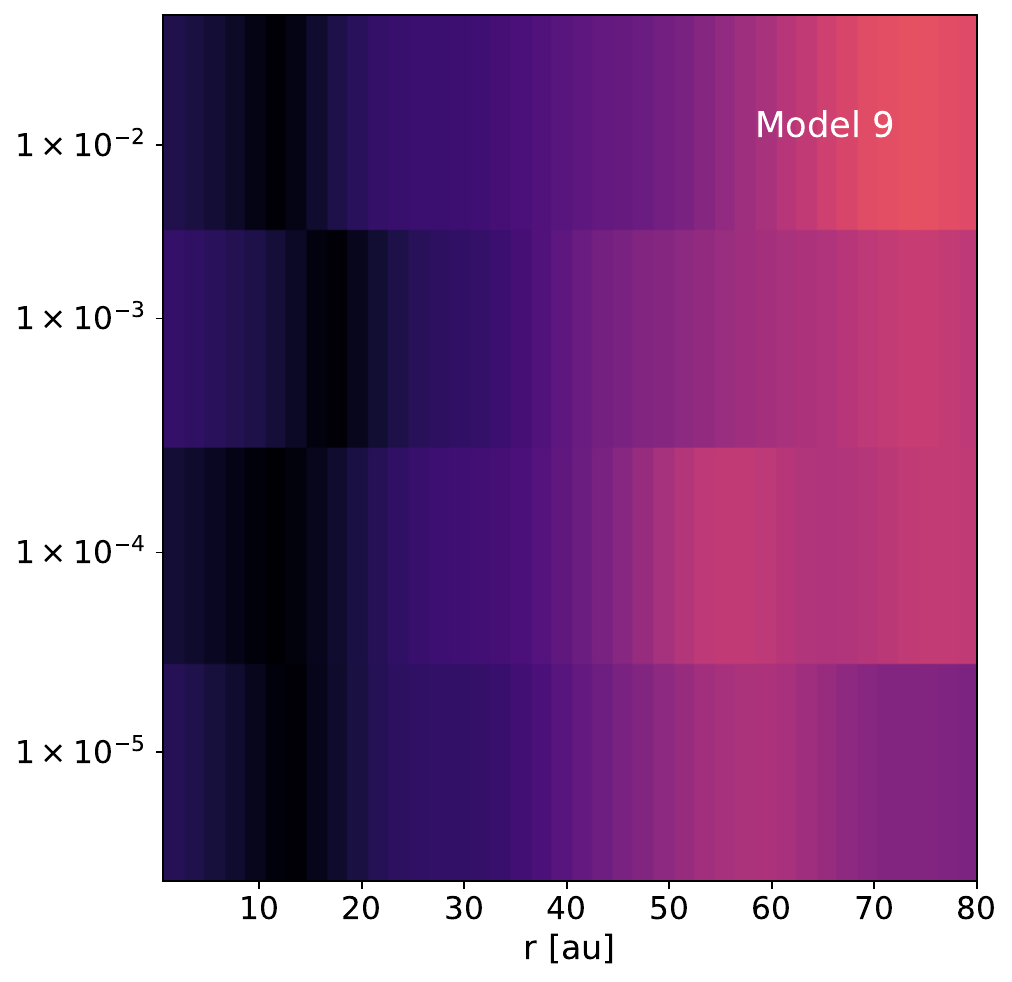}

    \caption{Residuals of models at 1.3 mm. Residuals are defined as $(\text{I}_{v, \text{im}}-\text{I}_{v, \text{model}})/(\text{I}_{v, \text{im}})$. Lighter tones in the colorbar and figures show regions of weaker compatibility of the corresponding model to the data.}
    \label{fig:residuals_13mm}
\end{figure*}

\begin{figure*}    
    \includegraphics[width=0.7\columnwidth]{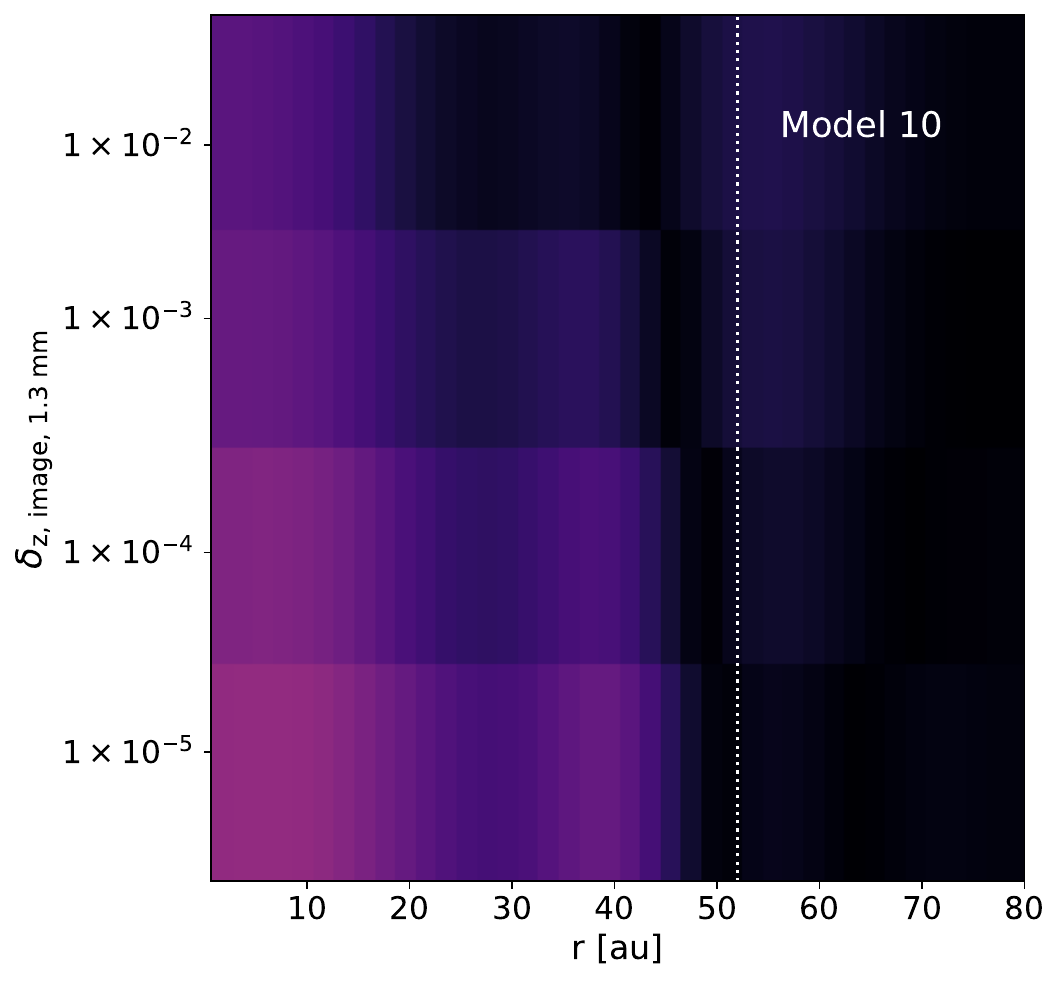}
    \includegraphics[width=0.67\columnwidth]{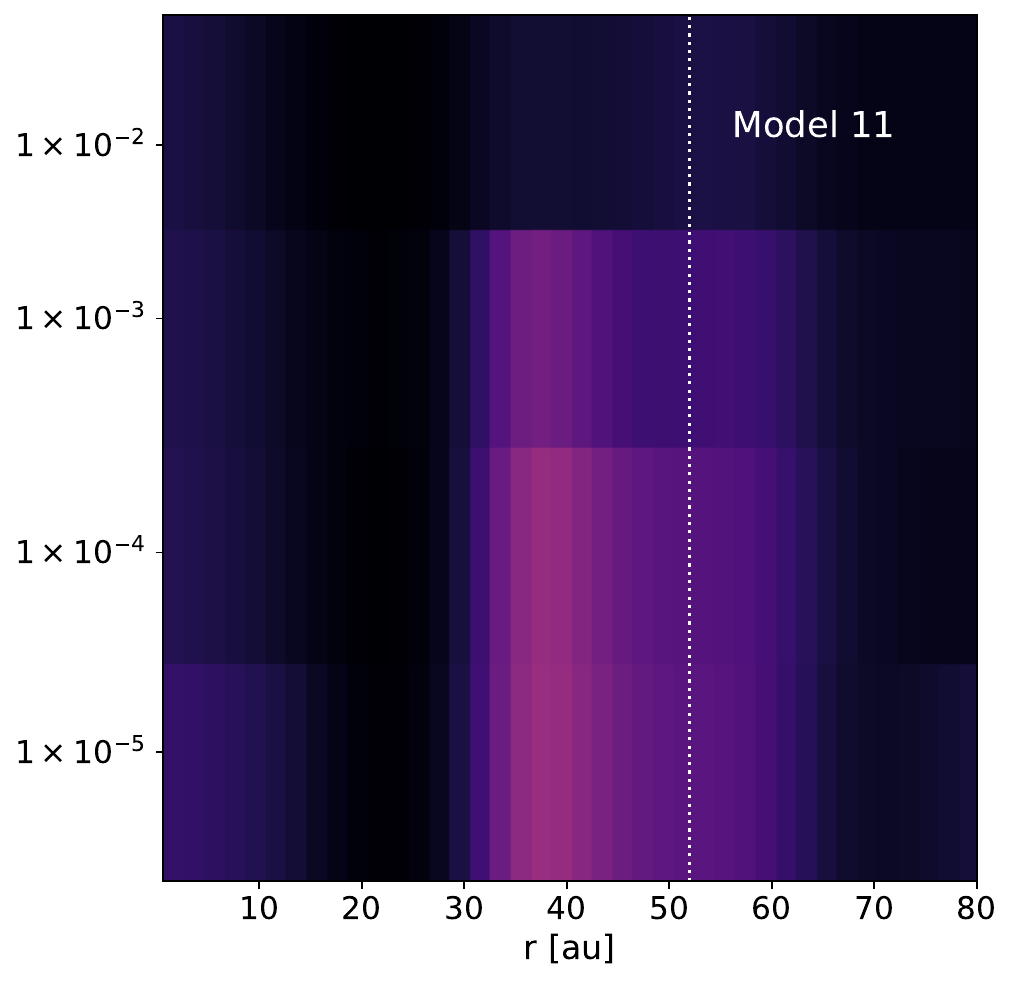}
    \includegraphics[width=0.67\columnwidth]{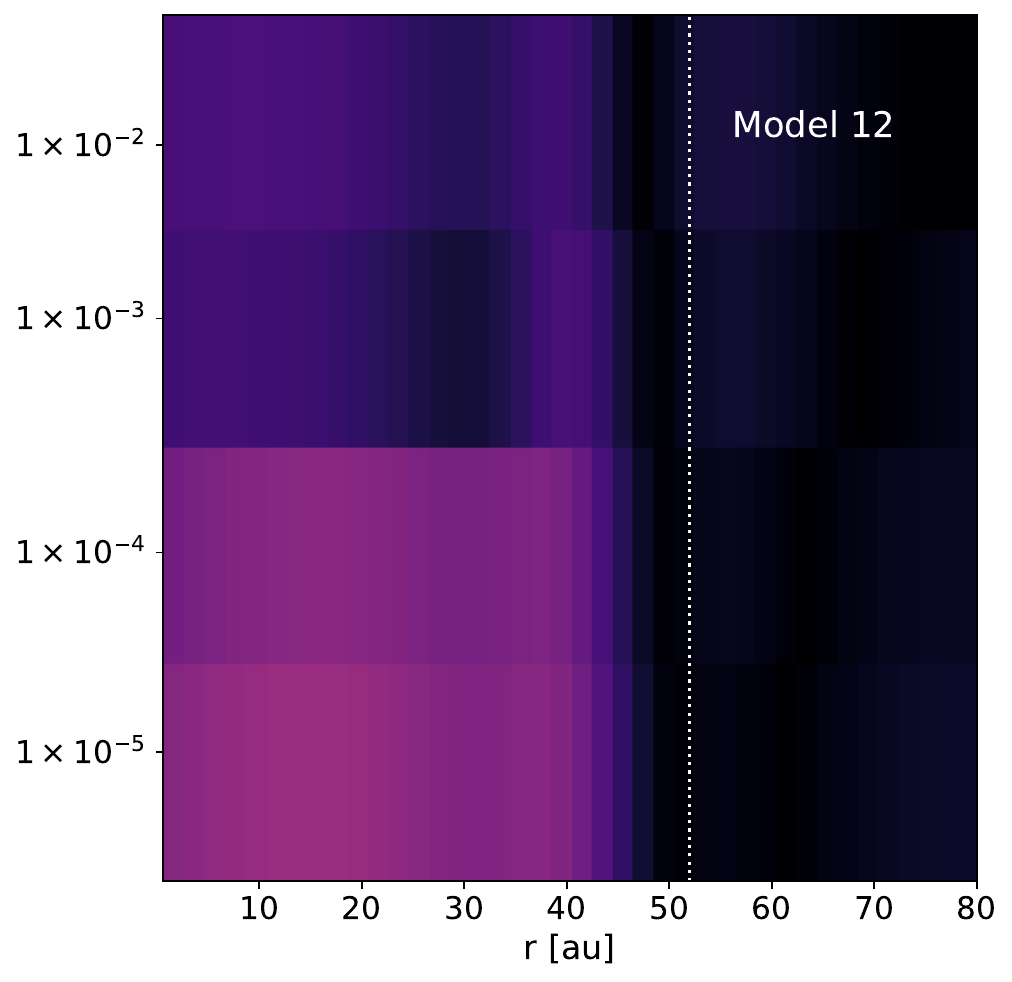}
    \includegraphics[width=0.7\columnwidth]{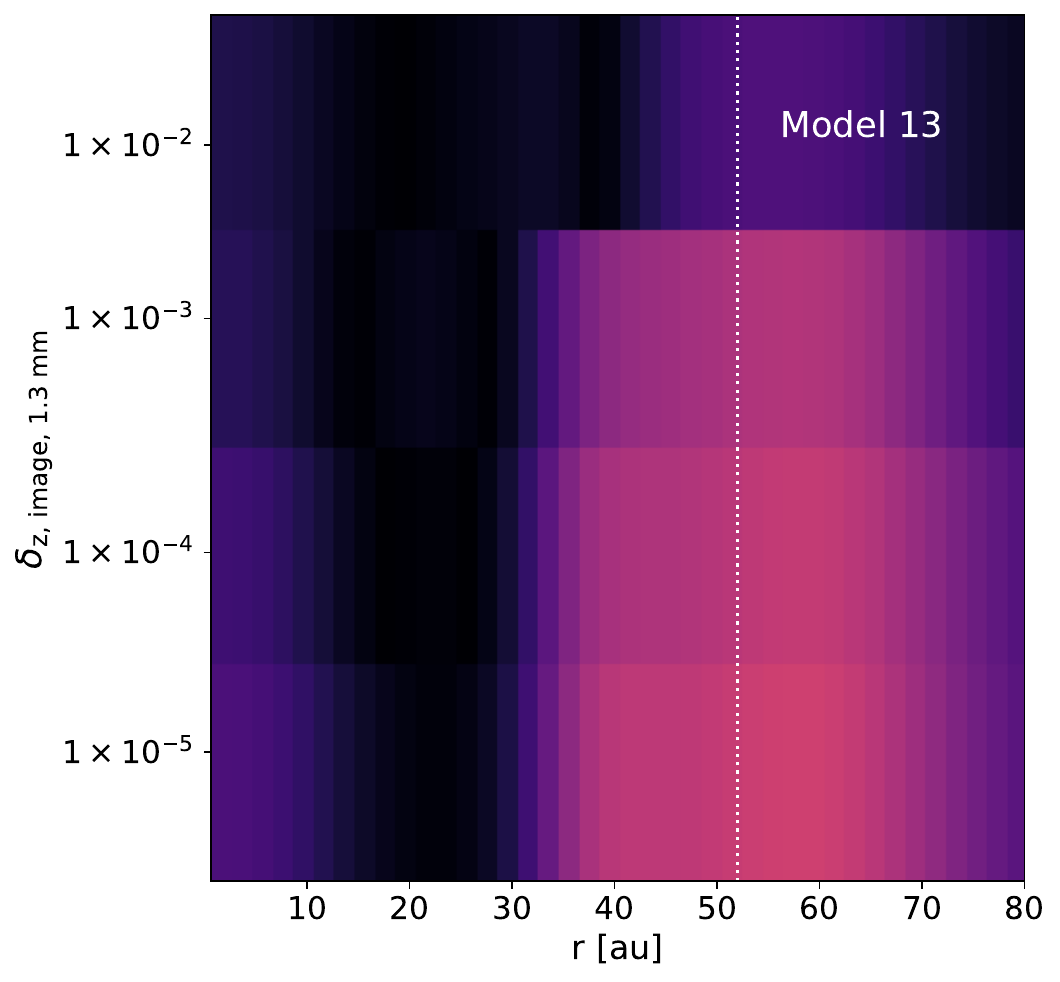}
    \includegraphics[width=0.67\columnwidth]{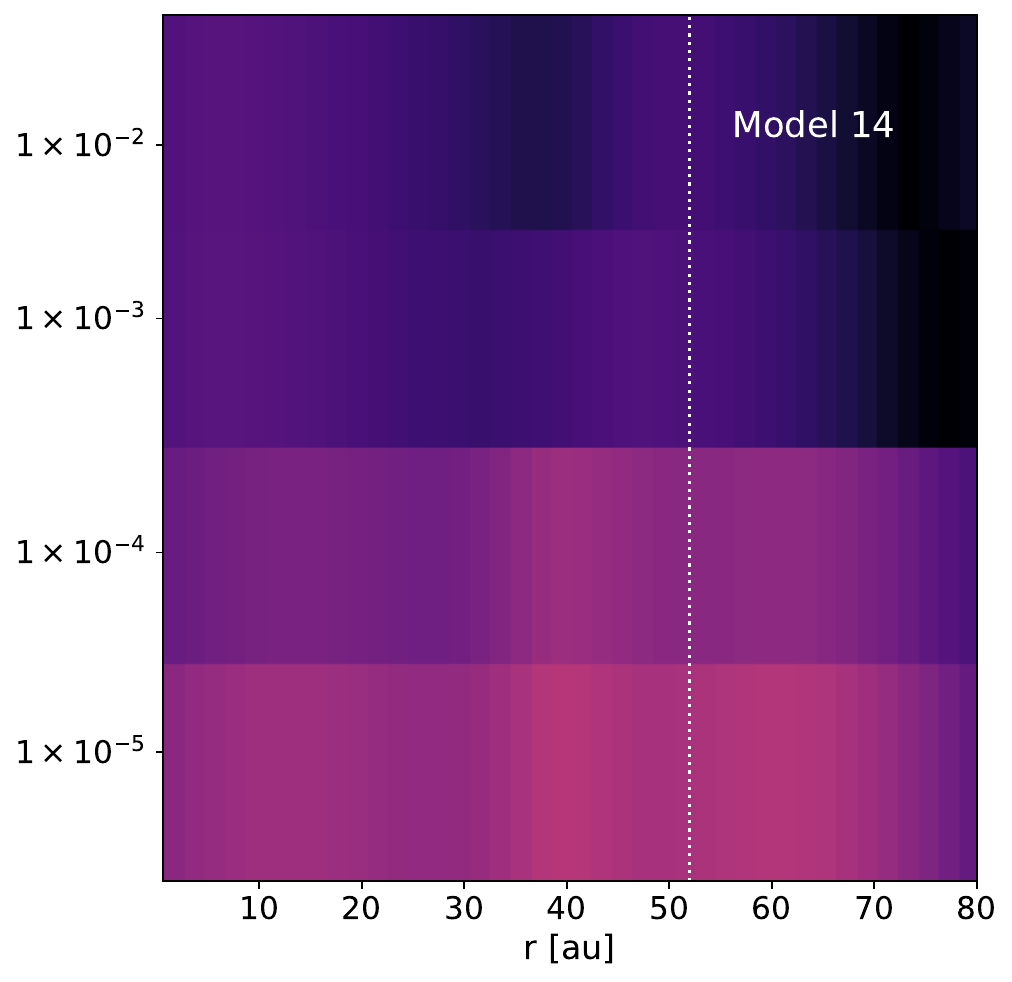}
    \includegraphics[width=0.67\columnwidth]{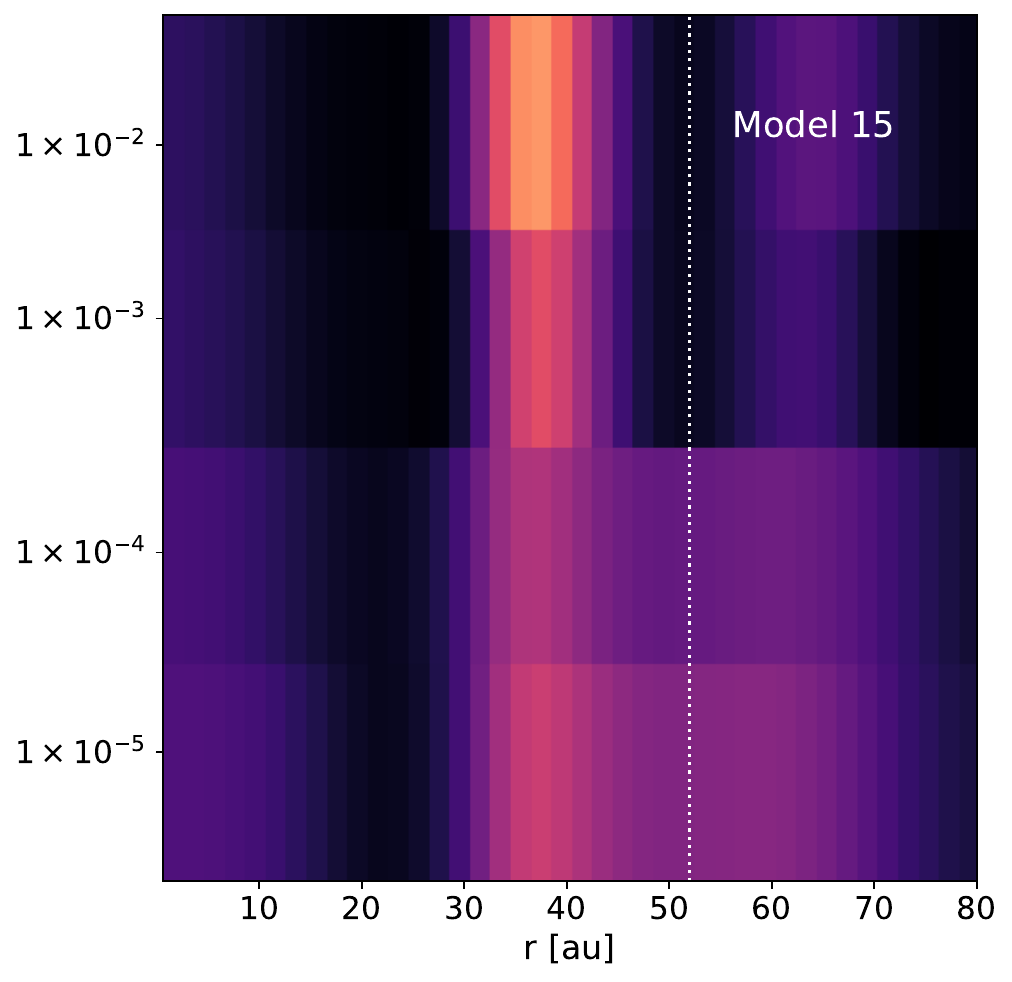}
    \caption{Residuals of models at 1.3 mm. Residuals are defined as $(\text{I}_{v, \text{im}}-\text{I}_{v, \text{model}})/(\text{I}_{v, \text{im}})$. The dashed line represents the position of the ring, near but not exactly at the position of the gas pressure bump. Annotations follow from Figure \ref{fig:residuals_13mm}.}
    \label{fig:residuals_13mm-2}
\end{figure*}

\begin{figure*}
    \includegraphics[width=0.7\columnwidth]{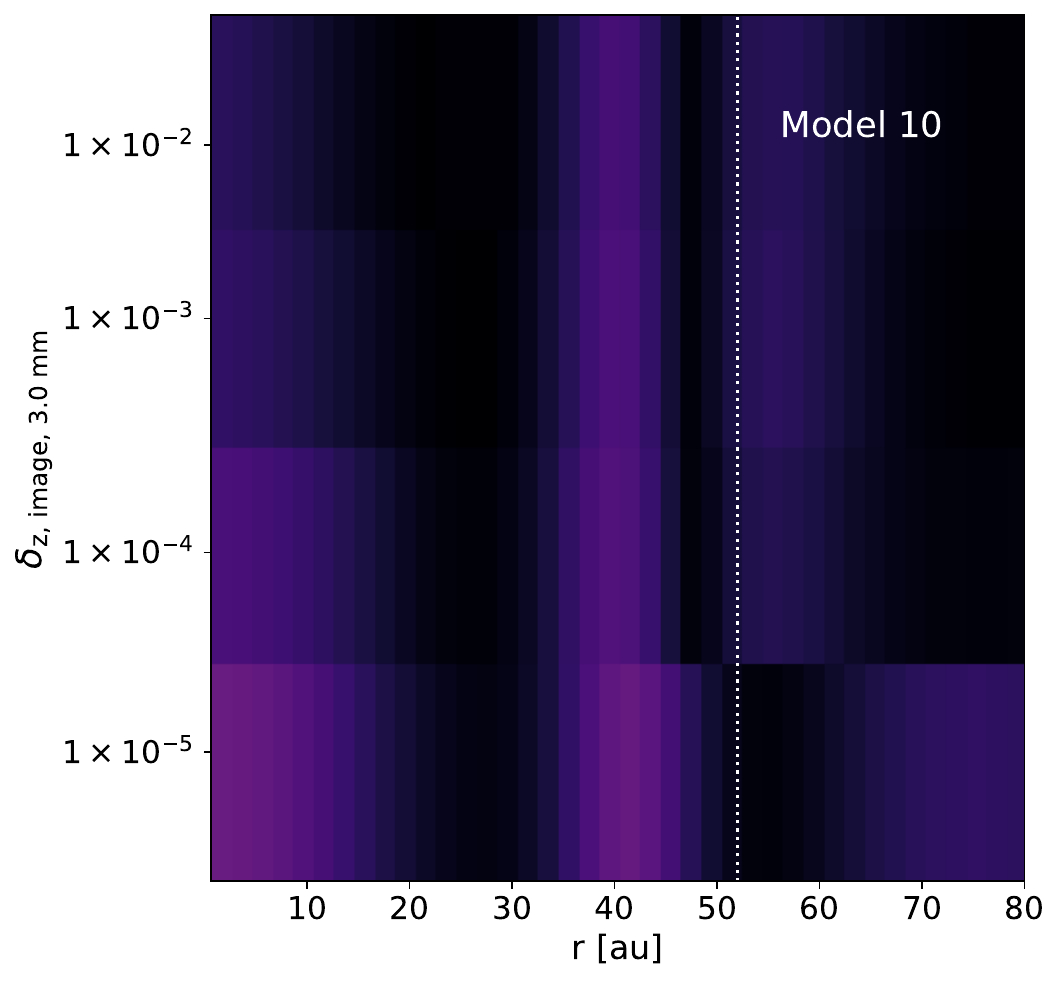}
    \includegraphics[width=0.67\columnwidth]{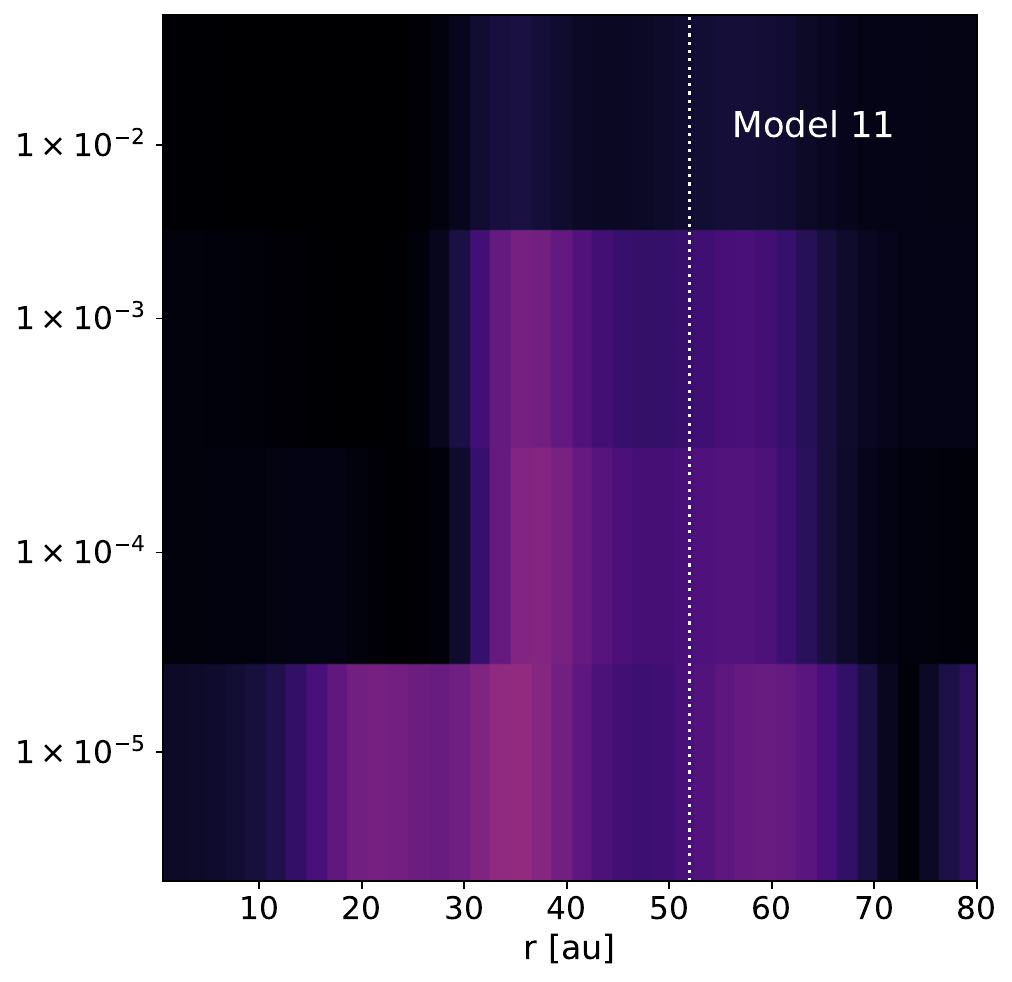}
    \includegraphics[width=0.67\columnwidth]{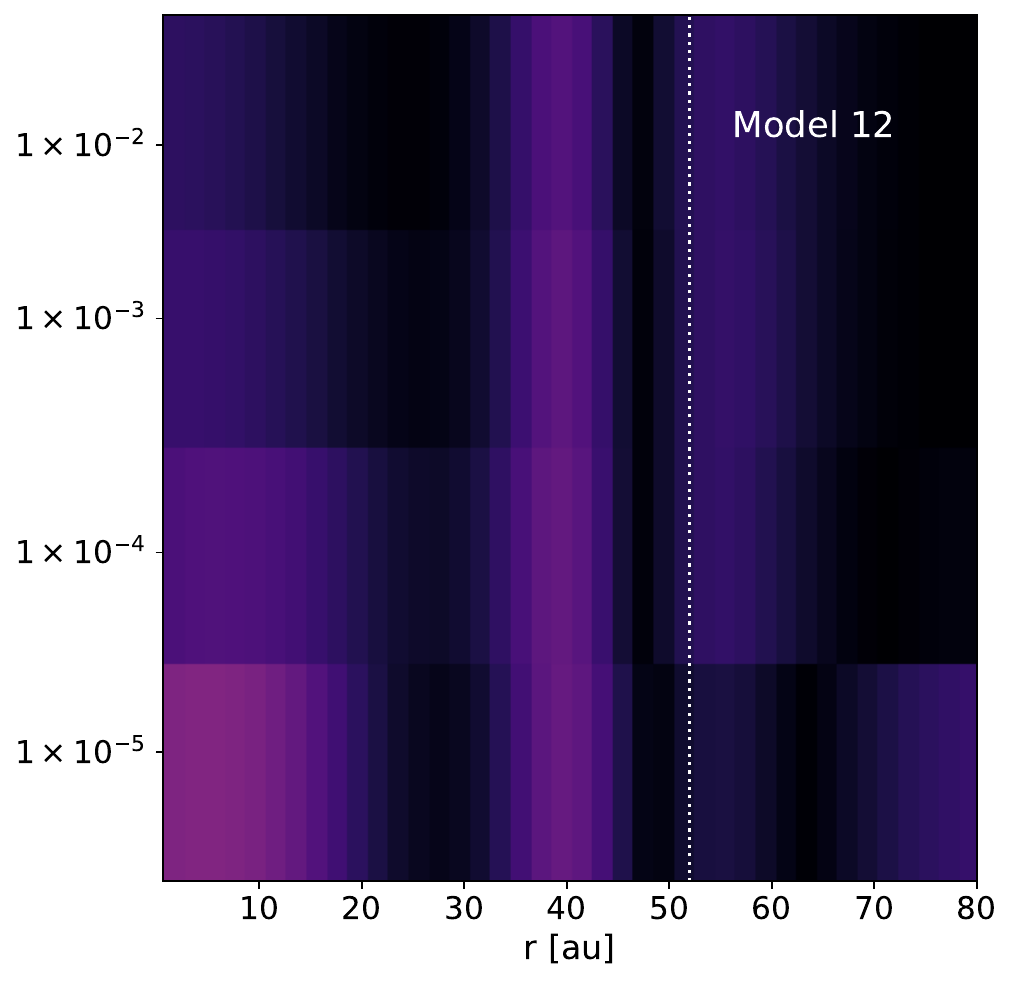}
    \includegraphics[width=0.7\columnwidth]{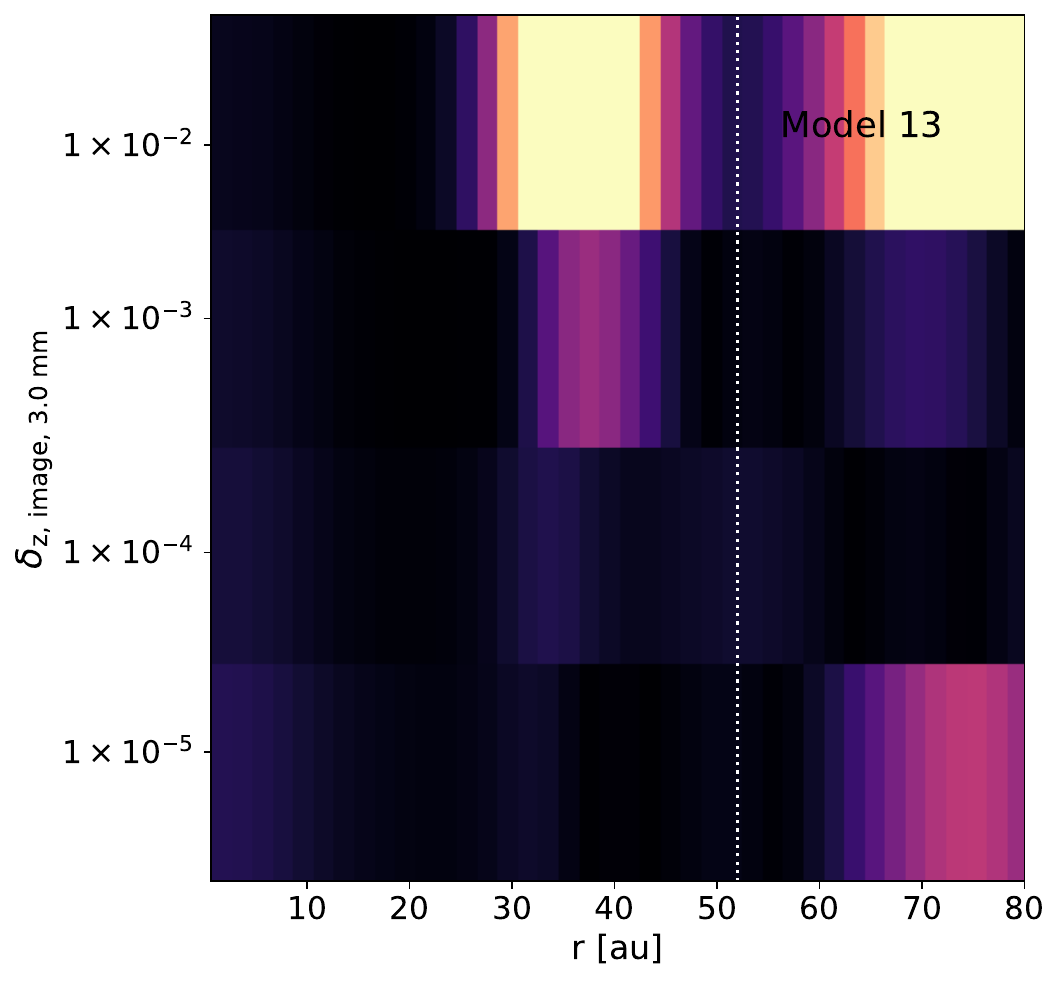}
     \includegraphics[width=0.67\columnwidth]{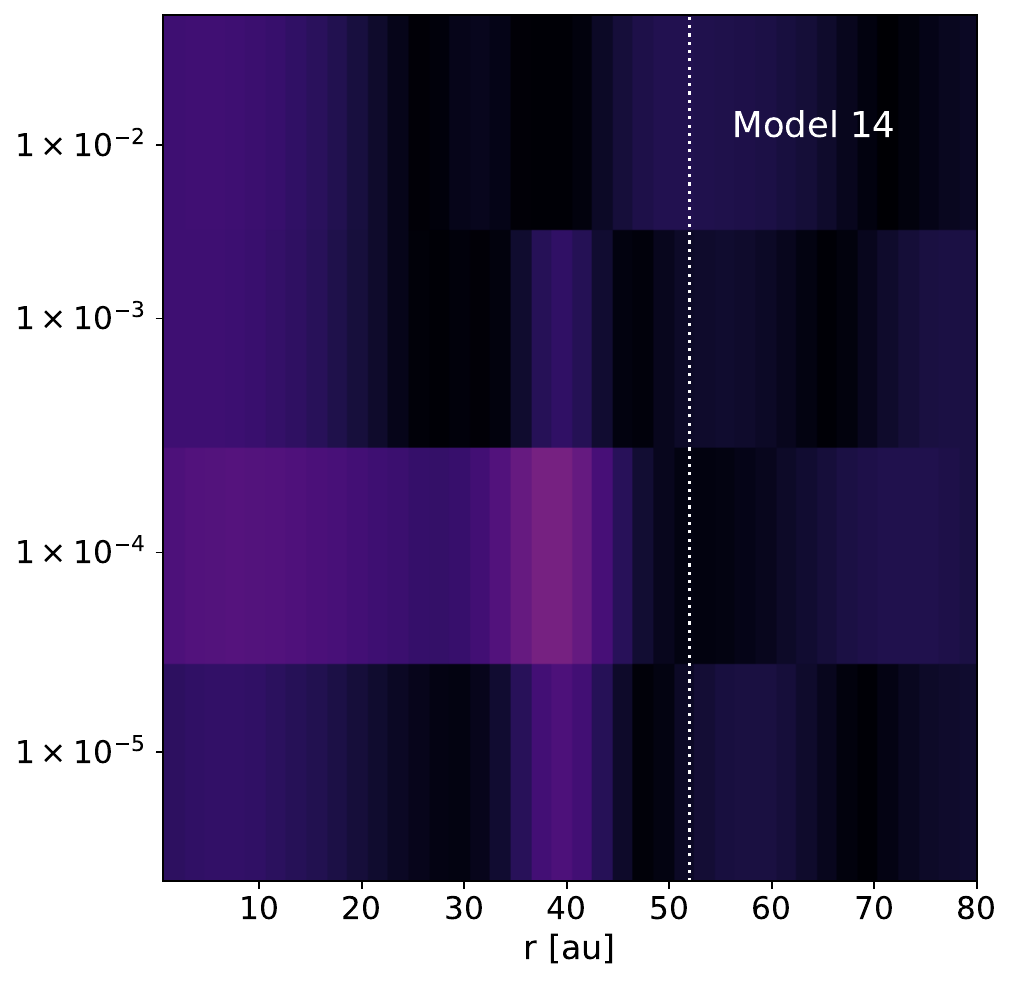}
     \includegraphics[width=0.67\columnwidth]{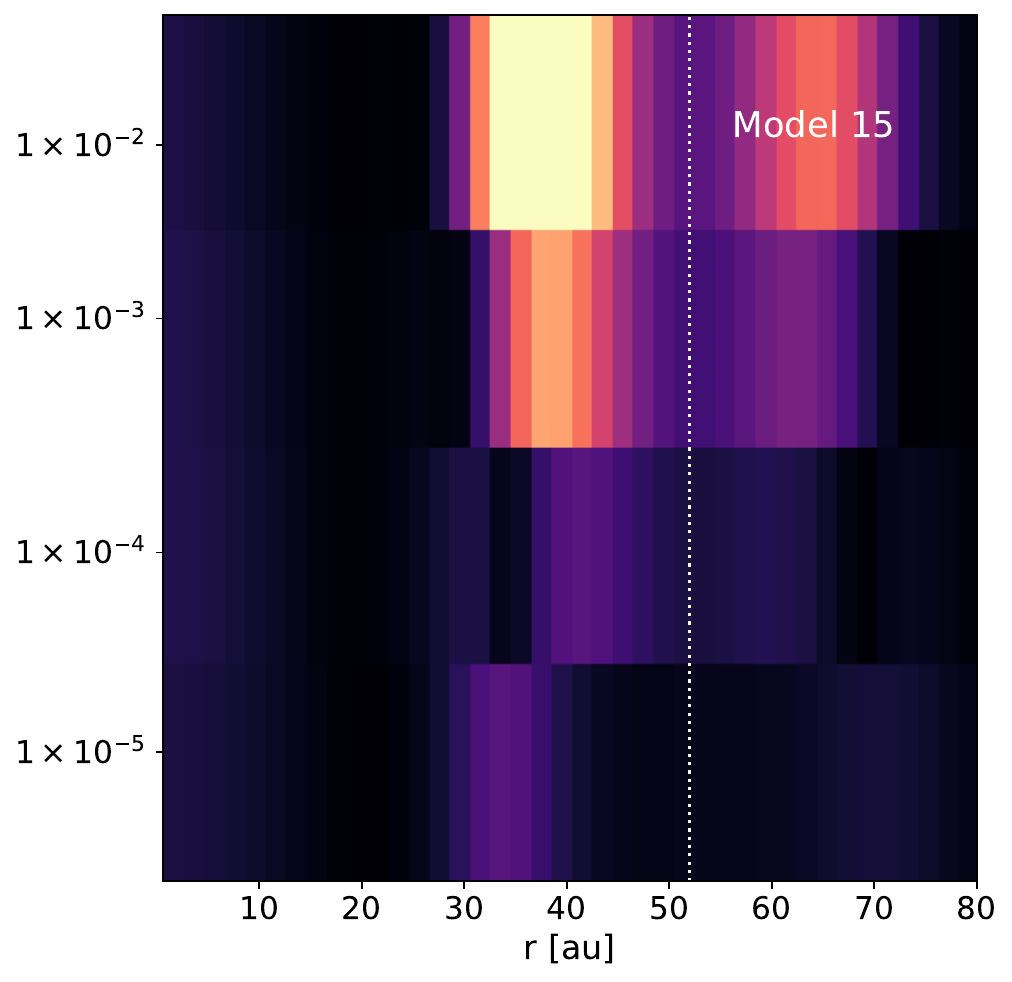}
    \caption{Residuals of the models at 3.0 mm. Residuals are defined as $(\text{I}_{v, \text{im}}-\text{I}_{v, \text{model}})/(\text{I}_{v, \text{im}})$. The dashed line represents the position of the ring, near but not exactly at the position of the gas pressure bump. Annotations follow from Figure \ref{fig:residuals_13mm}.}
    \label{fig:residuals_3mm}
\end{figure*}

\begin{figure*}
	\includegraphics[width=0.7\columnwidth]{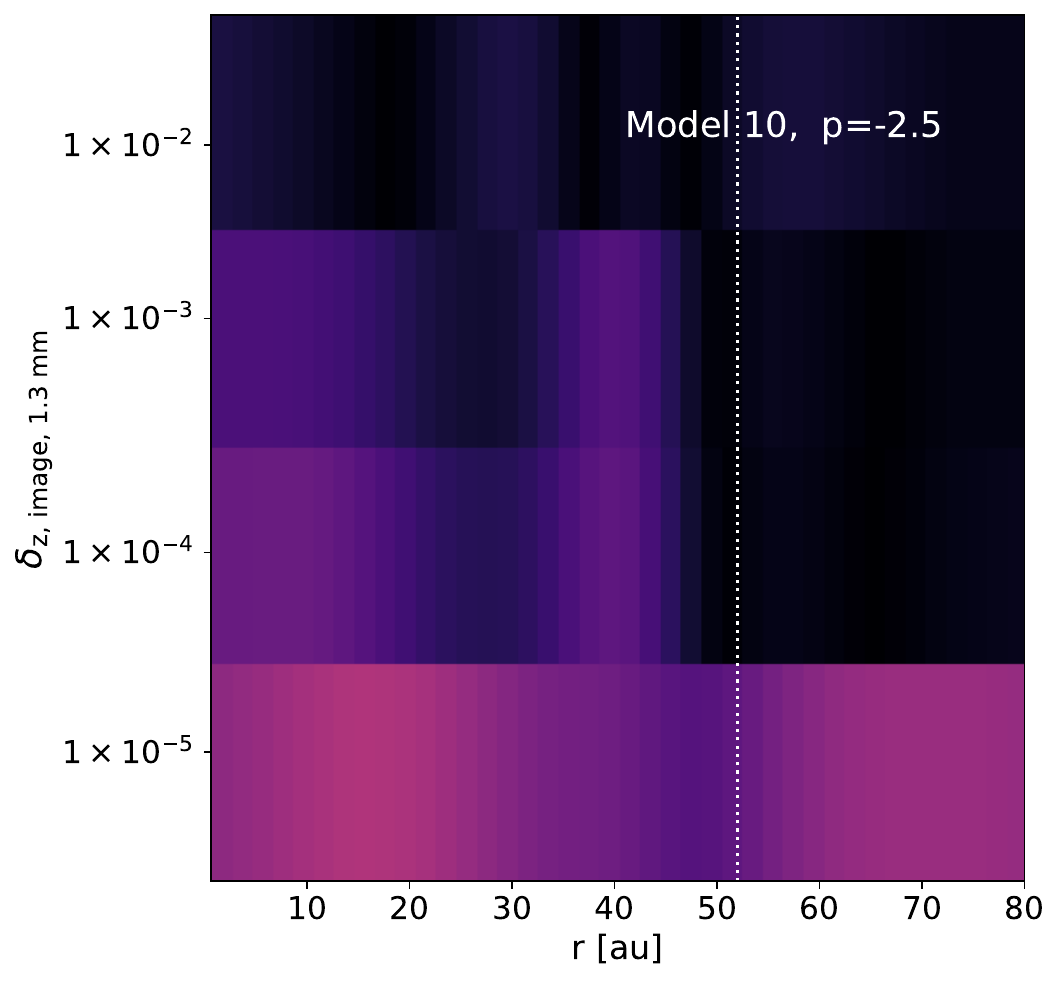}
    \includegraphics[width=0.67\columnwidth]{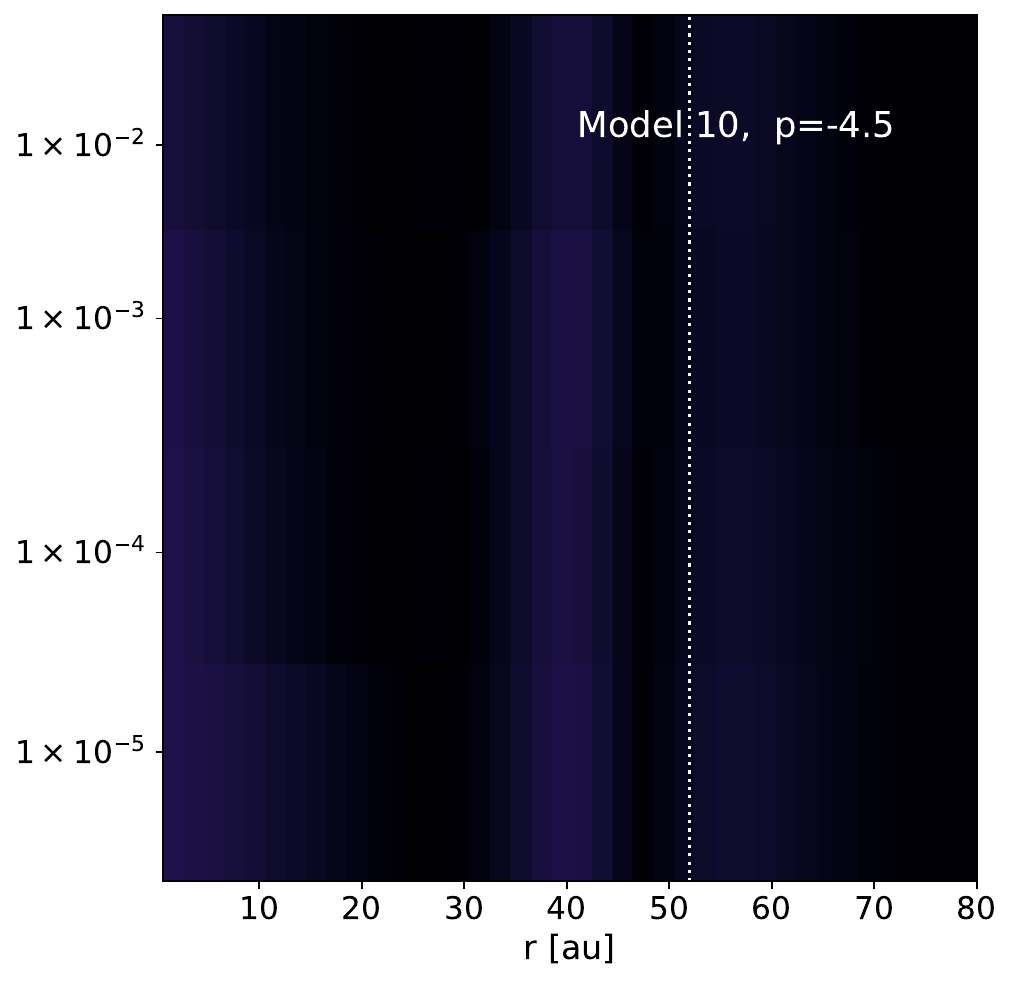}
    \includegraphics[width=0.67\columnwidth]{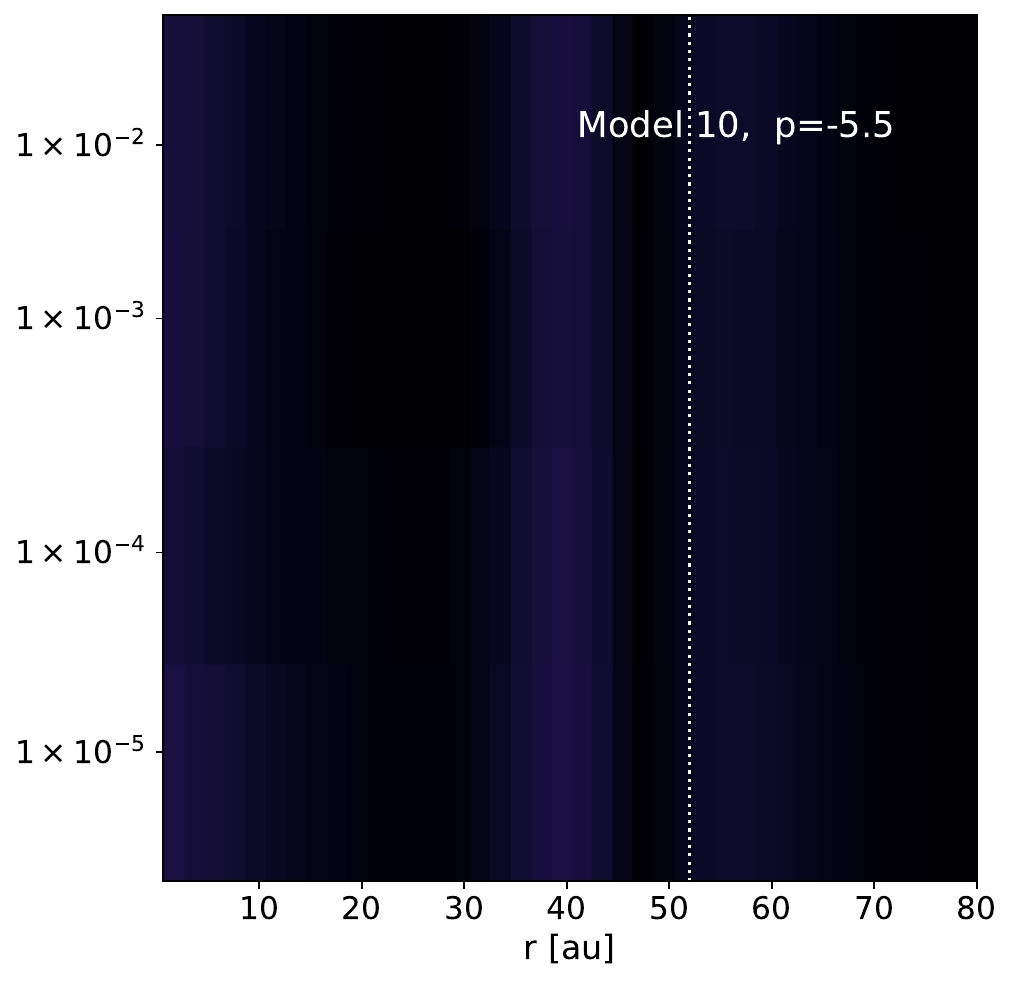}
    \caption{Residuals for model 10 at 1.3 mm, where the power law index is set to different values. Residuals are defined as $(\text{I}_{v, \text{im}}-\text{I}_{v, \text{model}})/(\text{I}_{v, \text{im}})$.The dashed line represents the position of the ring, near but not exactly at the position of the gas pressure bump. Annotations follow from Figure \ref{fig:residuals_13mm}.}
    \label{fig:model10_powerlaw}
\end{figure*}

\begin{figure*}
	\includegraphics[width=0.7\columnwidth]{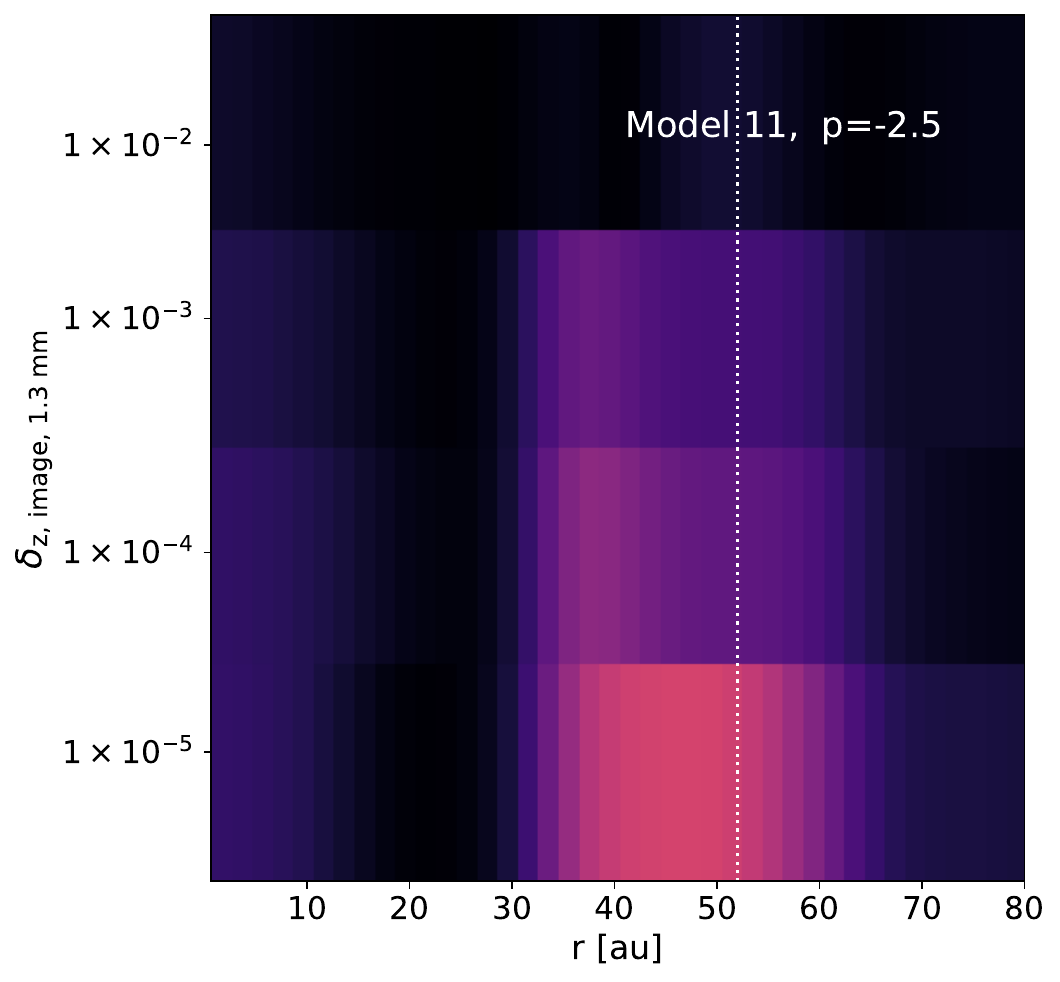}
    \includegraphics[width=0.67\columnwidth]{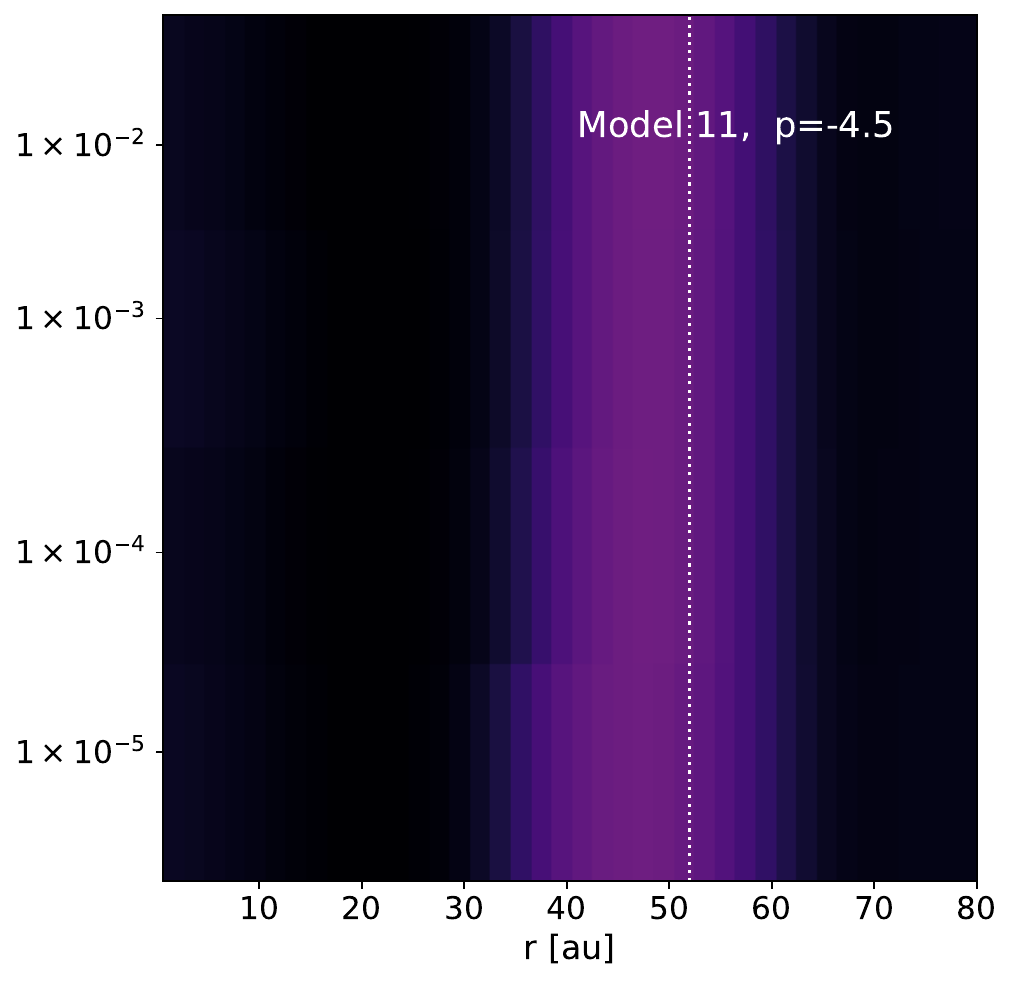}
    \includegraphics[width=0.67\columnwidth]{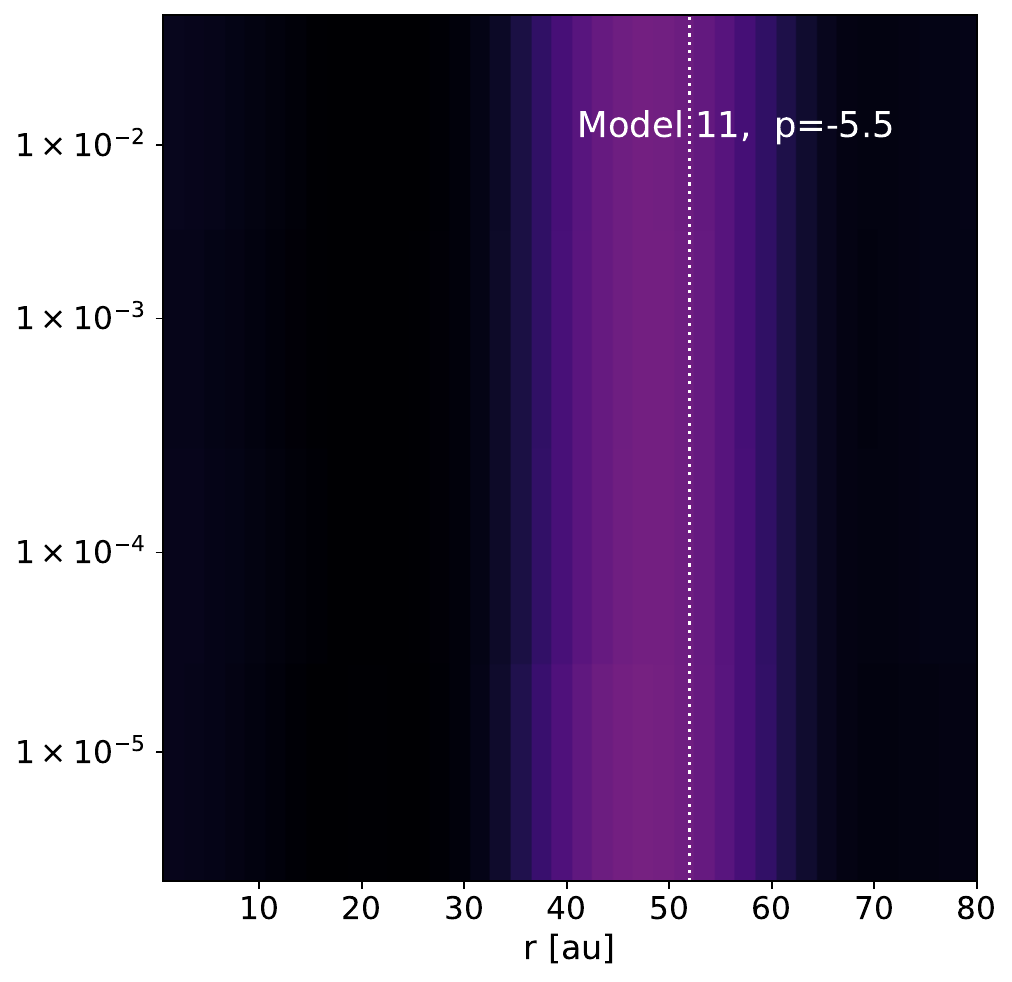}
    \caption{Residuals for model 11 at 1.3 mm, where the power law index is set to different values. Residuals are defined as $(\text{I}_{v, \text{im}}-\text{I}_{v, \text{model}})/(\text{I}_{v, \text{im}})$. The dashed line represents the position of the ring, near but not exactly at the position of the gas pressure bump. Annotations follow from Figure \ref{fig:residuals_13mm}.}
    \label{fig:model11_powerlaw}
\end{figure*}

\begin{figure}
    \includegraphics[width=0.7\columnwidth]{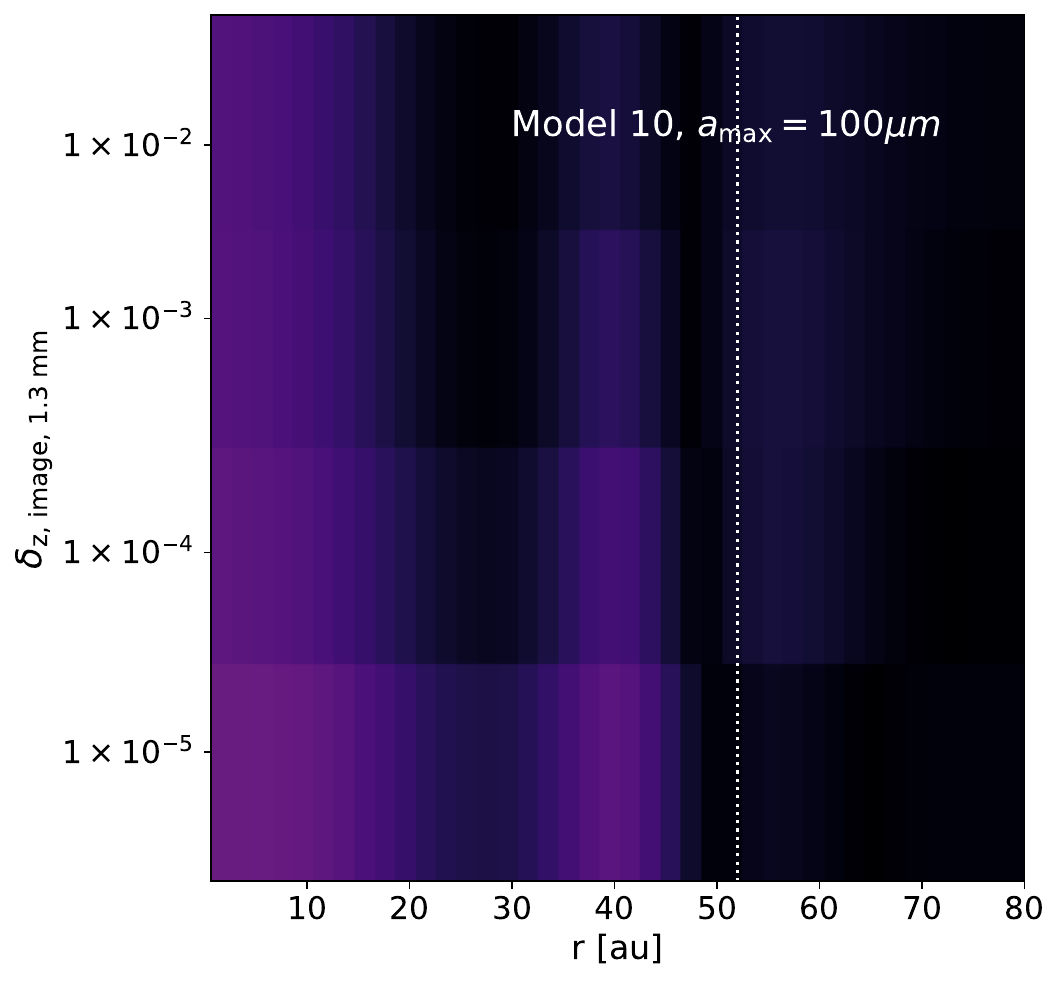}
    \caption{Residuals for model 10 at 1.3 mm, where the maximum grain size is set to 100 $\mu m$. Residuals are defined as $(\text{I}_{v, \text{im}}-\text{I}_{v, \text{model}})/(\text{I}_{v, \text{im}})$. The dashed line represents the position of the ring, near but not exactly at the position of the gas pressure bump. Annotations follow from Figure \ref{fig:residuals_13mm}.}
    \label{fig:model10-amax_13mm}
\end{figure}

Figures \ref{fig:residuals_13mm} and \ref{fig:residuals_13mm-2} display the residuals of the fit of the synthetic data at 1.3 mm for smooth discs and the discs that include a gas pressure bump, respectively.\\
Figure \ref{fig:residuals_3mm} display the residuals of the fit of the synthetic data at 3.0 mm for the discs that include a gas pressure bump.\\
Table 
Table \ref{table:models_radialdifussion_w_3mm} shows the results of the radial diffusion for the synthetic data at 3.0 mm.\\
Figures \ref{fig:model10_powerlaw} and \ref{fig:model11_powerlaw} show the residuals of the fit of Model 10 and 11 for different power law indices.\\
Figure \ref{fig:model10-amax_13mm} shows the residuals of the fit for Model 10, where we set the maximum grain size as 100 $\mu$m.

\begin{table*}
	\centering
	Radial diffusion results for data at 3.0 mm
	\begin{tabular}{lcccccccr} 
        \hline
		Model & $\delta_{r}$ & median ($\bar{\rm{St}}_{\rm{ring}}$) & $\delta_{r,\text{image, 3.0mm, d.\,ev}}$ & 
        $S_{t,\,\text{stable}}$  & $\delta_{r,\text{image, 3.0 mm, stable}}$ &
        $S_{t,\,\text{optically\,thin}}$ & $\delta_{r,\text{image, 3.0 mm, optically\,thin}}$ & $w$ \\
        (1) &  (2) &
        (3) &
        (4) & (5) & (6) & (7) & (8) & (9) \\   
		\hline
		Model 11 & $1\times10^{-5}$ & 2.8$\times10^{-3}$ & 5.6$\times10^{-5}$ & $>$ 8.6$\times10^{-4}$ & 1.7$\times10^{-5}$ & 2.89$\times10^{-2}$ & 5.78$\times10^{-4}$ & fixed \\
        Model 11 & $1\times10^{-5}$ & 2.8$\times10^{-3}$ & 2.4$\times10^{-5}$ & $>$ 8.6$\times10^{-4}$ & 7.6$\times10^{-6}$ & 2.89$\times10^{-2}$ & 2.54$\times10^{-4}$ & continuum \\
        \hline
		Model 13 & $1\times10^{-3}$ & 5.9$\times10^{-3}$ & (*) 8.9$\times10^{-4}$ & $>$ 8.6$\times10^{-4}$ & (*) 1.3$\times10^{-4}$ & 3.20$\times10^{-3}$ & (*) 4.80$\times10^{-4}$ & fixed \\
        Model 13 & $1\times10^{-3}$ & 5.9$\times10^{-3}$ & (*) 1.5$\times10^{-4}$ & $>$ 8.6$\times10^{-4}$ & (*) 2.2$\times10^{-5}$ & 3.20$\times10^{-3}$ & (*) 8.00$\times10^{-5}$ & continuum \\
        \hline
		Model 14 & $1\times10^{-3}$ & 1.4$\times10^{-3}$ & (*) 8.3$\times10^{-3}$ & $>$ 8.6$\times10^{-4}$ & (*) 5.1$\times10^{-3}$ & 3.95$\times10^{-3}$ & (*) 2.33$\times10^{-2}$ & fixed \\
        Model 14 & $1\times10^{-3}$ & 1.4$\times10^{-3}$ & (*) 1.5$\times10^{-4}$ & $>$ 8.6$\times10^{-4}$ & (*) 9.4$\times10^{-5}$ & 3.95$\times10^{-3}$ & (*) 4.35$\times10^{-4}$ & continuum \\
        \hline
        Model 15 & $1\times10^{-4}$ & 3.3$\times10^{-3}$ & 5.3$\times10^{-4}$ & $>$ 8.6$\times10^{-4}$ & 1.4$\times10^{-4}$ & 7.50$\times10^{-3}$ & 1.20$\times10^{-3}$ & fixed \\
        Model 15 & $1\times10^{-4}$ & 3.3$\times10^{-3}$ & 7.9$\times10^{-5}$ & $>$ 8.6$\times10^{-4}$ & 2.1$\times10^{-5}$ & 7.50$\times10^{-3}$ & 1.80$\times10^{-4}$ & continuum \\
		\hline
	\end{tabular}
    \caption[]{Results of radial diffusion $\delta_{r,\text{image, 3.0mm}}$ obtained for synthetic images at 3.0 mm, for models that display a continuum ring at high contrast. Annotations follow from Table\,\ref{table:models_radialdifussion_w_13mm}.}
    \label{table:models_radialdifussion_w_3mm}

\end{table*}

\bsp	
\label{lastpage}
\end{document}